\documentclass{asi-preprint}
\usepackage{placeins}
\usepackage{iftex}
\ifPDFTeX
\usepackage[T1]{fontenc}
\usepackage[utf8]{inputenc}
\fi
\usepackage[english]{babel}
\usepackage{amsthm}
\usepackage{asi-fonts}
\usepackage{mathtools}
\usepackage{booktabs,graphicx,enumitem,xcolor}
\usepackage{tikz}
\usepackage[colorlinks=true,allcolors=blue!55!black,bookmarksopen=true,pdfdisplaydoctitle=true]{hyperref}
\usepackage{orcidlink}
\providecommand{\doi}[1]{\href{https://doi.org/#1}{doi:\,#1}}
\definecolor{inkblue}{HTML}{154D61}
\definecolor{midgray}{HTML}{46565F}
\renewcommand*{\thesection}{\arabic{section}}
\renewcommand*{\thetable}{\arabic{table}}
\renewcommand*{\thefigure}{\arabic{figure}}
\renewcommand*{\thesubsection}{\thesection.\arabic{subsection}}
\makeatletter
\def\p@subsection{}
\renewcommand{\fnum@figure}{\textbf{Figure\ \thefigure}}
\makeatother
\newtheorem{theorem}{Theorem}[section]
\newtheorem{proposition}[theorem]{Proposition}
\newtheorem{corollary}[theorem]{Corollary}
\theoremstyle{definition}\newtheorem{example}[theorem]{Example}
\theoremstyle{remark}
\newcommand{\paperTitle}{Assembly Theory: Minimum Assembly Indices of Strings with Prescribed Length and Number of Distinct Symbols}
\hypersetup{pdfauthor={Piotr Masierak},pdftitle={Assembly Theory: Minimum Assembly Indices of Strings with Prescribed Length and Number of Distinct Symbols},pdfsubject={String assembly, prescribed-count stabilization and combinatorics on words; Preprint 1.3, 2026-11-25}}
\begin{document}
\title{\paperTitle}
\author{Piotr Masierak\,\protect\orcidlink{0009-0008-9895-5329}}
\thanks{\href{mailto:pmasierak@patent.pl}{pmasierak@patent.pl}}
\affiliation{Dom Zatorski Scientific Foundation, Chorzów, Poland}
\date[]{November 26, 2026}
\begin{abstract}
We study minimum assembly indices of strings with prescribed length and number of distinct symbols and of strings with prescribed length and symbol counts. Transposing a shortest joint addition sequence constructs a string attaining the minimum for any positive count vector. For every such vector, we prove effective stabilization under simultaneous doubling: after a computably bounded shift the minimum increases by one per doubling. The additional cost of collecting each symbol into one block is eventually linear, with slope $q-1$ for $q$ symbols, while empirical single-symbol entropy remains constant. For prescribed length $N$ and $q$ symbols, the minimum $F_q(N)$ is determined by selecting $q$ terms from one addition chain. In the band $q2^{d-1}<N\le q2^d$, $d\ge4$, the least alphabet size above which a binary-weight test gives the entire curve is $\lfloor5d/2\rfloor-3$. We describe the reflection symmetry of the two cost levels and determine the limiting distribution of the excess, including values above one, when $q/d\to c>0$. Along a free-composition doubling orbit the elementary growth bound is attained at every shift or at none. A grid through length 16\,384 illustrates how the number of used symbols changes the positions and lengths of the constant intervals.
\end{abstract}
\maketitle

\section{Introduction}
Assembly theory (AT) measures the structural complexity of an object through the assembly steps needed to construct it from reusable basic items. For strings, each step concatenates two available strings in a specified order. This article continues the formal string framework of Bieniawski et al.\ \cite{rsos} and the collective optimization of joint assembly spaces developed by {\L}ukaszyk and Masierak \cite{jointspace}. We examine how the minimum assembly index changes when the symbol counts, or only their total and the number of distinct symbols, are prescribed.

Bieniawski et al.\ showed that the minimum assembly index at length $N$ is the shortest addition-chain length $\ell(N)$ \cite[Theorem~3.1]{rsos}. Prescribing the composition introduces a further constraint. For example, a string containing six copies of $a$ and nine of $b$ can be assembled as $(ababb)^3$ in five steps, whereas collecting the same symbols into runs, $a^6b^9$, takes eight. To account for this difference, we first allow the order to vary while keeping both counts fixed. The symbol-count projection of Marshall et al.\ \cite{marshall22} and Olivos's scalar--vector transposition \cite{olivos,thurberclift21} lead to the construction in Section~\ref{as:composition}: reading an addition graph backwards produces a string attaining the prescribed minimum. For a prescribed order the corresponding classical object is the \emph{word chain} of Berstel and Brlek \cite{berstelbrlek87}. Kochergin studied the maximum cost at fixed binary length and weight \cite{kochergin99}. Here, as in combinatorics on words, a string is also called a word.

If only the length $N$ and the number $q$ of distinct symbols actually used are fixed, the counts can also be chosen. An addition chain is sufficient precisely when some $q$ of its terms, allowing repetitions, sum to $N$. This observation gives two ways to read the curves $F_q(N)$. Holding the doubling scale fixed and varying the length explains why different active alphabets can exhibit the same sequence of rises and plateaus (Section~\ref{as:fullbands}). Following one length through its doublings explains when the least possible cost persists (Section~\ref{bridge:sec}). Section~\ref{as:balance} connects the two descriptions to the symbol counts and entropy of a string attaining the prescribed minimum.

Section~\ref{v13:fixed-section} returns to prescribed counts and proves effective stabilization for every positive composition. Distinct prescribed outputs allow separate carry budgets in the addition graph, giving an explicit finite horizon (Supplement~S12.1). Together with the cost of one run per symbol, this yields an eventual order penalty of $q-1$ additional steps per doubling at unchanged single-symbol frequencies. Supplement~S12.2 gives the complete deduction and an example whose prescribed and freely chosen compositions stabilize at different shifts.
\paragraph{}
Arithmetic conventions. An addition chain is $1=a_0<a_1<\cdots<a_r=n$, with $a_i=a_j+a_h$ for some $j,h<i$; the operands may coincide. Its length is $r$, so $\ell(1)=0$. Independent computational steps may be sorted by their positive output values. Write $\lambda(n)=\lfloor\log_2 n\rfloor$, $w(n)$ for the Hamming weight (number of ones) of the binary expansion, and $s(n)=\ell(n)-\lambda(n)$. A step that leaves $\lambda$ unchanged is a \emph{small step}. Each step increases $\lambda$ by at most one, so an optimal chain contains $s(n)$ small steps. This integer is the ceiling of the real defect $\ell(n)-\log_2 n$ studied by Altman \cite{altman}. A \emph{non-doubling} is a step other than twice the immediate predecessor; its count need not equal the number of small steps. The parameter $d$ used for dyadic bands below is a binary scale, not the pathway depth $d(s)$ of an assembly step in \cite{jointspace}. Likewise, $E_q(N)$ will denote an excess number of assembly steps, not an assembly-space energy.

\section{Assembly of strings with  minimum assembly indices}
\label{as:composition}
Let $\Sigma$ be a finite alphabet of basic symbols and let $\Sigma^+$ be the set of nonempty finite strings over $\Sigma$. For $v\in\Sigma^+$, write $N=|v|$ and $\operatorname{alph}(v)$ for the set of symbols occurring in $v$. Throughout, $q=|\operatorname{alph}(v)|$ counts the symbols actually used, so $q\le|\Sigma|$. An unused ambient symbol does not contribute to $q$; in minimization problems we may therefore take the active alphabet as the alphabet itself.

Following \cite{jointspace}, an \emph{assembly space} $\Omega=(V,E,\varphi)$ is a finite directed acyclic multigraph on $V=\Sigma\sqcup S_\Omega$, with basic symbols as sources and $S_\Omega$ indexing the assembly step vertices. A step vertex $s$ carries a string $v_s$ formed from two parent strings. Its two incoming operand edges receive the labels $+1$ and $-1$ under $\varphi:E\to\{+1,-1\}$ to record their left and right positions in the concatenation $v_s=v_k\circ v_l$. If both operands coincide, the two parallel edges are retained and counted separately. Vertices record formation histories and need not carry different strings. The size $|\Omega|=|S_\Omega|=|E|/2$ counts assembly steps; in circuit terminology these step vertices are gates.

An \emph{assembly plan} $\Omega_v$ contains the target $v$ and its ancestors, with unused symbols omitted. An \emph{optimal assembly plan} $\omega_v$ minimizes the number of assembly steps, and an \emph{assembly index}  $\operatorname{ASI}(v)=|\omega_v|$. Basic symbols have ASI zero. Every assembled string remains available for repeated use, including twice in the same later step, and copies incur no additional cost. For this single-target minimum, repeated equal strings may be shared without increasing the number of steps. Thus the optimization agrees with the reusable-string model used in the following proofs. It concerns the number of steps, independently of pathway depth or energy.

Concatenation adds both lengths and individual symbol counts. We seek the minimum when the counts are fixed and the order is free. Let $\operatorname{Par}(v)=(n_1,\ldots,n_q)$ count the occurrences of the distinct basic symbols $\sigma_1,\ldots,\sigma_q$ in $v$.

For a finite set $T$ of positive integers, let $L(T)$ be the fewest additions, starting from $1$, needed to produce every element of $T$ in one computation. Such a computation is a \emph{joint addition sequence}, also called a joint addition chain. Its increasing list of distinct values is an addition chain for its largest value. Repeated target values appear only once in $T$. In the terminology of \cite{jointspace}, $L(T)$ is the collective optimum for the unary ensemble $\{\sigma^n:n\in T\}$ over any fixed basic symbol $\sigma$: it equals its collective assembly index (CASI). Here we extend the same minimum-size convention to empty and singleton ensembles, with basic targets free; thus $L(T)=0$ for $T\subseteq\{1\}$ and $L(\{n\})=\ell(n)$. Individual targets are not required to have individually optimal ancestor plans.

The scalar--vector identity we use is Olivos's transposition theorem \cite{olivos,thurberclift21}. Each vector addition can be realized by a concatenation when the order of symbols is free. We give the circuit argument to make the resulting string construction explicit.

\begin{theorem}\label{as:transposition}
For $n_i\ge1$, put $T=\{n_1,\ldots,n_q\}$. Then
\begin{equation}\label{as:min}
 M(\mathbf n):=\min_{\operatorname{Par}(v)=\mathbf n}
        \operatorname{ASI}(v)=q-1+L(T).
\end{equation}
Given the two operands for each step of a shortest addition sequence, one can
construct a string attaining the minimum without searching over permutations.
\end{theorem}
\begin{proof}
Count paths with their multiplicities. In the graph of an assembly plan, each occurrence of a symbol in the unfolded string corresponds to one path from that symbol to the output. Thus a backward pass from the output computes all the counts. Conversely, in the graph of a scalar chain the number of paths from $1$ to a vertex of value $u$ is $u$. This is true at $1$ (the empty path), and the two incoming edges at a sum add the path counts of its operands. A doubling has two edges. These observations give the two cost bounds.

Take an assembly plan with $r$ assembly steps and retain only ancestors of the output. Give the output weight $1$. At a vertex with $k$ uses the backward pass adds the $k$ incoming weights in $k-1$ operations. Over all non-output vertices, the sum of the $k$'s is the number of operand edges, $2r$. There are $q+r-1$ such vertices. Computing all the symbol weights therefore costs at most $2r-(q+r-1)=r-q+1$ additions. They give an addition sequence for $T$, so $r\ge q-1+L(T)$.

For the reverse inequality, put the symbol $\sigma_i$ at vertex $n_i$ of a shortest addition sequence with $t=L(T)$ additions. Process vertices in decreasing order. At each vertex concatenate its local symbols and the strings sent back from its uses, in any order, and send the resulting string to both operands if the vertex is a sum. Each of the $t+1$ lists is nonempty since every vertex of a shortest plan contributes to a target. The lists contain $q+2t$ entries altogether. They take at most $q+2t-(t+1)=q-1+t$ assembly steps. Symbol $\sigma_i$ reaches vertex $1$ once per path to $n_i$, hence $n_i$ times. The cost bound just proved in the other direction certifies optimality.
\end{proof}

For a \emph{specified} string, \eqref{as:min} gives a lower bound. The
following case isolates the extra cost of fixing the order.

\begin{proposition}\label{as:blockprop}
For pairwise distinct $\sigma_1,\ldots,\sigma_q$ and $n_i\ge1$,
\begin{equation}\label{as:ordered}
 \operatorname{ASI}(\sigma_1^{n_1}\cdots \sigma_q^{n_q})
       =q-1+\sum_{i=1}^q \ell(n_i).
\end{equation}
\end{proposition}
\begin{proof}
Building the runs separately and concatenating them gives the right side of~\eqref{as:ordered}. For the lower bound, a used gate $U\,|\,V$ introduces the same adjacent pair of symbols at its cut wherever it occurs. Each of the $q-1$ distinct boundary pairs $\sigma_i \sigma_{i+1}$ must arise at such a cut: take the lowest common ancestor of its two positions in the unfolded tree. Thus at least $q-1$ different gates cut between runs.

Any remaining gate can add two positive counts only for the unique symbol whose run straddles its cut. Boundary gates add no positive counts in any projection. After zero contributions are omitted, the projection onto $\sigma_i$ produces $n_i$ from $1$ and hence needs at least $\ell(n_i)$ additions. The gates counted for different symbols are disjoint, giving the claimed sum.
\end{proof}

\begin{figure}[htbp]
\centering
\resizebox{.98\linewidth}{!}{%
\begin{tikzpicture}[
  x=1cm,y=1cm,>=stealth,text=black,
  scalar/.style={circle,draw=black,fill=white,line width=.65pt,
    minimum size=7mm,inner sep=0pt,font=\normalsize\bfseries},
  atom/.style={circle,draw=black,fill=white,line width=.55pt,
    minimum size=6.7mm,inner sep=0pt,font=\normalsize},
  word/.style={rectangle,draw=black,fill=white,line width=.6pt,
    minimum height=7mm,inner xsep=5.5pt,inner ysep=1pt,font=\normalsize},
  arc/.style={->,line width=.58pt},
  heading/.style={anchor=west,font=\normalsize\bfseries,inner sep=0pt},
  note/.style={font=\small,inner sep=1pt},edgeword/.style={fill=white,inner sep=1pt,font=\small}
]
\path[use as bounding box] (0,-1.24) rectangle (16.30,6.20);
\node[heading] at (.10,5.98) {A\quad Joint addition sequence};
\node[heading] at (8.23,5.98) {B\quad Transposing the graph};
\draw[line width=.3pt] (7.90,2.63)--(7.90,6.15);
\draw[line width=.3pt] (.10,2.49)--(16.15,2.49);

\node[scalar] (a1) at (0.90,4.93) {1};
\node[scalar] (a2) at (3.64,4.16) {2};
\node[scalar] (a3) at (6.53,4.93) {3};
\draw[arc] (a1) to[bend left=12] (a2);
\draw[arc] (a1) to[bend right=12] (a2);
\draw[arc] (a1) to[bend left=8] (a3);
\draw[arc] (a2) -- (a3);
\node[note,above=3pt] at (a3.north) {$c$};
\node[note,below=3pt] at (a2.south) {$a,\,b$};
\node[note] at (3.76,2.99) {$2=1+1,\quad 3=2+1,\quad L(\{2,3\})=2$};

\node[scalar] (b1) at (8.98,4.93) {1};
\node[scalar] (b2) at (11.72,4.16) {2};
\node[scalar] (b3) at (14.61,4.93) {3};
\draw[arc] (b2) to[bend right=12] node[pos=.41,above=0pt,edgeword] {$U$} (b1);
\draw[arc] (b2) to[bend left=12] node[midway,below=1pt,edgeword] {$U$} (b1);
\draw[arc] (b3) to[bend right=8] node[pos=.48,above=1pt,edgeword] {$c$} (b1);
\draw[arc] (b3) -- node[midway,below=1pt,edgeword] {$c$} (b2);
\node[note,above=3pt] at (b1.north) {$UUc=abcabcc$};
\node[note,below=3pt] at (b2.south) {$U=(ab)c$};
\node[note,above=3pt] at (b3.north) {$c$};
\node[note] at (12.08,2.99) {$M(2,2,3)= (3-1)+2=4$};

\node[heading] at (.10,2.12) {C\quad One run per symbol};
\node[atom] (x) at (.92,1.43) {$a$};
\node[atom] (y) at (.92,.45) {$b$};
\node[atom] (z) at (.92,-.53) {$c$};
\node[word] (xx) at (3.50,1.43) {$aa$};
\node[word] (yy) at (3.50,.45) {$bb$};
\node[word] (zz) at (3.50,-.53) {$cc$};
\node[word] (xxyy) at (6.62,.95) {$aabb$};
\node[word] (zzz) at (6.62,-.53) {$ccc$};
\node[word] (last) at (9.72,.43) {$aabbccc$};
\foreach \src/\dest in {x/xx,y/yy,z/zz} {
  \draw[arc] (\src) to[bend left=13] (\dest);
  \draw[arc] (\src) to[bend right=13] (\dest);
}
\draw[arc] (xx)--(xxyy);
\draw[arc] (yy)--(xxyy);
\draw[arc] (zz)--(zzz);
\draw[arc] (z.south east) .. controls (2.0,-1.29) and (5.35,-1.29) .. (zzz.south west);
\draw[arc] (xxyy)--(last);
\draw[arc] (zzz)--(last);
\node[align=left,anchor=west,font=\small,inner sep=0pt] at (11.40,.43) {
  $\ell(2)+\ell(2)+\ell(3)=4$\\[2pt]
  $+\;2$ assembly steps between runs\\[3pt]
  $\operatorname{ASI}(aabbccc)=6$
};
\end{tikzpicture}
}%
\caption{Theorem~\ref*{as:transposition} and Proposition~\ref*{as:blockprop} for two copies each of $a$ and $b$ and three of $c$. \textbf{A.} Attach $a,b$ to vertex $2$ and $c$ to vertex $3$. Each arrow represents one operand use. \textbf{B.} Read the graph from $3$ to $1$. Vertex $2$ assembles $U=abc$ and sends it twice to $1$, which also receives $c$ directly from $3$. At vertex $1$ the order is free. Choosing $U,U,c$ yields the four successive assembly steps $ab$, $abc$, $abcabc$, $abcabcc$. \textbf{C.} For the prescribed runs each rectangle represents one assembly step. Four assembly steps build the unary runs and two combine them into $aabbccc$.}\label{fig:transposed-word}
\end{figure}
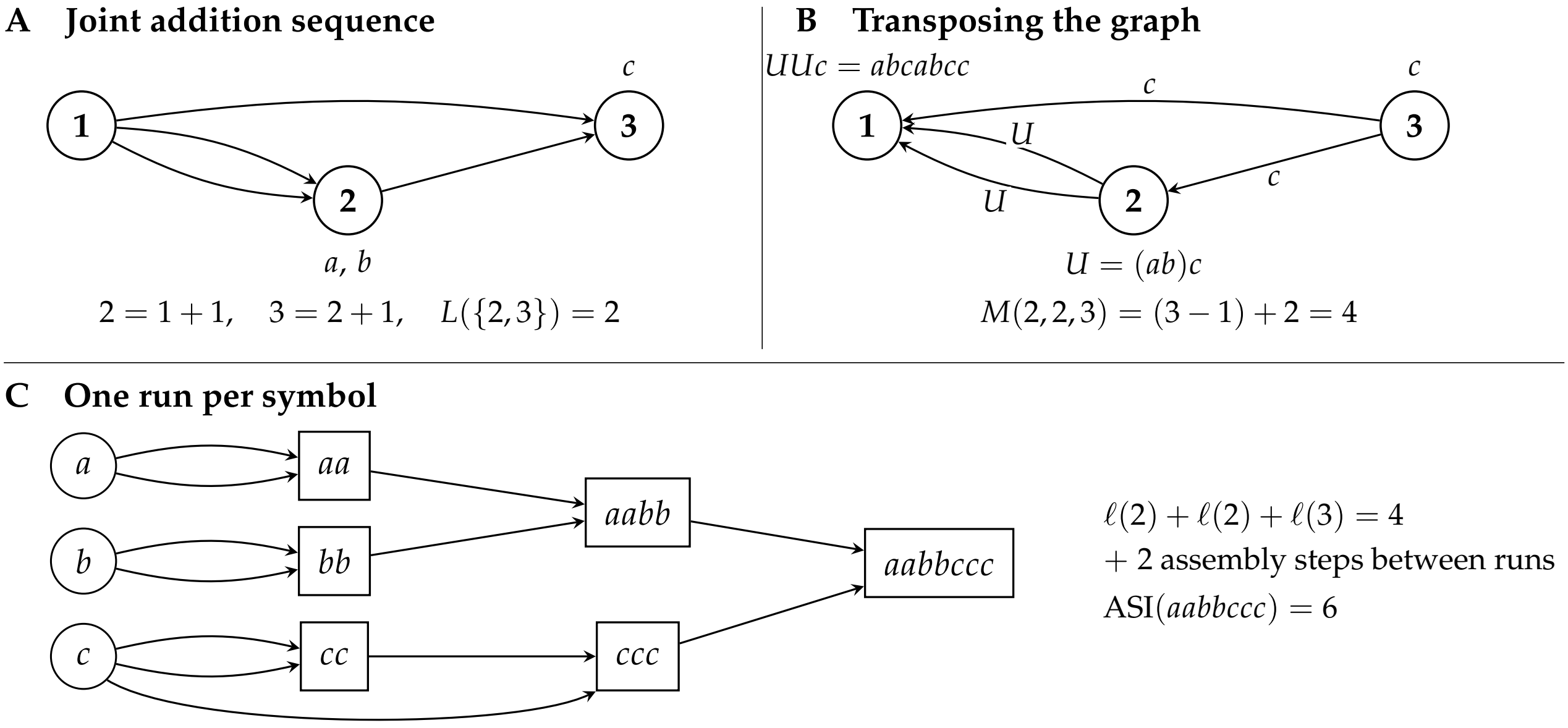

Figure~\ref{fig:transposed-word} compares the two results for counts $(2,2,3)$. Two additions suffice to reach both $2$ and $3$, while one addition can reach at most $2$. Transposing this shortest addition sequence therefore gives the minimum of four assembly steps. With one run per symbol, Proposition~\ref{as:blockprop} gives six.

For example, $1,2,3,6,9$ is shortest for $\{6,9\}$ (the target $9$ alone
needs four steps). Its transposition permits the five concatenations
$ab,\ abb,\ ababb,\ (ababb)^2,\ (ababb)^3$, where $ababb=(ab)(abb)$.
The resulting string contains six copies of $a$ and nine of $b$, and
$M(6,9)=\ell(15)=5$. Indeed, a four-step chain for $15$ would need $7$ and $8$ in its first three steps, whereas reaching $8$ takes all three doublings. Equation~\eqref{as:ordered} instead gives eight for
$a^6b^9$. \begin{table}[htbp]
\centering
\caption{Reading the addition sequence $1,2,3,6,9$ in reverse. Attach a symbol $a$ at the target $6$ and a symbol $b$ at $9$. Each row hands its assembled string to each of its scalar operands. A repeated operand receives it twice.}\label{as:trace}
\small
\begin{tabular}{@{}c l l c@{}}
\toprule
Vertex & Contributions received & String passed back & New assembly steps\\
\midrule
$9=6+3$ & $b$ & $b$ & 0\\
$6=3+3$ & $a,b$ & $ab$ & 1\\
$3=2+1$ & $ab,ab,b$ & $W=(ab)(abb)$ & 2\\
$2=1+1$ & $W$ & $W$ & 0\\
$1$ & $W,W,W$ & final string $W^3$ & 2\\
\bottomrule
\end{tabular}
\end{table}

More generally, for a string $v$ of length $N$ the excess over the scalar
minimum splits into two nonnegative integers:
\[
 \operatorname{ASI}(v)-\ell(N)
   =\big[M(\operatorname{Par}(v))-\ell(N)\big]
    +\big[\operatorname{ASI}(v)-M(\operatorname{Par}(v))\big].
\]
The first term is the cost imposed by the counts. For a string with one run per symbol, the second term is given by
\[
  \operatorname{ASI}(\sigma_1^{n_1}\cdots \sigma_q^{n_q})-M(\mathbf n)
       =\sum_{i=1}^q\ell(n_i)-L(\{n_1,\ldots,n_q\}).
\]
For example, $(ab)^{2^t}$ costs $t+1$ assembly steps and $a^{2^t}b^{2^t}$ costs $2t+1$ for every $t\ge0$. Their symbol frequencies are identical and give one bit of empirical single-symbol entropy. Different costs at fixed composition are documented in the assembly literature \cite{kempes25}. An unbounded gap also follows from Arnold and Brlek's chain length for the Thue--Morse strings \cite{arnoldbrlek89}, as detailed in Supplement~S1. The formula above quantifies the penalty for a specified block arrangement for every positive count vector.

\paragraph{}
In an increasing addition sequence the last required value $m=\max T$ can be taken as the last step. Its two operands give an recurrence:
\[
 L(T)=
 \begin{cases}
 0,& T\subseteq\{1\},\\
 1+\displaystyle\min_{1\le u\le\lfloor m/2\rfloor}
 L\big((T\setminus\{m\})\cup\{u,m-u\}\big),&m>1 .
 \end{cases}
\]
Indeed, deleting the last addition leaves a plan for the displayed set. Conversely, every plan for that set can be followed by $u+(m-u)$. All successor sets have smaller maxima. Recording a minimizing split recovers an addition circuit; transposing it produces the string. Even when $T$ begins as a singleton the recursion creates sets with several targets. This explains why a common recurrence need not imply a common decision complexity.

\begin{corollary}
A decision consequence of transposition.
Given the positive counts of a variable number of symbols and a budget $b$, all written in binary, deciding whether some string of that composition has assembly index at most $b$ is NP-complete.
\end{corollary}
\begin{proof}
From an addition-sequence instance $(T,k)$ form one symbol per distinct value of $T$ and set $b=k+|T|-1$. Theorem~\ref{as:transposition} preserves both answers. The nonempty addition-sequence problem with binary targets is NP-complete \cite{downey}. For membership, separate binary chains for the counts give an addition sequence with at most the sum of their lengths, polynomial in the bit lengths in the input. A certificate lists the operands of an addition sequence; the verifier tests its length and required outputs. It need not expand the potentially exponential string.
\end{proof}
This reduction uses a variable number of symbols. It does not establish
hardness for a fixed number of counts, including a single scalar target.
The problem in which the whole string is given explicitly, rather than just
its counts, has a different input and is treated by Masierak~\cite{masierakasi}.

\section{Composition and entropy of minimum-ASI strings}
\label{as:balance}
For $N=qm+r$, $m\ge1$ and $0\le r<q$, the lowest cost of a string whose $q$
positive counts differ by at most one is
\begin{equation}\label{as:balanced}
 B_q(N)=q-1+\ell(m)+\mathbf 1_{\{r>0\}} .
\end{equation}
Indeed $L(\{m,m+1\})=\ell(m)+1$: a sorted plan must first reach $m$, and
adding $1$ suffices thereafter. Build the block $u=\sigma_1\cdots \sigma_q$ from
left to right, form $u^m$ along a shortest chain for $m$, and, if $r>0$,
append the retained prefix of length $r$. In particular,
$\operatorname{ASI}(u^m)=q-1+\ell(m)$ whenever the symbols of $u$ are
distinct. This describes the best attainable order; many other orders have
the same counts.

Bieniawski et al.\ tabulated the entropy of the most balanced minimum-cost binary strings through length $65$ \cite{rsos}. We now determine the optimum for an infinite family. Throughout, entropy means the empirical single-symbol entropy of a string,
$\mathcal{H}(\mathbf n)=-\sum_{i=1}^q (n_i/N)\log_2(n_i/N)$ in bits per symbol.
It depends only on the counts and does not require a probability model
for the source of the string. On two symbols, define $k_*(N)$ to be the largest feasible minority count
in a length-optimal string, for $N\ge2$. Theorem~\ref{as:transposition} gives
\begin{equation}\label{as:kstar}
 k_*(N)=\max\{1\le k\le\lfloor N/2\rfloor:
                    1+L(\{k,N-k\})=\ell(N)\}.
\end{equation}
The operands of the last addition in a shortest chain for $N$ give a feasible pair: the prefix costs $\ell(N)-1$ and its transposition supplies a string of cost $\ell(N)$. Since the binary Shannon entropy
$h_2(p)=-p\log_2p-(1-p)\log_2(1-p)$ increases up to $1/2$, its maximum
among length-optimal binary strings is $\mathcal{H}_{\max}(N)=h_2(k_*(N)/N)$.
Equation~\eqref{as:balanced} decides whether the most even split is feasible;
Equation~\eqref{as:kstar} finds the best split even when it is not.

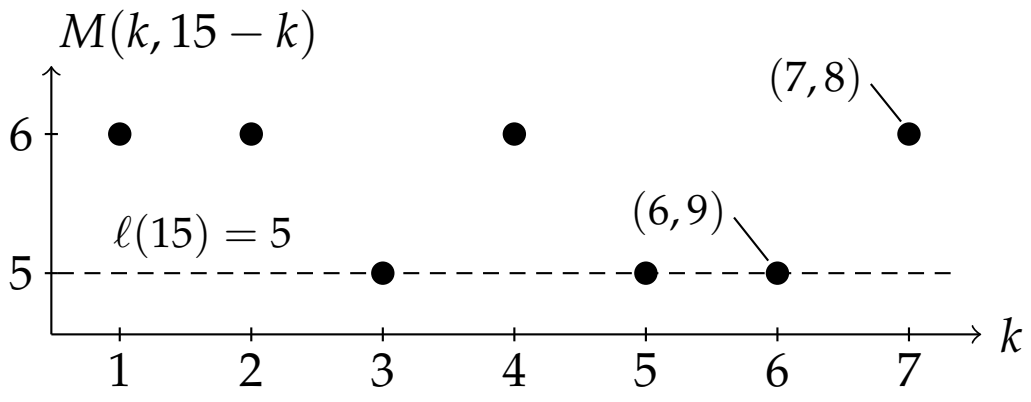
\begin{figure}[htbp]
\centering
\begin{tikzpicture}[x=.87cm,y=.92cm,font=\small]
 \draw[->] (.48,-.44)--(7.55,-.44) node[right]{$k$};
 \draw[->] (.48,-.44)--(.48,1.49) node[above right,inner sep=1pt]{$M(k,15-k)$};
 \foreach \k in {1,...,7}
   \draw (\k,-.39)--(\k,-.49) node[below,inner sep=2pt]{$\k$};
 \foreach \y/\v in {0/5,1/6}
   \draw (.53,\y)--(.43,\y) node[left,inner sep=2pt]{$\v$};
 \draw[densely dashed] (.53,0)--(7.35,0);
 \node[anchor=south west,inner sep=1.5pt,font=\footnotesize] at (.88,.04){$\ell(15)=5$};
 \foreach \x/\y in {1/1,2/1,3/0,4/1,5/0,6/0,7/1}
   \fill (\x,\y) circle (2.2pt);
 \draw[thin] (5.67,.40)--(5.93,.09);
 \node[anchor=east,inner sep=1.4pt,font=\footnotesize] at (5.68,.43){$(6,9)$};
 \draw[thin] (6.71,1.36)--(6.94,1.09);
 \node[anchor=east,inner sep=1.4pt,font=\footnotesize] at (6.72,1.39){$(7,8)$};
\end{tikzpicture}
\caption{Each dot gives the minimum assembly cost among orders with counts $(k,15-k)$. The dashed line marks the minimum at length 15. Of the three splits on this line, $(6,9)$ is the most balanced. The closest split overall, $(7,8)$, requires a sixth assembly step. Supplement~S2.1 gives a direct enumeration of the seven values.}\label{fig:entropy15}
\end{figure}

The length-$15$ example supplies a small test of what entropy measures here. Its length budget is five assembly steps. Moving one occurrence from the more frequent symbol to the less frequent one makes the counts as even as possible. Figure~\ref{fig:entropy15} gives the costs for every binary split. With free order the split $(6,9)$ costs five assembly steps and $(7,8)$ costs six. Collecting the symbols of the first split into two runs costs $1+\ell(6)+\ell(9)=8$.

To check the last point of the figure, observe that reaching $7$ requires four additions. After two additions the chain is either $1,2,3$ or $1,2,4$. Neither can produce $7$ at the next step. An addition sequence for $7,8$ must reach $7$ first, and $1,2,3,4,7,8$ attains the resulting bound. Thus the most balanced binary split available in five assembly steps is $(6,9)$. Its minority share is $2/5$, giving $\mathcal{H}_{\max}(15)=h_2(2/5)$. For a length with many candidate splits we need a way to exclude \emph{all} closer splits at once. The following proof uses the binary digits of the minority count to do so.

\begin{theorem}[]
An infinite family with maximal single-symbol entropy.
\label{as:product}
Let $1\le a<b$, $c=2^a+1$ and $N=c(2^b+1)$. Then
\[
 \ell(N)=a+b+2,\qquad k_*(N)=c2^{b-1},\qquad
 \mathcal{H}_{\max}(N)=h_2\!\left(\frac{2^{b-1}}{2^b+1}\right).
\]
One string attaining both optima is $\big[(01)^{2^{b-1}}1\big]^c$.
\end{theorem}
\begin{proof}
The four distinct set bits of $N$ have largest exponent $a+b$.
The classical classification of chains with at most one small step gives
$\ell(N)\ge a+b+2$ \cite{knuth,altman}. Build $01$ in one assembly step, double this block $b-1$ times, then append $1$. To make $c=2^a+1$ copies of the resulting block, use $a$ doublings and concatenate one retained copy. The total is $1+(b-1)+1+(a+1)=a+b+2$. Its minority count is $x=c2^{b-1}$.
A closer split would have minority $x+j$, $1\le j\le2^{a-1}<2^{b-1}$.
The bits of $j$ lie below both bits of $x$, so $x+j$ has at least three
set bits and largest exponent $a+b-1$. Hence $\ell(x+j)\ge a+b+1$.
The distinct larger count needs another addition and the transposition
another assembly step: the proposed split costs at least $a+b+3$.
\end{proof}

Thus $27$ and $45$ have the same maximal minority fraction $4/9$, despite
having different shortest lengths. If $a=b$, the carry changes the answer:
the split differing by one is feasible (Supplement). The Supplement also
establishes five families with imbalance three, evaluates further sparse
length families from \cite{rsos}, and gives the addition-sequence algorithm
and results for more than two symbols. In the binary enumeration,
$204$ of the $255$ lengths $2\le N\le256$ admit the most even split. All
$51$ exceptions in this range are odd. This last observation is specific to
the interval: at $N=382$, $\ell(N)=11$, $k_*=184$, and the equal split
requires $12$ assembly steps.

\subsection{Minimum cost for a prescribed number of distinct symbols}
\label{as:curves}
Fix a length $N$ and a number $q$ of distinct symbols, each of which must occur at least once. Both their counts and their order are free. Let $F_q(N)$ be the least attainable cost, for $1\le q\le N$. Theorem~\ref{as:transposition} gives
\[
 F_q(N)=q-1+
 \min_{\substack{1\le n_1\le\cdots\le n_q\\n_1+\cdots+n_q=N}}
 L(\{n_1,\ldots,n_q\}).
\]
Thus $F_q(N)-(q-1)$ is the least number of additions in a chain from which one can select $q$ terms of total value $N$, with repetition allowed. After $d$ additions every term is at most $2^d$. The inequality $N\le q2^d$ gives the lower bound $D_q(N)$, and the most even composition in~\eqref{as:balanced} gives an upper bound:
\[
  D_q(N):=q-1+\left\lceil\log_2(N/q)\right\rceil
      \ \le\ F_q(N)\ \le\ B_q(N).
\]

\begin{figure}[htbp]
\centering
\includegraphics[width=.92\linewidth]{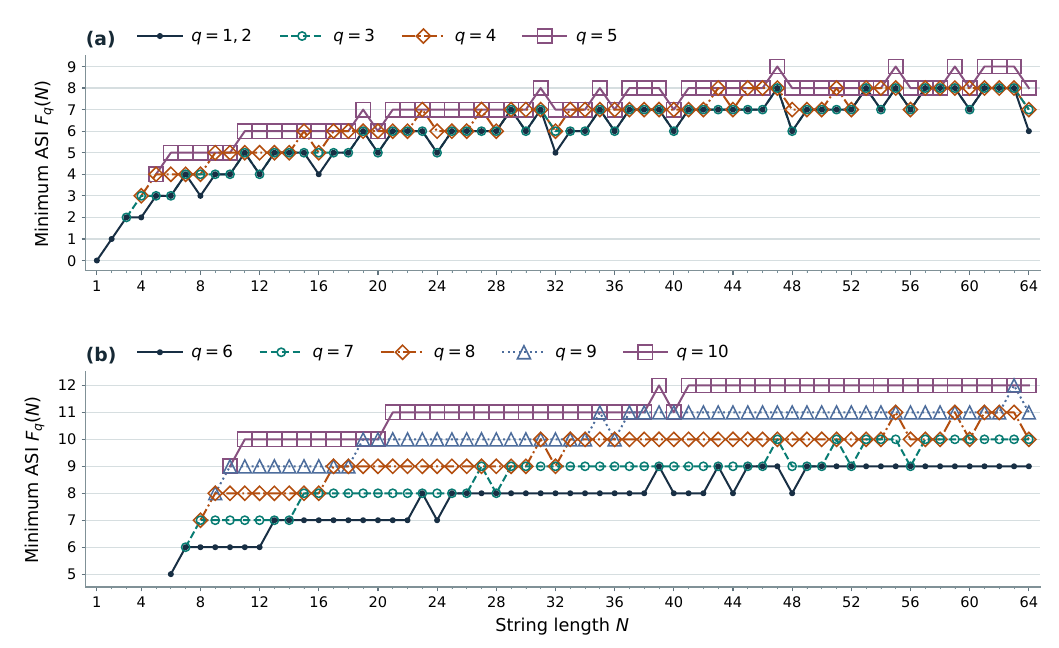}
\caption{Minimum assembly index of a string of length $N$ using $q$ distinct symbols. Each point is an minimum at an integer $N\ge q$. In the upper panel a single line represents both $F_1$ and $F_2$ on their common domain. Supplement~S5 gives a map of the differences from $\ell(N)$ and the full numerical table.}
\label{fig:curves}
\end{figure}

In Figure~\ref{fig:curves} all five of the first curves agree at four lengths: $F_1=\cdots=F_5=7$ for $N=29$ and $F_1=\cdots=F_5=8$ for $N\in\{53,57,58\}$. These are the only such lengths in $5\le N\le64$. For $q=10$, the only length through $64$ with $F_q(N)>D_q(N)$ is $39$. A string of length $40$ can therefore use ten symbols at a cost of $11$ assembly steps, whereas length $39$ requires at least $12$. The following result explains these drops.

\begin{theorem}[]
Minima in the first three doubling intervals.
\label{as:bands}
At $N=q$ one has $F_q(q)=q-1$. On the following intervals,
\[
 F_q(N)=D_q(N)+
 \begin{cases}
 0, & q<N\le2q,\\
 \mathbf 1_{\{4q-N=1\}}, & 2q<N\le4q,\quad q\ge2,\\
 \mathbf 1_{\{8q-N\in\{1,2,3,5,9\}\}}, & 4q<N\le8q,\quad q\ge5 .
 \end{cases}
\]
\end{theorem}
\begin{proof}
The cases $N=q$ and $q<N\le2q$ use respectively $q$ ones and a mixture of $N-q$ twos with $2q-N$ ones. For $2q<N\le4q$ start with $q$ fours. In the chain $1,2,4$ each four can be reduced by $2$ or $3$. Every deficit $h=4q-N<2q$ except $1$ is a sum of at most $q$ such reductions (use one three when $h$ is odd). The other two-addition chain, $1,2,3$, reaches at most $3q<4q-1$ with $q$ terms. At $h=1$, the chain $1,2,3,4$ supplies one three and $q-1$ fours.

For $4q<N\le8q$, put $h=8q-N$. In $1,2,4,8$ the positive reductions of an eight are $4,6,7$. The smallest sums in residue classes $0,1,2,3\pmod4$ are respectively $0,13,6,7$ (in particular $13=6+7$, whereas $1,5,9$ are impossible). Adding fours gives every subsequent sum in each class. Since $h<4q$, every such representation uses fewer than $q$ positive reductions. The gaps are therefore $1,2,3,5,9$. Any other three-addition chain ends at most at $6$ (its prefix ends in $3$ or in $4$). For these gaps $8q-h>6q$ when $q\ge5$, excluding all other chains of that length. Append $9=8+1$ to permit a reduction of $-1$. The five gaps now have representations $4-1-1-1$, $4-1-1$, $4-1$, $6-1$ and $6+4-1$, each changing at most four of the original $q$ eights. This attains the asserted costs.
\end{proof}

In particular, $F_q(4q-1)=q+2$ and $F_q(4q)=q+1$ for every $q\ge2$. At $N=4q$ an optimal string is $u^4$, where each symbol occurs once in $u$. Figure~\ref{fig:curves} shows the resulting one-step drop at successive pairs of lengths $(23,24),\ldots,(39,40)$ for $q=6,\ldots,10$. Supplement~S5 lists every departure from $D_q(N)$ for these five curves through $N=64$, including the portion beyond the range of the theorem. Supplement~S5.2 also gives an test for attaining the growth bound when $3q2^d/4<N\le q2^d$ ($d\ge2$), with the example $F_8(127)=12$, $F_8(128)=11$.

\subsection{Alphabet size, binary weight and the six extended curves}
\label{as:extended}
A short binary expansion can determine the minimum without a chain search. In the following result $w(N)$ is the number of ones in the binary expansion of the length, irrespective of the alphabet used by the string.
\begin{theorem}
\label{as:weight-threshold}
For all $N\ge q\ge2$,
\[
 w(N)\le 1+w(q-1)\quad\Longrightarrow\quad
 F_q(N)=q-1+\lceil\log_2(N/q)\rceil=D_q(N).
\]
For every $q\ge2$ and $j\ge0$, the length $N=(4q-1)2^j$ has weight $2+w(q-1)$ and satisfies $F_q(N)=D_q(N)+1$.
\end{theorem}
\begin{proof}
Put $d=\lceil\log_2(N/q)\rceil$, $P=2^d$ and $N=mP+r$, with $0\le r<P$. The ladder $\bigl(2^i\bigr)_{i=0}^d$ supplies a sum of $m+w(r)$ powers by taking $m$ copies of $P$ and the binary expansion of $r$. Splitting any summand greater than one into equal halves raises the number of summands by one, up to $N$. Thus $m+w(r)\le q$ suffices. If $m=q$, then $r=0$. Otherwise $m\le q-1$, and $m-w(m)$ is nondecreasing since $w(m+1)\le w(m)+1$. Whenever $m+w(r)\ge q+1$, the disjoint binary positions of $mP$ and $r$ give
\[
 w(N)=w(m)+w(r)\ge q+1-[m-w(m)]\ge 2+w(q-1).
\]
Under the hypothesis the ladder therefore suffices and costs $d$ additions.

For sharpness set $P=2^{j+2}$. The length $(4q-1)2^j=(q-1)P+3P/4$ exceeds $3qP/4$. Any first departure from the binary ladder, immediately after $2^i$, gives at most $3\cdot2^{i-1}$. Even doubling at every later step then reaches at most $3P/4$. The sum would be at most $3qP/4$. The pure ladder, on the other hand, requires at least $q+1$ summands: merging equal powers below $P$ leaves $(q-1)+w(3P/4)=q+1$. Insert the single addition $3P/4=P/2+P/4$ in the ladder before $P$. The resulting chain supplies $q-1$ copies of $P$ and one of $3P/4$, attaining the next budget. The length has weight $w(q-1)+2$.
\end{proof}
For example, $196=64+64+64+4$ gives $F_4(196)=9$, whereas lengths $15,30,60,120,240$ each exceed $D_4$ by one.

\begin{figure}[htbp]
\centering
\includegraphics[width=.94\linewidth]{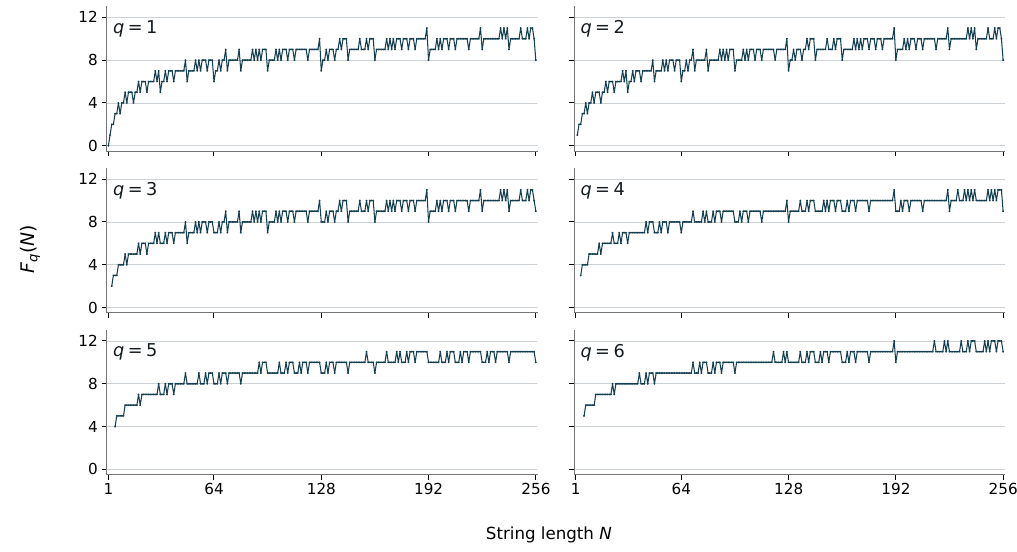}
\caption{Minima at each integer length $q\le N\le256$, with the same axes in all six panels. The curves for one and two symbols agree on their common domain. The curve for three symbols leaves them precisely at the admissible powers of two. Supplement~S5 tabulates the values and maps the excess over $\ell(N)$.}
\label{fig:extended256}
\end{figure}

The vertical distance between adjacent curves has a direct interpretation. For $1\le q<N$, adding one required symbol changes the optimum by zero or one. Equality $F_{q+1}(N)=F_q(N)$ holds when some optimal profile on $q$ symbols has a unique largest count. Splitting that count into the two operands of its final addition pays for the extra symbol. Thus $F_4(196)=9$ and $F_5(196)=10$ imply that the maximum count is repeated in \emph{every} optimal four-symbol profile of length~196.

Away from powers of two the excess satisfies the sharp bound
\[
 0\le F_q(N)-\ell(N)\le q-1-\lfloor\log_2(4q/3)\rfloor
 \qquad (N\ge q\ge2).
\]
Every admissible $N=3\cdot2^k$ attains the upper bound. At powers of two the excess equals $q-1-\lfloor\log_2 q\rfloor$. In particular, an excess of three for $q=6$ is possible only at a power of two. Supplement~S5 proves these bounds by expanding the last additions of a shortest scalar chain.

The six-symbol curve lies strictly above $\ell(N)$ at every $6\le N\le256$ in Figure~\ref{fig:extended256}. Extending the search through 465 gives the first common point of all six curves, $F_1(465)=\cdots=F_6(465)=12$. Seven doublings through $128$ supply the counts $(1,16,64,128,128,128)$, and transposition contributes five more assembly steps. Exhausting the smaller scalar budgets yields $\ell(465)=12$. The two enlarged searches and the histogram of excesses are given in Supplement~S5.

\section{Minima across dyadic bands and alphabet sizes}\label{as:fullbands}
The right endpoints of the flat portions of the growth bound have a simple origin. After $d$ additions the largest available count is $P=2^d$, so $q$ symbols can contribute at most $qP$ positions. Each length in $qP/2<N\le qP$, $d\ge1$, has the same lower bound $D=q-1+d$ of Section~\ref{as:curves}. Write $E_q(N)=F_q(N)-D$ for the excess cost on this band. The issue is to characterize the lengths attaining $D$ and those requiring an additional assembly step.
\subsection{The smallest alphabet forcing the binary formula}
Start with the chain of powers of two up to $P$. To write $N$ with the fewest terms of this chain, combine equal smaller powers until the remainder has distinct binary digits. The minimum number of summands is $f_P(N)=\lfloor N/P\rfloor+w(N\bmod P)$. If this is at most $q$, split powers into halves until there is one count per symbol. This proves $F_q(N)=D$. When the test fails, another chain of the same length might still succeed. The size of the alphabet determines whether this is possible.
\begin{theorem}
\label{as:threshold9}
For every $d\ge4$, the least integer $T_d$ for which the following formula holds throughout the band for every $q\ge T_d$ is
\[
 T_d=\lfloor5d/2\rfloor-3,\qquad
 F_q(N)=D+\mathbf1_{\{f_P(N)>q\}} .
\]
At $q=T_d-1$ one length achieves $D$ despite $f_P(N)>q$, namely $N_*=(q-d+2)P-1$. At $q=T_d-2$ the full formula holds for even $d$. For odd $d$ the sole discrepancy is again $N_*=(q-d+2)P-1$.
\end{theorem}
\begin{proof}[Proof of the upper threshold]
A competing chain has $d$ additions and must reach above $P/2$, the lower bound for the mean count. This leaves little room to depart from doubling. Every available term has binary weight at most two. A chain exceeding $5P/8$ can only follow the powers of two, or follow them to some $B$ before switching to $3B/2,3B,\ldots,3P/4$ (Supplement~S9.1).

To bound what $q$ terms can produce, charge each copy of a power $U$ one unit and each set bit in the remainder $\alpha\ge1$ units. A binary carry never increases the charge $g(x)=\lfloor x/U\rfloor+\alpha w(x\bmod U)$, so $g(N)$ is at most the sum of the charges. On the chain switching at $B$, take $U=P/4$ and $\alpha=3/2$. Each term costs at most three, yielding $4f_P(N)\le3q+5d/2$. For chains ending at or below $5P/8$, $U=P/8$ and $\alpha=1$ give a charge of at most five and $8f_P(N)\le5q+7d-4$. In either case $f_P(N)\ge q+1$ forces $q<T_d$. Supplement~S7.1--S7.2 derives both inequalities, proves that doubling once more covers the missing lengths, and constructs and isolates the boundary exceptions.
\end{proof}
At $d=4$ the threshold is seven symbols. At six symbols, $63=3\cdot16+8+4+2+1$ needs seven terms on the binary chain. Yet $1,2,3,6,12$ supplies six counts, since $63=5\cdot12+3$. Both chains have four additions, so $F_6(63)=5+4=9$. This is the exception $N_*$ in the theorem. At $d=32$ the binary calculation applies to every length $77\cdot2^{31}<N\le330\,712\,481\,792$ for $q=T_{32}=77$, deciding between $108$ and $109$ assembly steps.

\begin{figure}[htbp]\centering
\includegraphics[width=.94\linewidth]{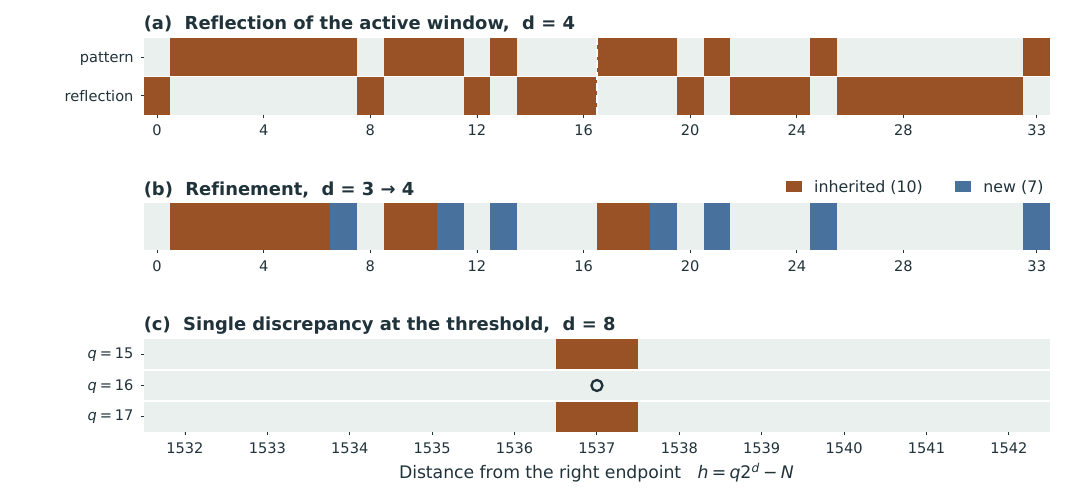}
\caption{Excess above the growth bound after aligning the right band edges. (a) Reflection exchanges the upper and lower levels in the 34-point active window for $d=4$. (b) The ten inherited and seven additional upper points give the pattern at $d=4$ from $d=3$. (c) At $d=8$ only $q=16$ among the three displayed alphabets loses the upper point at $h=1537$.}\label{fig:wave9}
\end{figure}

Figure~\ref{fig:wave9}(c) shows the same phenomenon at $d=8$, $T_8=17$. At distance $h=qP-N=1537$ from the right edge the pairs $(N,E_q(N))$ for $q=15,16,17$ are $(2303,1),(2559,0),(2815,1)$. At the middle point the chain $1,2,3,6,12,24,48,96,192$ supplies $2559=13\cdot192+48+12+3$ in sixteen terms. Thus $F_{16}(2559)=15+8=23$, although $f_{256}(2559)=17$.
\subsection{Reflection, refinement and the width of a plateau}
To compare different curves at their right edges, write the distance as $h=qP-N=jP-r$ with $0\le r<P$. Then $N=(q-j)P+r$, so $f_P(N)=q-j+w(r)$. The condition $f_P(N)>q$ reduces to $w(r)>j$ and $q$ disappears. Define
\[
 \mathcal{A}_d=\{jP-r:1\le r<P,\ 1\le j<w(r)\},\quad
 M_d=(d-2)P+1,\quad e_d(h)=\mathbf1_{\mathcal{A}_d}(h).
\]
Under Theorem~\ref{as:threshold9}, $E_q(qP-h)=e_d(h)$. The largest possible $j=d-1$ forces $r=P-1$, giving $\max \mathcal{A}_d=M_d$. The whole interval $[0,M_d]$ fits in the band for $q\ge T_d$. In increasing order of $N$, lengths before this window therefore form a plateau at $D$. Theorem~\ref{as:bands} covers the first three bands.
\begin{theorem}
Reflection and run lengths.
\label{as:reflection9}
For $0\le h\le M_d$, $e_d(h)+e_d(M_d-h)=1$. On each level in this window there are precisely $2^{d-t-1}$ maximal constant runs of width $2^t-1$ for $1\le t\le d-1$. Each upper point $h$ at scale $d$ gives the two upper points $2h-1,2h$ at scale $d+1$. The additional upper points are $2(w(r)P-r)-1$ for $1\le r<P$.
\end{theorem}
Reflection sends $(j,r)$ to $(d-1-j,P-1-r)$. Complementing the $d$ binary digits sends $w(r)$ to $d-w(r)$, reversing the comparison $w(r)>j$. Refinement replaces $r$ by $2r$ or $2r+1$. Appending a zero preserves the weight, whereas appending a one crosses the threshold at $w(r)=j$. Supplement~S7.3 counts runs by the second-lowest set bit of their first residue. The binomial formula for a subinterval is given in Supplement S7.4. Summing the $w(r)-1$ choices of $j$ over nonzero residues gives $|\mathcal{A}_d|=(d-2)2^{d-1}+1$ upper points per full band.
\par
A different width is obtained when $q$ is fixed and the left endpoint $q2^k$ moves outwards. Let $W(q)$ denote the eventual number of consecutive lengths starting at $q2^k+1$ with cost $q+k$. Supplement~S6 proves
\[
 W(1)=2,\qquad
 W(q)=(2+\mathbf1_{\{3\mid q\}})2^{\lfloor q/2\rfloor}-2\qquad(q\ge2).
\]
Thus $W(6)=22$, $W(7)=14$, and in general $W(6j)-W(6j+1)=8^j$ for $j\ge1$. The factor for multiples of three comes from chains switching to $3\cdot2^i$. For instance, for sufficiently large $k$, $6Q+15$, $Q=2^k$, can use four copies of $3Q/2$ and the counts $12,3$. Finite widths can be greater than the eventual width. For ten symbols $F_{10}(641)=\cdots=F_{10}(750)=16$, a width of 110. The next corresponding plateau, at $1281,\ldots,1342$, has width 62, equal to $W(10)$.
\subsection{Frequency of lengths attaining the growth bound}
Let $C_q(d)$ count the lengths in the band for which $F_q(N)=D$. For each fixed $q$, $C_q(d)$ is eventually a polynomial in $d$. For $m=\lfloor q/2\rfloor\ge2$ its leading term is $d^m/m!$ at even $q$ and $2d^m/m!$ at odd $q$. To see the origin of polynomiality, each qualifying chain has at most two departures from doubling. Its admissible sums can be encoded by boundedly many bit positions and inequalities between their differences. After eliminating the chain variables, counting the possible gaps between occupied positions gives a finite sum of binomial polynomials (Supplement~S9).
\begin{center}\begin{tabular}{rll}\toprule
$q$ & Number $C_q(d)$ & Range\\\midrule
4 & $(d^2+5d-2)/2$ & $d\ge3$\\
5 & $d^2+2d-1$ & $d\ge4$\\
6 & $(d^3+6d^2-d+36)/6$ & $d\ge2$\\
7 & $(d^3+3d^2-13d+57)/3$ & $d\ge4$\\
8 & $(d^4+2d^3+47d^2-146d+600)/24$ & $d\ge5$\\\bottomrule
\end{tabular}\end{center}
The six- and eight-symbol rows share a binary pattern. Let $\mathcal P_e$ consist of positive numbers below $2^e$ whose set bits form two disjoint adjacent pairs, allowing the pairs to touch. Among lengths that the binary ladder misses, the additional hits at $q=6$ are $3P+\mathcal P_d$; at $q=8$ they are $33P/8+\mathcal P_{d-3}$ and $9P/2+\mathcal P_{d-1}$. For $d=10$ these sets add respectively 28 hits and $10+21$ hits. The classifications for $q=4,\ldots,8$ use a gap-compression lemma and a finite exhaustive verification (S9).
\par
The same chain-count argument shows that, for fixed $q$ and any fixed extra budget $t$, only polynomially many lengths per band cost at most $D+t$. Indeed, at scale $d+t$ only boundedly many steps depart from doubling (S8), and a fixed chain supplies at most $(d+t+1)^q$ ordered selections of counts. Their fraction among the $q2^{d-1}$ lengths tends to zero.
\par
To describe the effect of increasing the active alphabet, let $q$ grow with $d$ and draw one integer length uniformly from the $q2^{d-1}$ lengths in the band. Each length counts once, whatever the number of strings of that length.
\begin{theorem}
\label{as:phase9}
If $q/d\to c>0$ as $d\to\infty$, then for each fixed integer $t\ge0$,
\[
 \lim_{d\to\infty}\Pr\{E_q(N)\le t\}
 =\left[2^{t+1}\!\left(1-\frac{1}{2c}\right)-1\right]_0^1,
 \qquad [x]_0^1=\min(1,\max(0,x)).
\]
\end{theorem}
A typical residue uses about $d/2$ ones. On the binary ladder, supplying these lower bits leaves about $q-d/2$ counts for large powers, each at most $2^{d+t}$. This suggests the cutoff $2^{d+t}(q-d/2)$. S8 also rules out a systematic gain from other chains. To finish above $P/2$ in $d+t$ additions, a chain can depart from doubling only a bounded number of times for fixed $t$. There are polynomially many such chains. Counting binary sums within their doubling runs shows that, for $\epsilon>0$, only an exponentially small fraction of lengths can use fewer than $(1/2-\epsilon)d$ counts below $P/d^2$. Conversely the binary ladder covers almost all lengths in the band below $2^{d+t}(q-(1/2+\epsilon)d)$. Dividing by $qP$ and letting $\epsilon$ decrease to zero gives the claimed fraction of the band.
The counting estimates are proved in Supplement~S8.1.
\par
For $c\le1/2$, the fraction within any fixed additional budget tends to zero. At $c=2/3$ the fraction with excess two tends to one. For $c>1$ the limiting fraction at the growth bound is $1-1/c$. Uniform pointwise agreement with the binary formula requires the distinct sharp threshold in Theorem~\ref{as:threshold9}. With $d=16$, the measured floor fractions for $q=24,32$ are $328\,611/786\,432$ and $589\,833/1\,048\,576$; the limiting fractions along the corresponding ratios are $1/3$ and $1/2$.
\subsection{Finite grids and the first two-step excess}
\label{as:largegrid9}
\begin{figure}[htbp]\centering
\includegraphics[width=.94\linewidth]{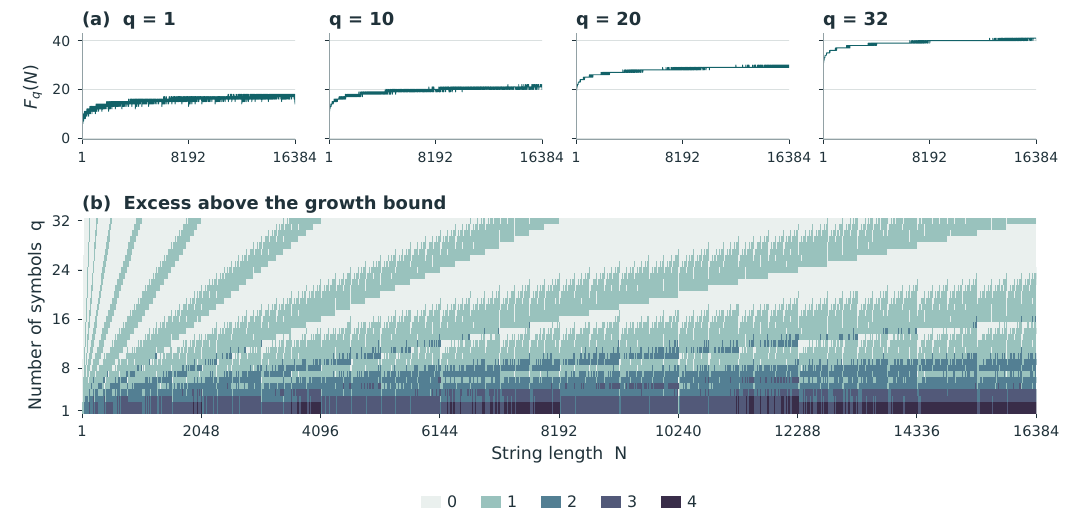}
\caption{Minimum assembly costs through $N=16\,384$. (a) Four active alphabet sizes on a common vertical scale. (b) Each row gives $F_q(N)-D_q(N)$ for one value of $q$. Columns contain only admissible pairs $N\ge q$. The integer values are tabulated in the companion archive.}\label{fig:grid9}
\end{figure}

Figure~\ref{fig:grid9} shows four curves in absolute units and all 32 curves after subtraction of their growth bound. The complete grid $1\le q\le32$, $q\le N\le16\,384$ has 523\,792 entries. For $q\ge4$ all 474\,643 costs agree between a search over all sums along each chain and a separate target-by-target search. For $q\le3$ we use the identities in S5 and the scalar catalogue \cite{oeis3313}; the scalar search also covers $N\le4096$. A separate test of equality with $D_q$ agrees for the entire grid. Extending $q=17,\ldots,22$ to $N=32\,768$ adds 98\,304 entries beyond the main grid. Supplement~S10 specifies the data and finite checks.
\par
All entries with $17\le q\le32$ in the main grid lie at $D_q$ or $D_q+1$. In the extended grid the first excess of two occurs at $N=30\,719$ for $q=17$ and already at $18\,431$ for $q=18$. Both minima are 29 with lower bound 27. For the same length $18\,431$ the seventeen-symbol minimum is 28. Thus the additional symbol advances the first two-step excess by $12\,288$ lengths. For each active alphabet size $25\le q\le32$, precisely 3084 entries of the main grid exceed $D_q$, all by one. This equality counts the complete upper sets through $d=9$; the part of the next band in the window contains no upper point.

\FloatBarrier
\section{Doubling symbol counts and string length}
\label{bridge:sec}
Suppose one symbol occurs $n$ times and another $2^h n$ times. Any addition sequence must first reach $n$ and then grow by a factor of $2^h$. The $h$ doublings that achieve this growth also supply all the intermediate powers of two times $n$. This gives a class of strings whose minimum assembly indices express the arithmetic cost of a doubling.
\begin{corollary}
A ladder of prescribed multiplicities.\label{bridge:ladder}
Suppose the set $T$ of distinct multiplicities of $q$ symbols satisfies
$\{n,2^h n\}\subseteq T\subseteq\{n,2n,\ldots,2^h n\}$, with $n\ge1$ and $h\ge0$. Interior rungs are optional and any rung may occur for several symbols. Then
\[
                         M(\mathbf n)=q-1+h+\ell(n).
\]
\end{corollary}
\begin{proof}
Let $j$ and $k$ be the positions of $n$ and $2^h n$ in an increasing addition sequence. Then $j\ge\ell(n)$ and $2^h n\le 2^{k-j}n$ because the maximum can at most double at each step. Thus $k\ge\ell(n)+h$. A shortest chain for $n$ followed by $h$ doublings reaches every required rung at that cost, including when $h=0$. Apply~\eqref{as:min}.
\end{proof}
To build a string attaining the bound, divide all counts by $n$. On the ladder $1,2,\ldots,2^h$, attach an output for each symbol to the rung bearing its reduced count. Transposition gives a motif in $q-1+h$ assembly steps. Raising the motif to its $n$th power costs another $\ell(n)$ assembly steps. Interior rungs are available as soon as both endpoints are required. Each additional symbol still contributes one assembly step through $q-1$.

For a fixed ladder, doubling all multiplicities changes only the term $\ell(n)$ to $\ell(2n)$. Thus an extra doubling can come at no additional cost even though the two target strings have different lengths.
\begin{example}
Doubling every count at the same cost.
The classical values $\ell(191)=\ell(382)=11$ \cite{knuth,cliftdouble} give $M(191,382)=M(382,764)=13$ by Corollary~\ref{bridge:ladder}. The motif $abb$ supplies the reduced multiplicities $(1,2)$. One may build it in two assembly steps and then take its 191st or 382nd power.
\end{example}

\subsection{The growth bound along a string orbit}
Now keep only the number $q$ of used symbols and allow the counts to change. At length $N\ge q$ write $d=\lceil\log_2(N/q)\rceil$, $D_q(N)=q-1+d$, and $E_q(N)=F_q(N)-D_q(N)$. Concatenating a string with itself costs one step, the increase in $D_q$ when $N$ doubles. Its excess can therefore only fall or stay constant. The following result determines whether it can first reach zero at a later doubling.

Write $K_q^{\rm str}(N)$ for the least $t\ge0$ at which $E_q(2^tN)$ takes its final value. This index exists because the excess is a nonincreasing sequence of nonnegative integers.

\begin{theorem}
Invariance of attainment of the growth bound.
\label{as:halving10}
For all $1\le q\le N$ and integers $t\ge0$,
\[
 E_q(2^tN)=0\quad\Longleftrightarrow\quad E_q(N)=0.
\]
If $E_q(N)\le1$, then $F_q(2^tN)=F_q(N)+t$ for every $t\ge0$. If an initial excess above one first falls to one at $t_0$, then $K_q^{\rm str}(N)=t_0$.
\end{theorem}
\begin{proof}
Monotonicity gives the forward construction from $N$ to $2N$. For the converse, $N=q$ already attains the bound by choosing $q$ ones. Assume $N>q$ and $E_q(2N)=0$. There is a chain $C$ of $d+1$ additions providing $q$ terms of sum $2N$. Since $2N>q2^d$, its maximum exceeds $2^d$. We construct a single chain $P$ of $d$ additions with two properties: it contains the half of every even term of $C$, and the mean of any two odd terms of $C$ (possibly equal) is a sum of one or two terms of $P$.

Supplement~S9.1 gives four possible shapes for $C$. It is a pure doubling ladder or its first departure from doubling takes the form $X=B+v$, with $B=2^u$ and $v$ a smaller power of two. There can be at most one further departure: either $X+B$ immediately, or $3Y/2$ following $l\ge1$ doublings to $Y=2^lX$, in which case $v=B/2$. All remaining steps are doublings of the current maximum.

\emph{Pure ladder or even $v$.} Every term after the initial $1$ is even. In the separated case the second departure is $3\cdot2^{l-1}X$, still even for $l=1$ because $X$ is even. Remove the initial $1$ and halve every remaining term. After $2=1+1$ no larger even term can use $1$ as an operand, since its other operand would have to be an odd term and only $1$ is odd. The shortened sequence is a chain and the sole odd-pair mean is $1$.

\emph{One departure or two adjacent departures, $v=1$.} Delete the last term. Every even term was obtained by doubling, so its half remains. The odd terms are among $1,X=B+1,Y=2B+1$. For distinct terms the possible means are
\[
 (1+X)/2=1+B/2,\qquad (1+Y)/2=X,\qquad (X+Y)/2=X+B/2.
\]
When $Y$ occurs, $X$ remains in $P$. For two identical odd terms the mean is that term; if deleted, it is the sum of its two original operands in $P$.

\emph{Two separated departures, $v=1$.} Now $B=2$, $X=3$ and $Y=3\cdot2^l$. If $l\ge2$, omit the doubling to $Y$, replace $3Y/2$ by $3Y/4=Y/2+Y/4$, and halve the subsequent suffix. The required halves are present, and the odd terms $1,3$ give means $1,2,3$. If $l=1$, the chain starts $1,2,3,6,9$ and then doubles. Delete its last term. Among $1,3,9$ the mean $5$ is $2+3$, the mean $9$ is $6+3$ if $9$ was deleted, and the other means $1,2,3,6$ are present. Every even term again has its half in $P$.

The selected terms of sum $2N$ contain an even number of odd terms. Pair them arbitrarily and use the preceding representations of the means; halve each even term separately. This expresses $N$ using at most $q$ terms of the \emph{same} chain $P$. If fewer than $q$ terms remain, at least one exceeds $1$, since $N\ge q$. Split it into its two operands in $P$ and continue to $q$ terms. Transposition gives $F_q(N)\le q-1+d$. Iteration proves the equivalence. A positive excess can never reach zero, so once it reaches one its value is permanent.
\end{proof}

For example, the chain $1,2,3$ supplies counts $(1,3,3,3)$ at length $10$. Pairing the odd counts gives means $2$ and $3=1+2$ on the shorter chain $1,2$. Splitting one $2$ restores four counts $(1,1,1,2)$ at length $5$.

At $q=4$, $N=1111$, the bound and the true cost are $12$ and $14$. At $2222$ they are $13$ and $14$. The excess first reaches one here, hence $K_4^{\rm str}(1111)=1$ and $F_4(2^t1111)=13+t$ for every $t\ge1$. There is also an equal-cost doubling $F_6(11133)=F_6(22266)=19$, beyond the $753$ doublings in Figure~\ref{fig:extended256}, each of which costs one additional assembly step.

For odd $1\le n<2^{14}$ and $2\le q\le\min(32,n)$, the theorem alone certifies $215\,990$ of $253\,696$ orbits from grid values (S11). Combining it with scalar lower bounds and the transfer identities for $q=2,3$ gives $227\,723$ indices (Supplement S11 and its Appendix A). Of these, $227\,573$ equal zero, $142$ equal one, and four each equal two and three. For $25\,973$ pairs these tests leave the index open.

For an initial excess above one, the string problem also admits an explicit stopping rule. Put $m=\lfloor\log_2 n\rfloor$ and let $a\ge0$ be an integer budget above $m+t$ at shift $t$. Set
\[
 G=4a+q-1,\qquad U=2^G-1,\qquad H_q=(2G+1)(m+U)+U.
\]
If some shift meets the budget $F_q(2^tn)\le m+t+a$, then shift $H_q$ meets it. To prove this one marks the $q-1$ final additions that sum the selected counts. A long run of unmarked doublings can be shortened while all marked additions still use available counts (Supplement S5.8). A second bound $T_q(n,a)\le m+O_{q,a}(1)$ for first attainment follows by tracing two paths through the graph of the chosen counts (Supplement S11.2).

Along consecutive lengths the behaviour is different. Appending a used symbol gives $F_q(N+1)\le F_q(N)+1$, whereas $F_q(2^k-1)-F_q(2^k)\to\infty$ for each fixed $q$ (S5). Thus the differences between consecutive lengths are never eventually periodic.

\subsection{Prescribed compositions and the cost of block order}\label{v13:fixed-section}
Fix a positive integer vector $\mathbf n=(n_1,\ldots,n_q)$, with $q\ge1$, and put $T=\{n_1,\ldots,n_q\}$ and $h=|T|$. Here $q$ counts distinct symbols, whereas $h$ counts distinct numerical multiplicities. A repeated count occurs once in $T$ but once per symbol in sums over $i$. All counts are now multiplied by the same $2^t$, with integer $t\ge0$; the order of a minimizing string may change with $t$.

Write $2^tT=\{2^tn:n\in T\}$ and $b_T(t)=L(2^tT)-t$. Prepending one doubling and scaling the entire addition sequence shows that $b_T$ is nonincreasing. It is integer-valued and bounded below by $\lambda(\max T)$, so its minimum is attained and then persists. Define
\[
 L_{\rm st}(T)=\min_{t\ge0}b_T(t),\qquad
 K_T=\min\{t\ge0:b_T(t)=L_{\rm st}(T)\}.
\]
For a singleton we write $\ell_{\rm st}(n)=L_{\rm st}(\{n\})$ and $K(n)=K_{\{n\}}$. These definitions distinguish eventual stabilization from an effective bound on when it starts.

\begin{theorem}
Effective stabilization of a prescribed composition.
\label{v13:fixed-composition}
For every positive count vector $\mathbf n$, the values $L_{\rm st}(T)$ and $K_T$ are effectively computable, and
\[
 M(2^t\mathbf n)=q-1+t+L_{\rm st}(T)\qquad(t\ge K_T).
\]
For $h\ge2$, let $m=\lambda(\max T)$ and let an explicit joint addition sequence certify an integer upper bound $A\ge L(T)$. The finite horizon $H_T$ of Supplement~S12.1 gives $K_T=0$ if $A=m$, and
\[
 K_T\le H_T(A-m-1)\qquad\text{if }A>m.
\]
For $h=1$, the scalar horizon in Appendix~A of the supplement applies.
\end{theorem}

The full arithmetic proof and the explicit formula for $H_T$ are in Supplement~S12.1; the string identity follows by transposition, \eqref{as:min}. For $h\ge2$, a flow argument at the first attainment of a lower normalized cost produces two paths ending at different prescribed outputs. The paths share no gate that doubles the immediately preceding value. Separate output expansions charge each selected carry budget once, and a Fibonacci growth estimate bounds the number of other additions. The result extends Corollary~\ref{bridge:ladder}, whose stronger closed formula holds at every shift for a dyadic ladder. The threshold $K_T$ depends on the distinct counts in $T$; repeating one of them for another symbol only changes the transposition term $q-1$.

For pairwise distinct symbols $\sigma_1,\ldots,\sigma_q$, define the additional cost of block order at scale $t$ by
\[
 \Delta_{\mathbf n}(t)=
 \operatorname{ASI}(\sigma_1^{2^tn_1}\cdots\sigma_q^{2^tn_q})-M(2^t\mathbf n).
\]
Proposition~\ref{as:blockprop} already gives its value at every scale as
$\sum_i\ell(2^tn_i)-L(2^tT)$. Once the joint and all scalar costs stabilize, this identity has a linear form.

\begin{corollary}
Linear penalty for block order.
\label{v13:block-order}
For every integer $t\ge\max\{K_T,K(n_1),\ldots,K(n_q)\}$,
\[
 \Delta_{\mathbf n}(t)
 =(q-1)t+\sum_{i=1}^{q}\ell_{\rm st}(n_i)-L_{\rm st}(T).
\]
The onset of this formula has a computable upper bound for every positive count vector.
\end{corollary}

Supplement~S12.2 gives the deduction from Proposition~\ref{as:blockprop} and the stabilization theorem. For $q\ge2$, the penalty therefore grows by $q-1$ at each sufficiently late doubling. The block string and an optimal ordering have the same empirical single-symbol entropy $\mathcal H(\mathbf n)$, which is also independent of $t$. This comparison concerns single-symbol frequencies; it makes no assertion about block entropy or an entropy rate. For $q=1$ the order penalty is zero at every shift.

\begin{example}
\label{v13:joint-example}
For $T=\{7,191\}$, the explicit chains and shift-invariant lower bounds in Supplement~S12.2 give $L_{\rm st}(T)=10$ and $K_T=1$. Consequently
\[
 \begin{gathered}
 M(7,191)=12,\qquad M(2^t7,2^t191)=11+t\quad(t\ge1),\\
 \Delta_{(7,191)}(t)=t+4\quad(t\ge1).
 \end{gathered}
\]
Allowing the two counts to vary at the same total length gives $F_2(2^t198)=9+t$ for every $t\ge0$, hence $K_2^{\rm str}(198)=0$. The prescribed-count threshold and the free-composition threshold need not agree.
\end{example}

\section{Discussion}
The prescribed-composition problem retains enough freedom to optimize the ordering. When each of the $q$ symbols occurs $n$ times, the gap between one run per symbol and an optimal arrangement is $(q-1)\ell(n)$ by Section~\ref{as:composition}. Section~\ref{v13:fixed-section} extends the eventual linear growth of this penalty to every positive count vector, with a computably bounded onset. Empirical single-symbol entropy stays fixed throughout the comparison and all simultaneous doublings. If only $N$ and $q$ are given, the choice of counts provides a second source of savings. The two-level band formula identifies those lengths whose counts can be supplied on a binary ladder at the growth bound. Just below the sharp threshold a nonbinary chain supplies a length missed by that test.

The two stabilization problems permit different choices. The prescribed set $T$ is scaled without changing its relative counts, whereas the minimization defining $F_q(2^tN)$ can select new counts at each shift. Example~\ref{v13:joint-example} separates their thresholds. The distinct-output carry argument applies to the first problem. Supplement~S12.3 also identifies a limit of the leafwise estimate: for capped power-of-two representations with $L$ terms, canonical term count $P$ and canonical minimum exponent $e_0$, the bound $e\ge e_0-(L-P)$ is sharp when $0\le L-P\le e_0$. Outside this range nonnegativity gives the trivial lower bound zero. Improving the estimate within its sharp range requires additional structural information; sharpness here concerns power-of-two representations, not the narrower class of optimal first-hit graphs.

Two limits explain different features of a plot of $F_q$. At fixed $q$ only polynomially many lengths per band attain the growth bound, while the band contains exponentially many integers as $d$ grows. For $q/d\to c>1$ the limiting fraction at the bound is positive. The threshold for agreement at every length grows faster, as $5d/2+O(1)$. This leaves open the finer structure of the exceptional lengths when the binary ladder describes almost all of a band. Along a single doubling orbit a separate question remains for the $25\,973$ pairs left undecided by the finite tests in Section~\ref{bridge:sec}.

\paragraph{Data availability.}
The article and its Supplementary Information specify the proofs, algorithms, ranges and counting conventions. The archive \path{ASI_Verification_Lite.zip} supplies the string tables, witnesses and verification scripts described in the supplement. Its \path{extensions/v13} directory adds prescribed-target checks, explicit transposed words and portable certificates for an individual scalar run pattern (Supplement~S12 and Appendix~A.6). The latter certify local schedule optimization; completeness of an outer enumeration and joint optimality require their separate arguments.

\paragraph{Use of AI.}
OpenAI's ChatGPT was used to develop verification code and examine computations.

\paragraph{Funding:} This research received no external funding.

\paragraph{Acknowledgements:} The author thanks Szymon Łukaszyk, Wawrzyniec Bieniawski, and Szymon Tworz for their clarifications, formal corrections, improvements, and meticulous revisions, and Mariola Bala for maintaining order and discipline within our Fellowship of the Ring.

\paragraph{Conflicts of Interest:} The author declares no conflict of interest.

\FloatBarrier

\end{document}


\title{Supplementary Information\texorpdfstring{\\[.25em]}{ — }\paperTitle}
\author{Piotr Masierak\,\protect\orcidlink{0009-0008-9895-5329}}
\thanks{\href{mailto:pmasierak@patent.pl}{pmasierak@patent.pl}}
\affiliation{Dom Zatorski Scientific Foundation, Chorzów, Poland}
\date[]{November 26, 2026}
\begin{abstract}
Sections S1--S4 treat string assembly at prescribed composition and the role of binary weight. Sections S5--S11 derive the bounds for a fixed alphabet, prove the band and orbit results, and specify the finite checks. Section S12 gives an effective horizon for any prescribed finite target set and proves stabilization of every fixed composition, with an eventual linear penalty for block order. It also identifies the precise range of sharpness of the leafwise carry estimate. Appendix A proves the scalar estimates used in the string proofs and the orbit atlas, and gives independently checkable optimality certificates for one fixed run pattern. The detailed proofs for the band and orbit results in the main article are in Sections S7.1--S7.3, S8.1 and S9.1.
\end{abstract}
\maketitle
\setcounter{tocdepth}{1}
{\small\tableofcontents}
\clearpage

\section{String assembly, transposition and the cost of order}
\label{sa:word}
We use the assembly-space conventions of \cite{jointspace,rsos}. Let $\Sigma$ be a finite alphabet of basic symbols and let $\Sigma^+$ be the set of its nonempty finite strings. A string $v\in\Sigma^+$ is also called a word in combinatorics. The active alphabet $\operatorname{alph}(v)$ consists of the symbols occurring in $v$; throughout, $q=|\operatorname{alph}(v)|\le|\Sigma|$. We restrict the source alphabet to these $q$ symbols when specifying a plan for $v$. Thus the fixed-$q$ problems require every basic symbol in the active alphabet to occur.

An assembly space $\Omega=(V,E,\varphi)$ is a finite acyclic directed multigraph. Its source vertices are the basic symbols; its remaining vertices, indexed by $S_\Omega$, are assembly steps. Each such vertex has two incoming operand edges. The map $\varphi:E\to\{+1,-1\}$ labels the left and right operand edges, so a step forms $v_s=v_k\circ v_l$, where $\circ$ denotes concatenation. We also write $v_kv_l$ for this string. Two uses of the same operand give two parallel edges. The size is $|\Omega|=|S_\Omega|=|E|/2$, and each result remains available for arbitrary reuse. An assembly plan $\Omega_v$ retains only the output $v$ and its ancestors. An optimal assembly plan $\omega_v$ minimizes this size, giving $\operatorname{ASI}(v)=|\omega_v|$; a basic symbol has index zero. This cost counts assembly steps, independently of pathway depth or Dirichlet energy. The circuit proofs also call a step vertex a gate. Distinct formation histories may carry the same string, but an optimal single-output plan can share equal strings without increasing its cost. A construction supplies an upper bound until a matching lower bound is given. Every intermediate in a pruned plan is a contiguous factor of the output: unfolding the plan into an ordered binary tree makes every vertex occurrence span an interval of leaves.

For a finite set $T$ of positive scalar targets, $L(T)$ is the minimum number of additions from the freely available $1$ that produce all targets. Each new value is the sum of two previously available values, which may coincide. A sorted computation for all the targets is called a joint addition sequence, also known as a joint addition chain; as an increasing list, it is an addition chain for its largest entry. It is the unary case of collective optimization in \cite{jointspace}: for a fixed basic symbol $\sigma$ and at least two targets greater than $1$, $L(T)=\operatorname{CASI}(\{\sigma^n:n\in T,\ n>1\})$. With one such target $n$ the cost is the shortest addition-chain length $\ell(n)$, and with none it is zero. Individual targets need not have individually optimal ancestral plans. In particular, this cost is not the singly optimal joint-assembly cost. The quantities $F_q$, $D_q$ and $E_q$ below concern the minimum index, its growth bound and their difference; $E_q$ is not a Dirichlet energy. A dyadic scale $d$ parametrizes length bands and does not denote the pathway depth of a plan.

\subsection{The scalar--vector correspondence as a synthesis procedure}
For the active alphabet $\{\sigma_1,\ldots,\sigma_q\}$, let $\operatorname{Par}(v)=(n_1,\ldots,n_q)$ be the vector of symbol counts. Write $M(\mathbf n)$ for the minimum of $\operatorname{ASI}(v)$ over strings with this vector. Assume $n_i\ge1$ and set $T=\{n_1,\ldots,n_q\}$.
Duplicated counts are one scalar target but correspond to different symbols.
For $q=1$ and $n_1=1$, no concatenation is needed; unused symbols are dropped before
counting $q$. We give an operational version of the correspondence of
Olivos \cite{olivos,thurberclift21}, permitting explicit optimal strings
rather than numerical minima only. Count-vector projections in assembly
spaces were developed in \cite{marshall22}.

In a scalar plan each operand slot is an arc from the value it reads to the
sum it defines. Choose one vertex for each scalar value: all operands are
strictly smaller than their sum, so the vertices can be sorted by value,
duplicate calculations merged, and vertices not ancestral to a required
target deleted. For each symbol $i$, put a distinct token labelled $\sigma_i$
at the vertex of value $n_i$, including at the unit when $n_i=1$. Reverse
the topological order and apply the following rule once per vertex of value $x$:
\begin{enumerate}
\item Collect every local token and the string sent along each outgoing
operand arc in reverse. If the same parent reads the vertex twice, collect
two contributions.
\item Choose any order of this nonempty list; concatenate its entries in that
order and call the result $W_x$. A list of size one incurs no cost.
\item If $x$ is a sum, send a reference to $W_x$ along each of its two
operand arcs. The string at the initial $1$ is the output.
\end{enumerate}
For the vertex of value $u$, the number of paths from the unit to that
vertex is $u$, by induction (parallel arcs count separately and the empty
path to the unit counts once). The procedure therefore puts $n_i$
copies of $\sigma_i$ into $W_1$. In a pruned plan of $t$ additions, the lists
have a total of $2t+q$ entries, hence need at most
$2t+q-(t+1)=t+q-1$ assembly steps. Conversely, expand only the \emph{numbers} of
backward uses in a pruned string assembly plan: beginning with one output demand, a
vertex with $d$ uses needs at most $d-1$ additions to sum those demands.
The total is $2r-(q+r-1)=r-q+1$ for $r$ assembly steps. The resulting symbol
demands are the targets $T$. The two inequalities give
\[
 M(\mathbf n)=q-1+L(T).
\]
This argument separates a numerical fact about commutative vectors from a
fact about strings: any vector calculation can be lifted by choosing orders
at all of its assembly steps. It does not say that any given string lifts from a
particular shortest scalar plan.

For $T=\{6,9\}$ take $2=1+1$, $3=1+2$, $6=3+3$,
$9=3+6$. Place $a$ at $6$ and $b$ at $9$. Reverse evaluation can give
$W_9=b$, $W_6=ab$, $W_3=b(ab)(ab)$, $W_2=W_3$,
$W_1=W_3^3$. The total is $0+1+2+0+2=5$. Since $9>2^3$ this
addition sequence is already shortest for the two targets. Sorting the free choices
differently can yield different optimal strings; there is no assertion that
a single choice of scalar plan enumerates the entire set of minimizers.

\subsection{One run per symbol: a sharp order penalty}
\begin{theorem}\label{sa:runs}
If $\sigma_1,\ldots,\sigma_q$ are distinct and $n_i\ge1$, then
\[
 \operatorname{ASI}(\sigma_1^{n_1}\cdots \sigma_q^{n_q})
      =q-1+\sum_{i=1}^q\ell(n_i).
\]
\end{theorem}
\begin{proof}
A used gate has a fixed adjacent symbol pair at the cut between its operands. In the unfolded tree each boundary $\sigma_i \sigma_{i+1}$ occurs at the cut of the lowest common ancestor of its two positions. The $q-1$ distinct pairs require distinct gates, and the two operand alphabets of each of these gates are disjoint.

Every other cut lies inside one run. Only for the symbol of that run can the gate add two positive counts. After zero contributions are omitted, the projection onto $\sigma_i$ must produce $n_i$ from $1$, using at least $\ell(n_i)$ such gates. Summing over disjoint groups of gates and adding the boundary gates proves the lower bound. Building the runs separately and concatenating them attains it.
\end{proof}

For $T=\{n_1,\ldots,n_q\}$ the excess cost of this order above the minimum for its composition is $\sum_i\ell(n_i)-L(T)$. For instance, $(ab)^{2^t}$ and $a^{2^t}b^{2^t}$ have the same counts and empirical single-symbol entropy of one bit per symbol. Their respective costs are $t+1$ and $2t+1$.

In the classical word-chain model of Berstel and Brlek \cite{berstelbrlek87}, chain length counts the same binary concatenations as $\operatorname{ASI}$. Let $\mu(a)=ab$ and $\mu(b)=ba$. Arnold and Brlek \cite{arnoldbrlek89} proved that $\mu^j(a)$ costs $2j-1$ assembly steps for $j\ge1$. It has $2^{j-1}$ copies of each symbol, as does $(ab)^{2^{j-1}}$. The latter string costs $j$ assembly steps because one concatenation followed by $j-1$ doublings meets the length lower bound. The two costs thus differ by $j-1$. Kempes et al.\ \cite{kempes25} also compared assembly indices of strings of identical composition. Kochergin \cite{kochergin99} studied the maximum cost over binary strings of prescribed length with a prescribed number of ones. Theorem~\ref{sa:runs} gives the cost for a specified arrangement of the runs for every multiplicity vector.

When a period $u$ contains $q$ distinct symbols once each, equality of all counts gives $\operatorname{ASI}(u^k)=q-1+\ell(k)$. For a general period the same construction gives the upper bound $\operatorname{ASI}(u^k)\le\operatorname{ASI}(u)+\ell(k)$. Strict inequality occurs for $u=aa$ and $k=191$, since $\ell(191)=\ell(382)=11$ \cite{flammenkamp}.

\subsection{Alphabet size and balance}
Write $N=qm+r$ with $m\ge1$ and $0\le r<q$. For $r=0$, equal counts give
$B_q(N)=q-1+\ell(m)$; for $r>0$, the optimal cost among the most even
profiles is $B_q(N)=q+\ell(m)$ since both $m$ and $m+1$ are required.
For $u=\sigma_1\cdots \sigma_q$ and its prefix $p$ of length $r$, the string $u^mp$
attains the cost (omit $p$ if $r=0$). In the binary case the most even
split is globally feasible precisely when
\[
 \ell(2m)=1+\ell(m)\quad\hbox{or}\quad
 \ell(2m+1)=2+\ell(m)
\]
for the relevant parity. Distinguish globally feasible from best at its
own composition: the latter always exists.

For any positive profile of length $N$ on $q$ symbols one has
\[
 \operatorname{ASI}(v)\ge q-1+\ell(\max_i n_i)
 \ge q-1+\lceil\log_2(\max_i n_i)\rceil
 \ge\lceil\log_2 N+q-1-\log_2q\rceil .
\]
Thus a length-optimal string must satisfy
$q-1-\log_2q\le\ell(N)-\log_2N$. In particular, a power-of-two length
admits at most two symbols at its global minimum. An equal profile
on four or more symbols cannot attain the scalar minimum: for $q\ge4$ a
chain via $1,2,4$ and increments by $1$ gives $\ell(q)\le q-2$, and hence
$\ell(qm)\le\ell(q)+\ell(m)<q-1+\ell(m)$.

\section{Addition sequences and entropy certificates}
\label{sa:search}
\subsection{Recursion and elementary bounds}
For a finite set $T$ of positive targets the initial value $1$ is free. For $T\ne\varnothing$ put $m=\max T$.
The backward recursion is
\[
 L(T)=
 \begin{cases}
 0,& T\subseteq\{1\},\\
 1+\displaystyle\min_{1\le u\le\lfloor m/2\rfloor}
 L\big((T\setminus\{m\})\cup\{u,m-u\}\big),&m>1.
 \end{cases}
\]
Indeed a shortest pruned plan can be sorted by value. Its final gate forms
$m=u+(m-u)$, so all other targets and both operands must be present just
before it. Conversely, an addition sequence for that union followed by this last
gate suffices. The maximum strictly decreases. For $T=\{15\}$ an optimal
trace of target sets is
\[
 \{15\},\ \{5,10\},\ \{5\},\ \{2,3\},\ \{1,2\},\ \{1\}.
\]
Using set union is essential: the operand $5$ used twice still costs only
one construction. The method retains far more information than the
maximum alone: after three additions, either $\{1,2,3,6\}$ or
$\{1,2,4,6\}$ can be present. Only the first extends to $9$ in one step.
For a nonempty input set with $m=\max T$, every state of the recursion is a subset of $\{1,\ldots,m\}$, so there are at most $2^m$ candidate states. This upper bound is doubly exponential in the bit length $D=\lfloor\log_2 m\rfloor+1$ of $m$. It does not imply that every candidate is visited or give a lower bound on the running time.

The seven points for length $15$ in the binary-composition figure of the main article give a small test of the recursion. In order of $k=1,\ldots,7$, the joint costs $L(\{k,15-k\})$ are $5,5,4,5,4,4,5$. They can also be checked by forward enumeration. Start with the chain $(1)$. At each level append in turn every distinct sum of two available terms that exceeds the last term and is at most $14$. The first level containing both $k$ and $15-k$ gives their joint cost. Every prefix of a shortest increasing addition sequence for these targets occurs in this search. Adding one concatenation for the two symbols gives the plotted values.

For sorted positive targets $s_1<\cdots<s_d$, a useful exclusion test is
\[
 L(T)\ge\max_{1\le i\le d}
 \left(\ell(s_i)+\sum_{j=i}^{d-1}
              \left\lceil\log_2(s_{j+1}/s_j)\right\rceil\right).
\]
The intervals between successive mandatory targets are disjoint and the
running maximum can at most double per step. In particular, if
$\{k,2^h k\}\subseteq T\subseteq\{k,2k,\ldots,2^hk\}$, then
$L(T)=\ell(k)+h$, by following a shortest chain for $k$ by $h$ doublings.
No assumption about the stability of $k$ on its dyadic ray is needed.

For $g\ge1$, constructing $g$ and then scaling a plan gives
$L(gT)\le\ell(g)+L(T)$ for $gT=\{gs:s\in T\}$. Equality need not
hold: $L(\{191,382\})=L(\{382,764\})=12$ by the preceding endpoint
formula and $\ell(191)=\ell(382)=11$. Nevertheless for each fixed
nonempty $T$, the integers $L(2^jT)-j$ are nonincreasing and at least
$\lceil\log_2\max T\rceil$. They are eventually constant. This argument
asserts existence, not a numerical cutoff. An effective cutoff for this fixed-set problem is proved in Section~\ref{v13:joint-section}.

\subsection{Maximum entropy from integer certificates}
At fixed length minimize $\prod_i n_i^{n_i}$ over feasible sorted positive
partitions with $q$ parts. This gives entropy ordering since
\[
 \mathcal H(\mathbf n)=\log_2 N-N^{-1}\log_2\!\left(\prod_i n_i^{n_i}\right).
\]
Test feasibility by $L(\{n_i\})\le\ell(N)-(q-1)$; a strict inequality
would contradict the length bound. Use integer comparisons for ranking,
and floating point only for reporting $\mathcal H$. For two symbols an equivalent
algorithm scans $k=\lfloor N/2\rfloor,\ldots,1$ and stops at the first
feasible pair $(k,N-k)$. Ties among multi-symbol partitions may be resolved
arbitrarily if only one maximizer is requested. With $q>2$
symbols the feasible set can be empty.

At a strictly increasing prefix ending in $z$, let $s_1<\cdots<s_d$ be the unvisited targets and $b$ the remaining budget. Try every distinct pair sum in $(z,s_1]$. A completion needs at least $d$ steps and satisfies $s_i\le z2^{b-d+i}$ for $1\le i\le d$: at least $d-i$ additions follow the first occurrence of $s_i$. Either violation prunes the prefix. The first feasible budget is optimal because every possible next addition has been considered. A completed string assembly plan certifies an upper bound even if the search stops early. Its lengths and counts are checked directly from its operands; for instance, $(2^{40},2^{40},2^{40})$ has a certificate with $42$ assembly steps for a string of length $3\cdot2^{40}$.

At $N=23$, a short two-symbol certificate illustrating both parts of the
optimization is
\[
 v_1=ab,\quad v_2=v_1v_1,\quad v_3=bv_2,\quad v_4=v_2v_3,\quad v_5=v_3v_4,\quad v_6=v_5v_4 .
\]
The successive count pairs are $(1,1),(2,2),(2,3),(4,5),(6,8),(10,13)$.
The length is $23$ and $\ell(23)=6$ by the four-bit criterion below;
$(11,12)$ needs $2+\ell(11)=7$. Thus $k_*(23)=10$.
At $N=382$, the common chain
\[
 1,2,4,5,9,14,23,46,92,184,198
\]
gives counts $(184,198)$ for eleven assembly steps. The joint search excludes
$185\le k\le191$ at the same budget. The equal split alone needs
$1+\ell(191)=12$.

\subsection{Finite ranges and independent checks}
Table~\ref{sa:profiles} gives fixed-profile results for which numerical
and string assembly plans were recorded. Table~\ref{sa:multi} gives the full grid of
small multi-symbol entropy problems; an entry is one maximizing profile,
not a count of all optimal orders.
\begin{table}[htbp]\centering\small
\caption{Component costs for positive multiplicities. $R$ is the cost
of the single-run-per-symbol ordering and $M$ the minimum over orders.}
\label{sa:profiles}
\begin{tabular}{lrrr@{\qquad}lrrr}\hline
Profile&$L$&$M$&$R$&Profile&$L$&$M$&$R$\\\hline
$(2,2)$&1&2&3&$(12,18,30)$&6&8&17\\
$(6,9)$&4&5&8&$(16,24,40,64)$&7&10&24\\
$(7,8)$&5&6&8&$(15,23,31)$&8&10&20\\
$(1,2,2,2)$&1&4&6&$(31,32,63)$&9&11&22\\
$(3,6,12)$&4&6&11&$(63,64,127)$&10&12&26\\
$(7,8,9,10)$&7&10&18&$(191,191)$&11&12&23\\
$(7,15,23)$&7&9&17&$(382,382)$&11&12&23\\
$(8,8,10)$&4&6&12&$(2^{40},2^{40},2^{40})$&40&42&122\\\hline
\end{tabular}
\end{table}
\begin{table}[htbp]\centering\small
\caption{A maximizing composition at the length-only minimum for exactly
$q$ symbols; a dash means no feasible composition.}\label{sa:multi}
\begin{tabular}{rrllll}\hline
 $N$&$\ell(N)$&$q=2$&$q=3$&$q=4$&$q=5$\\\hline
 7&4&$(3,4)$&$(2,2,3)$&$(1,2,2,2)$&---\\
15&5&$(6,9)$&$(5,5,5)$&---&---\\
29&7&$(14,15)$&$(9,10,10)$&$(5,8,8,8)$&$(1,4,8,8,8)$\\
31&7&$(15,16)$&$(10,10,11)$&$(4,9,9,9)$&---\\
63&8&$(30,33)$&$(21,21,21)$&$(9,18,18,18)$&---\\
65&7&$(32,33)$&$(1,32,32)$&---&---\\\hline
\end{tabular}
\end{table}

All $255$ binary lengths from $2$ through $256$ were resolved; $204$
admit the most even positive split and the other $51$ are listed below,
grouped by how many symbols must be moved away from that split. This
completely specifies the binary entropy throughout the interval:
if the group is $j$, take $k_*=\lfloor N/2\rfloor-j$, and take $j=0$
at every length not listed.
\begin{description}
\item[$j=1$.] 15, 23, 27, 39, 43, 51, 59, 63, 75, 83, 95, 99, 107, 111, 115, 123, 143, 147, 159, 163, 175, 179, 183, 187, 195, 203, 207, 211, 219, 227, 243.
\item[$j=2$.] 45, 77, 85, 117, 125, 149, 165, 189, 213, 221, 229, 245.
\item[$j=3$.] 119, 215, 231.
\item[$j=4$.] 153, 233, 249.
\item[$j=7$.] 135, 255.
\end{description}

An independent check enumerated plans directly for all $254$ binary strings
of lengths $1$ through $7$, searching over sets of available contiguous
factors. It agreed with the transposition minimum in all $19$ distinct
profiles up to renaming, including unary cases. All $127$ nonempty subsets
of $\{1,\ldots,7\}$ were also checked by both forward search and the
backward recurrence. These checks test the implementation; the general
identity is a theorem independent of this finite evidence. For example,
the profile $(7,15,23)$ also occurs as a vector-chain example in
\cite{thurberclift21}.

\section{Sparse binary lengths and explicit length certificates}
\label{sa:sparse}
Here $\lambda(n)=\lfloor\log_2 n\rfloor$, $w(n)$ is the number of
set bits in the ordinary binary expansion, and $s(n)=\ell(n)-\lambda(n)$.
The binary method costs $\lambda(n)+w(n)-1$. We use the classical facts
that $s=0$ and $s=1$ correspond precisely to one and two set bits,
respectively; $s=2$ permits at most four set bits; and $s=3$ at most
eight \cite{knuth,altman,clift}. Consequently the binary method is already
for $w(n)\le3$. We do not assume a bound $w(n)\le2^{s(n)}$ for
arbitrary $s(n)$.

\subsection{Four bits and the length families from RSOS}
For four set bits at positions $A>B>C>D\ge0$, Knuth's classification
\cite{knuth,altman,cliftsmall} has the following useful test:
$\ell(n)=A+2$ if at least one of
\[\begin{aligned}
 &A-B-C+D\in\{0,1\},\\
 &B=A-3\ \text{ and }\ D=C-1,\\
 &(A,B,C,D)=(D+7,D+2,D+1,D)
\end{aligned}\]
holds, and $\ell(n)=A+3$ otherwise. These are classical criteria, not a
new classification. In particular they are invariant under shifting all
positions by the same amount. The test distinguishes $23$ (length $6$)
from $29$ (length $7$), both of binary length five and weight four.

Applied to the length assertions in Conjecture~3.1 of \cite{rsos}, the set
bits of $3\cdot2^{d-1}+3\cdot2^l$ are
$(d,d-1,l+1,l)$ for $d\ge3$, $0\le l\le d-3$. The first test holds
with value zero, giving $\ell=d+2$. For
$5\cdot2^{d-1}+(2^e+1)2^l$ put $e\in\{1,2\}$,
$d\ge e+2$ and $0\le l\le d-e-2$. The positions
$(d+1,d-1,l+e,l)$ give $2-e\in\{0,1\}$, so $\ell=d+3$.

The first two forms in Conjecture~3.2 of \cite{rsos} are $2^l(2^m+C)$, with $C=15$, $m\ge4$, or $C=27$, $m\ge5$. Write $15=(2+1)(4+1)$ and $27=(2+1)(8+1)$. Proposition~\ref{sa:5} below gives $\ell=m+l+3$ and a single construction for both families. For the third form the
statement is
\begin{equation}\label{sa:509}
 \ell\big(2^l(50\cdot2^t+9)\big)=t+l+8,\qquad t,l\ge0.
\end{equation}
Construct $1,2,4,8,9,16,25,50$, double $t$ times, add $9$, and double
$l$ times. For $t\ne2$, the positions $t+5,t+4,t+1,3,0$ are distinct:
the five-bit bound matches the construction. At $t=2$ a carry leaves
$209=2^7+2^6+2^4+1$; the four-bit test gives $\ell(2^l209)=10+l$.
These are proofs of minimum costs; they do not specify every optimal
assembly graph or its depth.

\paragraph{Independent arithmetic checks.}
An exhaustive search performed for this study compared the length formulae for the two conjectures with every admissible parameter choice through $d=18$. For Conjecture~3.1 there were 392 distinct targets (largest $753664$); for Conjecture~3.2 there were 287 choices and 274 distinct targets (largest $253952$). There were no disagreements. The search was compared with an independent depth-first enumeration for all targets up to $128$. A useful positive control for the search model is $12509$: requiring every addition to use its immediate predecessor gives minimum $18$, while unrestricted chains attain $17$ \cite{knuth,clift}. The corresponding detailed search traces are not part of the limited verification archive. The sparse constructors also produce an optimal witness for a $1006$-bit member; here the matching lower bound comes from its family theorem, rather than exhaustive search at that numerical size.

\subsection{Reusable low-order terms and products}
\begin{proposition}\label{sa:5}
For $a,b\ge1$, $a\ne b$, $m>a+b$ and $v\ge0$,
\[
 \ell\big(2^v[2^m+(2^a+1)(2^b+1)]\big)=m+v+3.
\]
\end{proposition}
\begin{proof}
During the construction of powers of two, retain $c=2^a+1$ in one
extra addition. Once $2^{m-b}$ is available ($m-b>a$), form
$x=2^{m-b}+c$, then $2^b x+c$, using $b$ doublings and one further
addition. Finally shift by $v$. This uses $m+v$ doublings and three
other gates. The five positions $m,a+b,a,b,0$ are distinct, giving the
matching lower bound.
\end{proof}
The proposition includes $C=15,27,45,51,85,153$, with the strict
condition on $m$ in each instance, and is consistent with the established
three-small-step catalogue \cite{cliftsmall}. It supplies a uniform witness
rather than an independent discovery of that scalar family.

\begin{proposition}\label{sa:productmany}
Let $1\le h\le4$, $a_i\ge1$. If all $2^h$ subset sums of the indexed
$a_i$ are distinct, then, for $v\ge0$,
\[
 \ell\!\left(2^v\prod_{i=1}^{h}(2^{a_i}+1)\right)
       =v+\sum_{i=1}^{h}a_i+h .
\]
\end{proposition}
\begin{proof}
Given $u$, obtain $(2^{a_i}+1)u$ by $a_i$ doublings and adding the retained
$u$. In the expansion of the product no two monomials have the same binary
exponent, so there are $2^h$ set bits and the largest position is
$v+\sum a_i$. A shorter calculation would have at most $h-1$ small steps,
which is incompatible with this weight for each $h=1,2,3,4$ by the stated
low-step classifications.
\end{proof}
For example $1,2,4,8$ as exponents give $65535$ of length $19$.
Superincreasing exponents suffice for distinct subset sums. The construction
still gives the same upper bound for more than four factors; the proof
above by itself does not give the corresponding lower bound there.
The classifier for the early sparse constructions was cross-checked against
complete pair search at every $1\le n\le128$: $110$ numbers were covered
by its recognized rules and for the remaining $18$ it reported bounds
only. A recognition failure is not evidence of suboptimality of the
constructed chain.

\section{Entropy on infinite families}
\label{sa:entropy-family}
For odd $N$ set $d=N-2k_*(N)$. For every possible minority count $y<N/2$, the larger count must be produced later in a sorted addition sequence. Transposition therefore gives
\[
 M(y,N-y)=1+L(\{y,N-y\})\ge\ell(y)+2.
\]
Equality holds if $N-y=y+1$, since $1$ is available. We use this bound to exclude all closer splits.

\begin{proposition}\label{sa:entropy3}
For $N=c2^t+3$ the following table gives five infinite families with
$d=3$, hence $\mathcal H_{\max}=h_2((N-3)/(2N))$.
\[
\begin{array}{c|ccccc}
 c&3&5&9&7&15\\\hline
 \text{range}&t\ge2&t\ge2&t\ge2&t\ge3&t\ge2\\
 \ell(N)&t+3&t+4&t+5&t+5&t+6
\end{array}
\]
For $N=5\cdot2^t+5$, $t\ge3$, one has $d=5$,
$\ell(N)=t+4$ and $\mathcal H_{\max}=h_2((N-5)/(2N))$.
\end{proposition}
\begin{proof}
For the first five families put $x=c2^{t-1}$. A shortest chain for each
listed $c$ can retain $3$: respectively use $(1,2,3)$, $(1,2,3,5)$,
$(1,2,3,6,9)$, $(1,2,3,6,7)$ and $(1,2,3,6,12,15)$.
Double $t-1$ times to $x$, then form $x+3$. The addition sequence costs
$\ell(c)+t$, and the transposed string costs $\ell(c)+t+1$.
For $c=3,5,9$ the binary expansion of $N$ has four set bits and requires
at least two small steps; for $c=7,15$ it has five or six, requiring at
least three. The matching lengths are those in the table.

The only closer split is $(x+1,x+2)$ and costs $\ell(x+1)+2$.
For $c=3,5,9$ the three bits of $x+1$ give the value
$\lambda(x+1)+2$ for its scalar length. For $c=7$ the four positions
$(t+1,t,t-1,0)$ satisfy none of the special four-bit tests when $t\ge3$,
so $\ell(x+1)=t+4$. For $c=15$, $x+1$ has five set bits and largest
exponent $t+2$, hence $\ell(x+1)\ge t+5$. In all cases the closer split
would cost more than the length-only minimum.

For $N=5\cdot2^t+5=(2^2+1)(2^t+1)$ the main product theorem with $a=2$, $b=t\ge3$ gives $k_*(N)=5\cdot 2^{t-1}$ and $\ell(N)=t+4$, hence $d=5$.
\end{proof}

These fixed-$d$ families satisfy
$1-\mathcal H_{\max}=d^2/(2\ln 2)\,N^{-2}+O(N^{-4})$ along the stated sequence.
Indeed $h_2(1/2-z)=1-2z^2/\ln 2+O(z^4)$ by symmetry and $h_2''(1/2)=-4/\ln 2$. Substitute $z=d/(2N)$.

For $N=(2^a+1)(2^b+1)$ with $1\le a<b$, the theorem in the main text
generalizes the first and last of these forms with equal constant and
coefficient ($3$ or $5$). The optimal minority fraction is
$2^{b-1}/(2^b+1)$, independent of $a$. For $a=b\ge2$, the positions
of $N$ are $2a,a+1,0$ and those of $(N-1)/2$ are $2a-1,a$, so
$\ell(N)=2a+2=2+\ell((N-1)/2)$. The split differing by one is therefore
feasible. At $a=b=1$, the same conclusion follows from $N=9$,
$\ell(9)=4$ and $\ell(4)=2$. Thus equality of the two exponents yields a
different optimal proportion; the disjoint-bit argument for the closer
minority counts in the main theorem cannot be continued through this
boundary.

\section{Minimum assembly cost at fixed length and alphabet size}
\label{si:curves}
For $1\le q\le N$, let $F_q(N)$ be the smallest assembly index of a string of length $N$ in which $q$ different symbols occur. For a scalar chain $C$, regard its entries as a set and write
\[
 \Sigma_q(C)=\{c_1+\cdots+c_q:\ c_i\in C\}.
\]
Entries may be chosen repeatedly. By string transposition (Section~\ref{sa:word}), $F_q(N)-(q-1)$ is the fewest additions in any $C$ with $N\in\Sigma_q(C)$. Two lower bounds will be used: $F_q(N)\ge\ell(N)$, since a string assembly plan yields a scalar plan on lengths, and
\[
 F_q(N)\ge D_q(N):=q-1+\lceil\log_2(N/q)\rceil,
\]
since $d$ additions give entries of size at most $2^d$.

\subsection{Identities for two or three symbols and for powers of two}
For all admissible arguments,
\begin{align}
 F_2(N)&=\ell(N) &&(N\ge2),\label{si:curves-two}\\
 F_3(N)&=\ell(N)+\mathbf 1_{\{N\text{ is a power of two}\}} &&(N\ge3),\label{si:curves-three}\\
 F_q(2^k)&=k+q-1-\lfloor\log_2 q\rfloor &&(1\le q\le 2^k).\label{si:curves-dyadic}
\end{align}
For Equation~\eqref{si:curves-two}, remove the final addition of a shortest chain for $N$. Its operands belong to the remaining chain and sum to $N$. Transposition attains the length lower bound even if the operands agree.

For Equation~\eqref{si:curves-dyadic}, put $h=\lfloor\log_2 q\rfloor$. The right-hand side is $D_q(2^k)$. Start with $2^h$ copies of $2^{k-h}$. Split $q-2^h$ of them into two equal halves, leaving $q$ positive entries of total $2^k$. If a split is needed then $h<k$. All the entries occur in the single doubling chain from $1$ to $2^{k-h}$, which attains the bound.

For Equation~\eqref{si:curves-three} only nonpowers of two remain. Take a shortest chain for $N$ of length $r$. Move all its trailing doublings to the beginning: if there are $t$, first build $2^t$, then execute the remaining prefix scaled by $2^t$. This prefix is shortest for its endpoint, since a shorter one followed by the $t$ doublings would shorten the original chain. The new chain has the same length, and its last step has distinct operands $x>y$. Since it is shortest, $x$ must be the penultimate term (otherwise that term could be deleted). Write $x=u+v$. The first $r-2$ additions already contain $u,v,y$ with sum $N$. Transposition gives $F_3(N)\le 2+(r-2)=\ell(N)$, matching the length lower bound.

\subsection{A budget test near a multiple of a power of two}
\label{si:upper-quarter}
\begin{proposition}\label{si:budget-test}
Let $d\ge2$, $P=2^d$ and $3qP/4<N\le qP$. With $w(0)=0$ and $w(r)$ the number of set bits of $r$,
\[
 F_q(N)=q-1+d\quad\Longleftrightarrow\quad
 \lfloor N/P\rfloor+w(N\bmod P)\le q .
\]
If $d\ge3$, $q\ge P/2$ and $0\le h<P$, then
\[
 F_q(qP-h)=q-1+d+\mathbf 1_{\{P-h\text{ is not a power of two}\}}.
\]
\end{proposition}
\begin{proof}
The growth bound gives $F_q(N)\ge q-1+d$. A scalar chain of fewer than $d$ steps ends at most at $P/2$. In a chain of $d$ steps, suppose that the first departure from pure doubling follows $2^i$. The next term is at most $2^i+2^{i-1}$, and even doubling at every remaining step gives a final term at most $3P/4$. Thus only the pure doubling chain can supply $q$ terms of total $N$ at this budget.

For that chain the smallest number of terms summing to $N$ is $\lfloor N/P\rfloor+w(N\bmod P)$. Indeed, combining equal terms smaller than $P$ until no such pair remains gives precisely the indicated number of copies of $P$ and the binary remainder. Conversely, split powers one at a time to attain every term count from that minimum to $N$. This proves the test.

Under the additional assumptions $q\ge4$ and $qP-h>(q-1)P\ge3qP/4$. Starting with $q$ copies of $P$, at most one can be reduced in the pure doubling chain if the total deficit is $h<P$, since each positive reduction costs at least $P/2$. The attainable deficits are consequently $A=\{P-2^i:0\le i\le d\}$. For $h\notin A$ take its least upper neighbour $a\in A$. Consecutive elements of $A$ differ by at most $P/2$, so $a-h\le P/2-1\le q-1$. Append $P+1$ to the chain, replace one $P$ by $P-a$ and $a-h$ other copies by $P+1$. Their total is $qP-h$, proving the matching upper bound.
\end{proof}
For $q=8$, $P=16$ the criterion excludes cost $11$ at $N=127$, whereas eight copies of $16$ attain it at $128$. An optimal string of length $127$ is $z^8u$, where $u=abcdefg$, $v=uh$, $z=vu$: the cost is $6+1+1+3+1=12$. At length $128$, $v^{16}$ costs $7+4=11$. The file \path{lite_v2/original/code/verify_dyadic_168.py} independently enumerates the chains for the 168 cases in \path{lite_v2/original/data/dyadic_168.csv}.

\subsection{Two exhaustive computations}
The forward search enumerates all increasing scalar chains starting at $1$, one addition budget $d$ at a time. From prefix $C$ it appends every distinct sum of two entries that is greater than $\max C$ and at most $64$. This cutoff preserves every optimum in the table: after removing entries unused by its targets, an increasing chain ends at the largest required count, which is at most $N$. For each $C$ start with $R_0=\{0\}$ and form $R_j=(R_{j-1}+C)\cap[0,64]$ for $1\le j\le10$, where $+$ denotes elementwise sums of the two sets. Then $N\in R_q$ certifies a decomposition into $q$ positive counts. The first successful budget gives $F_q(N)=q-1+d$. The numbers of newly solved pairs at budgets $0,1,\ldots,8$ are respectively
\[
 10,\ 55,\ 101,\ 170,\ 114,\ 65,\ 43,\ 28,\ 9.
\]

An independent backward calculation enumerates nondecreasing positive count profiles $(n_1,\ldots,n_q)$ of sum $N$. For each candidate budget $d$ it tests $L(\{n_1,\ldots,n_q\})\le d$ by the recursion in Section~\ref{sa:search}: remove the greatest required count $m$ and require both operands $u,m-u$, trying every $1\le u\le\lfloor m/2\rfloor$. A set containing only the freely available $1$, or the empty set, is feasible at zero cost. The first feasible budget agrees with the forward search for all $595=\sum_{N=1}^{64}\min(N,10)$ entries. These searches range over scalar chains or integer partitions and do not enumerate permutations of symbols.

For each entry, the accompanying record contains a count profile, a scalar chain with operands, a string, and a sequence of binary concatenations. Replaying the concatenations from the individual symbols checks the string, its counts and the attained cost. Exhaustion of the smaller budgets supplies the lower bound. Among profiles attaining the minimum, the stored representative maximizes the empirical single-symbol entropy: at fixed $N$ this is equivalent to minimizing the integer $\prod_i n_i^{n_i}$. Equal scores are resolved by the lexicographically first nondecreasing profile. This choice only selects a witness.

\begin{figure*}[!htbp]
\centering
\includegraphics[width=.96\linewidth]{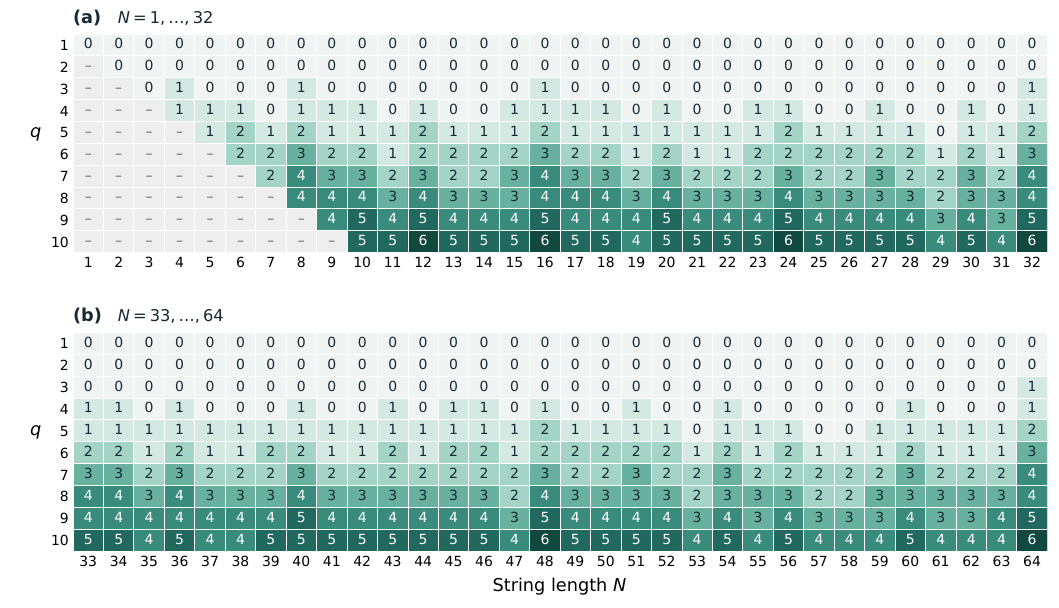}
\caption{Additional assembly cost $F_q(N)-\ell(N)$ at fixed length and alphabet size. Each panel covers 32 consecutive lengths. Zero denotes a string on $q$ symbols attaining the scalar length bound. Cells with $N<q$ are outside the domain.}
\label{si:curves-heat}
\end{figure*}

The complete table is given in Table~\ref{si:curves-values}. Figure~\ref{si:curves-heat} gives the cost above $\ell(N)$ for each admissible pair. Up to $64$, all five curves for $q=1,\ldots,5$ coincide precisely at $N=29,53,57,58$, with values $7,8,8,8$. At $N=64$ the row is $(6,6,7,7,8,9,10,10,11,12)$, as also follows from Equation~\eqref{si:curves-dyadic}. The limited verification archive contains the matrix in \path{lite_v2/original/data/asi_min.csv} and the construction records in \path{lite_v2/original/data/results.json}. The public scripts recompute the 595 minima and verify the stored constructions against the table. The entropy ranking among optimal profiles was checked separately in the research calculations.

For $6\le q\le10$ and $q\le N\le64$, the entries exceeding $D_q(N)$ do so by one. For each $q$ the complete set of such lengths is
\[
 [q,64]\cap\{4q-1,\ 8q-9,\ 8q-5,\ 8q-3,\ 8q-2,\ 8q-1\}.
\]
The stated domain is part of this finite tabulation.

\begin{table*}[!htbp]
\caption{Minimum $F_q(N)$ for strings of length $N$ on $q$ symbols. The number above each column is $q$. Dashes indicate $N<q$. The zero at $N=q=1$ is an attained cost.}
\label{si:curves-values}
\centering\small
\setlength{\tabcolsep}{3.5pt}
\renewcommand{\arraystretch}{1.08}
\begin{tabular}{@{}r*{10}{r}@{\hspace{1.8em}}r*{10}{r}@{}}
\toprule
$N$ & 1 & 2 & 3 & 4 & 5 & 6 & 7 & 8 & 9 & 10 & $N$ & 1 & 2 & 3 & 4 & 5 & 6 & 7 & 8 & 9 & 10 \\
\midrule
\textbf{1} & 0 & -- & -- & -- & -- & -- & -- & -- & -- & -- & \textbf{33} & 6 & 6 & 6 & 7 & 7 & 8 & 9 & 10 & 10 & 11 \\
\textbf{2} & 1 & 1 & -- & -- & -- & -- & -- & -- & -- & -- & \textbf{34} & 6 & 6 & 6 & 7 & 7 & 8 & 9 & 10 & 10 & 11 \\
\textbf{3} & 2 & 2 & 2 & -- & -- & -- & -- & -- & -- & -- & \textbf{35} & 7 & 7 & 7 & 7 & 8 & 8 & 9 & 10 & 11 & 11 \\
\textbf{4} & 2 & 2 & 3 & 3 & -- & -- & -- & -- & -- & -- & \textbf{36} & 6 & 6 & 6 & 7 & 7 & 8 & 9 & 10 & 10 & 11 \\
\textbf{5} & 3 & 3 & 3 & 4 & 4 & -- & -- & -- & -- & -- & \textbf{37} & 7 & 7 & 7 & 7 & 8 & 8 & 9 & 10 & 11 & 11 \\
\textbf{6} & 3 & 3 & 3 & 4 & 5 & 5 & -- & -- & -- & -- & \textbf{38} & 7 & 7 & 7 & 7 & 8 & 8 & 9 & 10 & 11 & 11 \\
\textbf{7} & 4 & 4 & 4 & 4 & 5 & 6 & 6 & -- & -- & -- & \textbf{39} & 7 & 7 & 7 & 7 & 8 & 9 & 9 & 10 & 11 & 12 \\
\textbf{8} & 3 & 3 & 4 & 4 & 5 & 6 & 7 & 7 & -- & -- & \textbf{40} & 6 & 6 & 6 & 7 & 7 & 8 & 9 & 10 & 11 & 11 \\
\textbf{9} & 4 & 4 & 4 & 5 & 5 & 6 & 7 & 8 & 8 & -- & \textbf{41} & 7 & 7 & 7 & 7 & 8 & 8 & 9 & 10 & 11 & 12 \\
\textbf{10} & 4 & 4 & 4 & 5 & 5 & 6 & 7 & 8 & 9 & 9 & \textbf{42} & 7 & 7 & 7 & 7 & 8 & 8 & 9 & 10 & 11 & 12 \\
\textbf{11} & 5 & 5 & 5 & 5 & 6 & 6 & 7 & 8 & 9 & 10 & \textbf{43} & 7 & 7 & 7 & 8 & 8 & 9 & 9 & 10 & 11 & 12 \\
\textbf{12} & 4 & 4 & 4 & 5 & 6 & 6 & 7 & 8 & 9 & 10 & \textbf{44} & 7 & 7 & 7 & 7 & 8 & 8 & 9 & 10 & 11 & 12 \\
\textbf{13} & 5 & 5 & 5 & 5 & 6 & 7 & 7 & 8 & 9 & 10 & \textbf{45} & 7 & 7 & 7 & 8 & 8 & 9 & 9 & 10 & 11 & 12 \\
\textbf{14} & 5 & 5 & 5 & 5 & 6 & 7 & 7 & 8 & 9 & 10 & \textbf{46} & 7 & 7 & 7 & 8 & 8 & 9 & 9 & 10 & 11 & 12 \\
\textbf{15} & 5 & 5 & 5 & 6 & 6 & 7 & 8 & 8 & 9 & 10 & \textbf{47} & 8 & 8 & 8 & 8 & 9 & 9 & 10 & 10 & 11 & 12 \\
\textbf{16} & 4 & 4 & 5 & 5 & 6 & 7 & 8 & 8 & 9 & 10 & \textbf{48} & 6 & 6 & 6 & 7 & 8 & 8 & 9 & 10 & 11 & 12 \\
\textbf{17} & 5 & 5 & 5 & 6 & 6 & 7 & 8 & 9 & 9 & 10 & \textbf{49} & 7 & 7 & 7 & 7 & 8 & 9 & 9 & 10 & 11 & 12 \\
\textbf{18} & 5 & 5 & 5 & 6 & 6 & 7 & 8 & 9 & 9 & 10 & \textbf{50} & 7 & 7 & 7 & 7 & 8 & 9 & 9 & 10 & 11 & 12 \\
\textbf{19} & 6 & 6 & 6 & 6 & 7 & 7 & 8 & 9 & 10 & 10 & \textbf{51} & 7 & 7 & 7 & 8 & 8 & 9 & 10 & 10 & 11 & 12 \\
\textbf{20} & 5 & 5 & 5 & 6 & 6 & 7 & 8 & 9 & 10 & 10 & \textbf{52} & 7 & 7 & 7 & 7 & 8 & 9 & 9 & 10 & 11 & 12 \\
\textbf{21} & 6 & 6 & 6 & 6 & 7 & 7 & 8 & 9 & 10 & 11 & \textbf{53} & 8 & 8 & 8 & 8 & 8 & 9 & 10 & 10 & 11 & 12 \\
\textbf{22} & 6 & 6 & 6 & 6 & 7 & 7 & 8 & 9 & 10 & 11 & \textbf{54} & 7 & 7 & 7 & 8 & 8 & 9 & 10 & 10 & 11 & 12 \\
\textbf{23} & 6 & 6 & 6 & 7 & 7 & 8 & 8 & 9 & 10 & 11 & \textbf{55} & 8 & 8 & 8 & 8 & 9 & 9 & 10 & 11 & 11 & 12 \\
\textbf{24} & 5 & 5 & 5 & 6 & 7 & 7 & 8 & 9 & 10 & 11 & \textbf{56} & 7 & 7 & 7 & 7 & 8 & 9 & 9 & 10 & 11 & 12 \\
\textbf{25} & 6 & 6 & 6 & 6 & 7 & 8 & 8 & 9 & 10 & 11 & \textbf{57} & 8 & 8 & 8 & 8 & 8 & 9 & 10 & 10 & 11 & 12 \\
\textbf{26} & 6 & 6 & 6 & 6 & 7 & 8 & 8 & 9 & 10 & 11 & \textbf{58} & 8 & 8 & 8 & 8 & 8 & 9 & 10 & 10 & 11 & 12 \\
\textbf{27} & 6 & 6 & 6 & 7 & 7 & 8 & 9 & 9 & 10 & 11 & \textbf{59} & 8 & 8 & 8 & 8 & 9 & 9 & 10 & 11 & 11 & 12 \\
\textbf{28} & 6 & 6 & 6 & 6 & 7 & 8 & 8 & 9 & 10 & 11 & \textbf{60} & 7 & 7 & 7 & 8 & 8 & 9 & 10 & 10 & 11 & 12 \\
\textbf{29} & 7 & 7 & 7 & 7 & 7 & 8 & 9 & 9 & 10 & 11 & \textbf{61} & 8 & 8 & 8 & 8 & 9 & 9 & 10 & 11 & 11 & 12 \\
\textbf{30} & 6 & 6 & 6 & 7 & 7 & 8 & 9 & 9 & 10 & 11 & \textbf{62} & 8 & 8 & 8 & 8 & 9 & 9 & 10 & 11 & 11 & 12 \\
\textbf{31} & 7 & 7 & 7 & 7 & 8 & 8 & 9 & 10 & 10 & 11 & \textbf{63} & 8 & 8 & 8 & 8 & 9 & 9 & 10 & 11 & 12 & 12 \\
\textbf{32} & 5 & 5 & 6 & 6 & 7 & 8 & 9 & 9 & 10 & 11 & \textbf{64} & 6 & 6 & 7 & 7 & 8 & 9 & 10 & 10 & 11 & 12 \\
\bottomrule
\end{tabular}
\end{table*}

\clearpage
\subsection{A sharp binary-weight criterion for attaining the growth bound}
\begin{theorem}\label{si:binary-weight}
Let $N\ge q\ge2$, and let $w(n)$ denote the number of ones in the binary expansion of $n$, with $w(0)=0$. Then
\[
 w(N)\le 1+w(q-1)\quad\Longrightarrow\quad F_q(N)=D_q(N).
\]
For each fixed $q$ this is the largest weight threshold that works for every length. In fact, for all $j\ge0$,
\[
 F_q((4q-1)2^j)=D_q((4q-1)2^j)+1=q+j+2.
\]
\end{theorem}
\begin{proof}
Put $d=\lceil\log_2(N/q)\rceil$, $P=2^d$ and $N=mP+r$, with $0\le r<P$. The ladder $\bigl(2^i\bigr)_{i=0}^d$ supplies a sum of $m+w(r)$ powers by taking $m$ copies of $P$ and the binary expansion of $r$. Splitting any summand greater than one into equal halves raises the number of summands by one, up to $N$. Thus $m+w(r)\le q$ suffices. If $m=q$, then $r=0$. Otherwise $m\le q-1$, and $m-w(m)$ is nondecreasing since $w(m+1)\le w(m)+1$. Whenever $m+w(r)\ge q+1$, the disjoint binary positions of $mP$ and $r$ give
\[
 w(N)=w(m)+w(r)\ge q+1-[m-w(m)]\ge 2+w(q-1).
\]
Under the hypothesis the ladder therefore suffices and costs $d$ additions.

For sharpness set $P=2^{j+2}$. The length $(4q-1)2^j=(q-1)P+3P/4$ exceeds $3qP/4$. The criterion of Proposition~\ref{si:budget-test} excludes the budget $q-1+(j+2)$, since $(q-1)+w(3P/4)=q+1$. Insert the single addition $3P/4=P/2+P/4$ in the ladder before $P$. The resulting chain supplies $q-1$ copies of $P$ and one of $3P/4$, attaining the next budget. The length has weight $w(q-1)+2$.
\end{proof}
For instance, $196=64+64+64+4$ gives $F_4(196)=9$. At $q=4$ the lengths $15,30,60,120,240$ all exceed the growth bound by one.

\subsection{Neighbouring alphabets and the largest symbol count}
Call a count profile optimal if it is realized by a string of cost $F_q(N)$.
\begin{proposition}\label{si:alphabet-equality}
For $1\le q<N$,
\[
 0\le F_{q+1}(N)-F_q(N)\le1.
\]
Equality $F_{q+1}(N)=F_q(N)$ holds precisely when some optimal $q$-symbol profile has a unique largest count.
\end{proposition}
\begin{proof}
Start with an optimal $(q+1)$-symbol profile. Merge its two largest counts. Their sum exceeds every retained count and can be added in at most one extra scalar step, while the alphabet contribution decreases by one. This proves $F_q(N)\le F_{q+1}(N)$. If equality holds, the merged profile is optimal and has a unique largest count.

Conversely take a shortest addition sequence for an optimal $q$-symbol profile. Its largest count $m$ exceeds one because $q<N$ and is the final entry, since any later entries could be discarded. Replace one occurrence of $m$ by the two operands of that last addition. The same chain supplies the resulting $q+1$ counts, so $F_{q+1}(N)\le F_q(N)+1$. If $m$ occurs only once, the shorter chain obtained by deleting its last addition already supplies every new count. This proves the converse.
\end{proof}

\subsection{The sharp overhead away from powers of two}
\begin{proposition}\label{si:nonpower-overhead}
If $N\ge q\ge2$ and $N$ is not a power of two, then
\[
 0\le F_q(N)-\ell(N)\le q-1-\lfloor\log_2(4q/3)\rfloor .
\]
The upper bound is attained at every $N=3\cdot2^k\ge q$, $k\ge0$.
\end{proposition}
\begin{proof}
Write $r=\ell(N)$ and $h=\lfloor\log_2(4q/3)\rfloor$. As in the proof of~\eqref{si:curves-three}, move all trailing doublings of a shortest chain to the beginning. The scaled prefix ends in an addition of distinct operands. Indeed its unscaled prefix is shortest for its endpoint and ends in a step other than doubling its predecessor. If the two operands coincided at an earlier index, deleting the unused predecessor would shorten that prefix. Number the initial $1$ by zero. The indices of the larger and smaller operands of the final addition are at most $r-1$ and $r-2$. Hence $q\le N\le 2^{r-1}+2^{r-2}$, which gives $h\le r$.

Keep the prefix through index $r-h$. Expand the final sum back to entries of this prefix. For $h\ge2$ its two operands expand to at most $2^{h-1}$ and $2^{h-2}$ summands, respectively, since each level of expansion can at most double their number. Their total is at most $3\cdot2^{h-2}\le q$. For $h=1$ there are two summands. If fewer than $q$ remain, split a summand greater than one into its two operands in the retained prefix. Since $N\ge q$, this reaches $q$ summands. Thus $F_q(N)\le q-1+r-h$. The length projection gives $F_q(N)\ge r$.

For $N=3\cdot2^k$, the binary growth bound and the construction by doubling $3$ give $\ell(N)=k+2$. Its binary weight is two, so Theorem~\ref{si:binary-weight} gives $F_q(N)=D_q(N)$. Subtracting $k+2$ gives the claimed upper bound.
\end{proof}

\subsection{Unbounded drops immediately before powers of two}
\begin{corollary}\label{si:mersenne-drops}
For each fixed $q\ge1$,
\[
 \lim_{k\to\infty}\bigl(F_q(2^k-1)-F_q(2^k)\bigr)=+\infty .
\]
The first differences $F_q(N+1)-F_q(N)$ are consequently not eventually periodic.
\end{corollary}
\begin{proof}
Apply Sch\"onhage's bound $\ell(n)\ge\log_2 n+\log_2 w(n)-2.13$ \cite{schoenhage75} to $n=2^k-1$, which has $k$ set bits. Using $F_q(n)\ge\ell(n)$ and~\eqref{si:curves-dyadic} shows that the displayed difference is at least
\[
 \log_2 k+\log_2(1-2^{-k})-2.13-(q-1-\lfloor\log_2 q\rfloor).
\]
This tends to $+\infty$, whereas an eventually periodic sequence of first differences would be bounded.
\end{proof}

\subsection{Effective stabilization when only the alphabet size is fixed}
\label{si:free-horizon-section}
Fix $1\le q\le n$ and write $m=\lambda(n)=\lfloor\log_2 n\rfloor$. At each shift $t$ we may choose a new profile of $q$ positive counts. Doubling an optimal string gives $F_q(2N)\le F_q(N)+1$. Since $F_q(2^t n)\ge\lceil\log_2(2^t n)\rceil$, the integer sequence $F_q(2^t n)-t$ is nonincreasing and bounded below, hence eventually constant. The following bound gives a finite test for its eventual value.

\begin{theorem}\label{si:free-horizon}
For an integer $a\ge0$, put
\[
 G=4a+q-1,\qquad U=2^G-1,\qquad H_q(n,a)=(2G+1)(m+U)+U .
\]
There is a shift $t\ge0$ satisfying $F_q(2^t n)\le m+t+a$ if and only if $t=H_q(n,a)$ satisfies it. The least shift at which $F_q(2^t n)-t$ attains its eventual value is at most $H_q(n,F_q(n)-m)$.
\end{theorem}
\begin{proof}
Suppose the inequality is attained, and take the first such $t$. By transposition choose a shortest chain $C$ supplying $q$ summands of total $2^t n$. Its last entry is the largest chosen summand, and every gate is used by a chosen summand, since otherwise the chain could be shortened. Start with one occurrence of that largest summand and successively add the other $q-1$ summands from $C$, retaining their input edges. This appends $q-1$ increasing partial sums. The combined chain has length $r=F_q(2^t n)$ and all its gates reach its output.

Mark every step other than an immediate doubling and every one of the final $q-1$ additions, including any that doubles its predecessor. At each unmarked step choose the immediate doubling as the decomposition. The minimality of the prefix still makes every gate an ancestor of the output under these choices. If $f$ steps are other than immediate doublings, the growth estimate in Appendix~\ref{dsi:horizon} gives
\[
 f\log_2(2/\varphi)\le r-\log_2(2^t n)\le a,
 \qquad \varphi=(1+\sqrt5)/2.
\]
Since $\log_2(2/\varphi)>1/4$, the number $g$ of marked gates is at most $4a+q-1=G$. Contracting the unmarked doublings gives the run representation of Section~\ref{dsi:horizon}. The proof of (H1) there uses only the number of marked binary sums and the fact that each reaches the output. Thus the final coordinate $E_g$ satisfies $t\le E_g+2^g-1$, and the gate offsets have absolute value at most $C_g=m+2^g-1$.

If $t>H_q(n,a)$, then $t\ge1$ and $E_g>(2g+1)C_g$. The gap lemma of Section~\ref{dsi:horizon} preserves the operand constraints~\eqref{dsi:endpoints}, divides the output by two and removes at least one unmarked doubling. Every run following a marked addition of the final summation has length zero and remains of length zero. Thus the saving is in the prefix $C$, and the recorded edges of the summation still select $q$ positive prefix values, counted with multiplicity, of total $2^{t-1}n$. For $q=1$ the shortened prefix itself supplies the target. Merging coincident values and sorting the prefix gives an addition sequence for these counts. Transposition yields $F_q(2^{t-1}n)\le r-1\le m+(t-1)+a$, contrary to the choice of $t$.

Hence the first success occurs by $H_q(n,a)$, and repeated string doubling carries it to that shift. The converse follows by taking $t=H_q(n,a)$. For the last assertion apply the test to the eventual value minus $m$, a nonnegative integer no greater than $F_q(n)-m$, and use the monotonicity of $H_q(n,a)$ in $a$.
\end{proof}

\subsection{Tables through length 256 and tests of the doubling rule}
\label{si:ext-grid}
The first table above covers 595 admissible pairs $(N,q)$ with $N\le64$ and $q\le10$. Extending the first six columns to $N=256$ gives 1,521 pairs in that domain. The two tables overlap in 369 entries, all equal. Altogether they give 1,747 distinct minima. Tables~\ref{si:ext-low} and~\ref{si:ext-high} below continue Table~\ref{si:curves-values} after length 64.

Two independent programs computed the extension. The first enumerates increasing scalar chains by length and evaluates all $q$-term sums with bit sets. If $v$ is the new last term and $R_j$ and $R'_j$ are the sets of $j$-term sums before and after it is appended, then $R'_0=\{0\}$ and $R'_j=R_j\cup(v+R'_{j-1})$, truncated at the length limit. The second fixes $(N,q)$ and increases the scalar budget from $\lceil\log_2(N/q)\rceil$. It enumerates distinct extensions by sums of two terms and tests for $q$ summands by choosing entries in nonincreasing order, allowing repetitions. At the first feasible budget the maximum must occur in the chosen profile, since an unused final addition could be deleted. A prefix with maximum $m$ and $s$ remaining additions cannot supply a sum exceeding $q2^s m$. These two facts justify the pruning and preserve at least one optimum. Both methods exhaust all smaller admissible budgets.

\begin{table}[htbp]
\centering
\caption{Number of lengths at each excess $\Delta=F_q(N)-\ell(N)$, for $q\le N\le256$.}
\label{si:excess-summary}
\begin{tabular}{@{}rrrrrr@{}}\toprule
$q$ & Lengths & $\Delta=0$ & $\Delta=1$ & $\Delta=2$ & $\Delta=3$\\\midrule
1&256&256&0&0&0\\2&255&255&0&0&0\\3&254&247&7&0&0\\
4&253&179&74&0&0\\5&252&47&193&12&0\\6&251&0&146&99&6\\\bottomrule
\end{tabular}
\end{table}
\begin{figure}[htbp]
\centering\includegraphics[width=.95\linewidth]{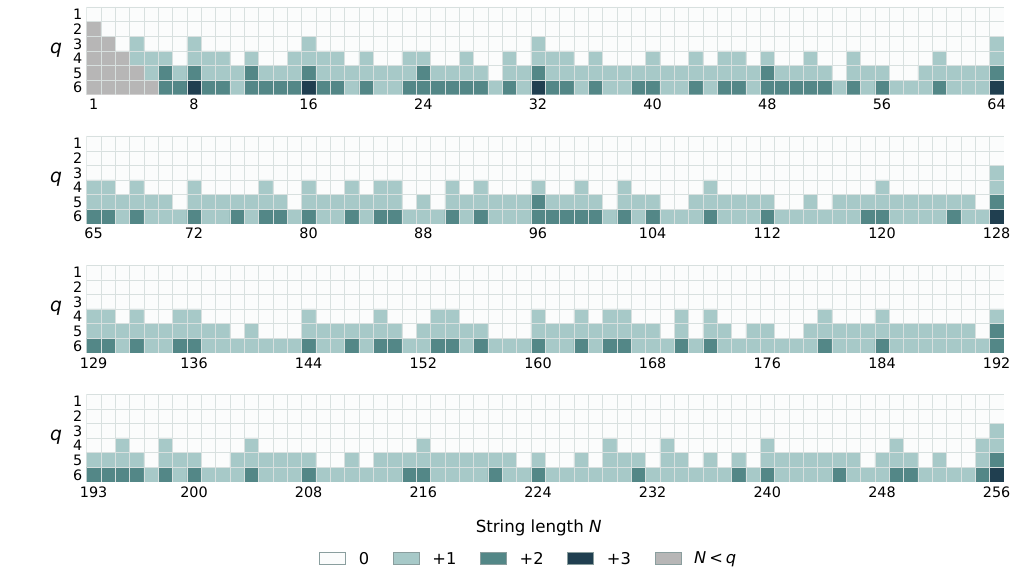}
\caption{Excess $F_q(N)-\ell(N)$ for all 1,521 admissible pairs. Each panel spans 64 consecutive lengths. The six entries at excess three are the powers $8,16,32,64,128,256$ at $q=6$.}
\label{si:ext-map}
\end{figure}

For all $753=\sum_{q=1}^6(129-q)$ pairs with $q\le N\le128$, the computed values satisfy $F_q(2N)=F_q(N)+1$. Over the larger domain this identity has exceptions for each of the six alphabets. The following pairs have equal costs before and after doubling:
\[
\begin{array}{c|r@{\,\to\,}r|r}
q & \multicolumn{2}{c|}{N\ \to\ 2N} & F_q(N)=F_q(2N)\\\hline
1,2,3&191&382&11\\4&1111&2222&14\\5&4607&9214&17\\6&11133&22266&19
\end{array}
\]
An additional agreement test covered all $2{,}775$ pairs with $q\le6$ and $N\le465$. Up to length 464, no length admissible for all six alphabets had $F_1=F_6$. At 465 their common value is 12. The monotonicity in Proposition~\ref{si:alphabet-equality} gives equality for the four intervening alphabets. The files \path{lite_v2/extension256/minima.csv} and \path{lite_v2/extension256/swiadectwa.json} contain the 1,521 values and their constructions. Here the witnesses follow search order. The entropy tie-break in the earlier 595-entry table applies only to its own stored representatives.

\begin{table*}[!htbp]
\centering\small
\caption{Minima at lengths 65--160. Each group starts with $N$, followed by $F_1(N),\ldots,F_6(N)$.}
\label{si:ext-low}
\setlength{\tabcolsep}{3.0pt}\renewcommand{\arraystretch}{1.02}
\begin{tabular}{@{}r*{6}{r}@{\hspace{1.7em}}r*{6}{r}@{\hspace{1.7em}}r*{6}{r}@{}}\toprule
$N$ & 1 & 2 & 3 & 4 & 5 & 6 & $N$ & 1 & 2 & 3 & 4 & 5 & 6 & $N$ & 1 & 2 & 3 & 4 & 5 & 6\\\midrule
\textbf{65} & 7 & 7 & 7 & 8 & 8 & 9 & \textbf{97} & 8 & 8 & 8 & 8 & 9 & 10 & \textbf{129} & 8 & 8 & 8 & 9 & 9 & 10\\
\textbf{66} & 7 & 7 & 7 & 8 & 8 & 9 & \textbf{98} & 8 & 8 & 8 & 8 & 9 & 10 & \textbf{130} & 8 & 8 & 8 & 9 & 9 & 10\\
\textbf{67} & 8 & 8 & 8 & 8 & 9 & 9 & \textbf{99} & 8 & 8 & 8 & 9 & 9 & 10 & \textbf{131} & 9 & 9 & 9 & 9 & 10 & 10\\
\textbf{68} & 7 & 7 & 7 & 8 & 8 & 9 & \textbf{100} & 8 & 8 & 8 & 8 & 9 & 10 & \textbf{132} & 8 & 8 & 8 & 9 & 9 & 10\\
\textbf{69} & 8 & 8 & 8 & 8 & 9 & 9 & \textbf{101} & 9 & 9 & 9 & 9 & 9 & 10 & \textbf{133} & 9 & 9 & 9 & 9 & 10 & 10\\
\textbf{70} & 8 & 8 & 8 & 8 & 9 & 9 & \textbf{102} & 8 & 8 & 8 & 9 & 9 & 10 & \textbf{134} & 9 & 9 & 9 & 9 & 10 & 10\\
\textbf{71} & 9 & 9 & 9 & 9 & 9 & 10 & \textbf{103} & 9 & 9 & 9 & 9 & 10 & 10 & \textbf{135} & 9 & 9 & 9 & 10 & 10 & 11\\
\textbf{72} & 7 & 7 & 7 & 8 & 8 & 9 & \textbf{104} & 8 & 8 & 8 & 8 & 9 & 10 & \textbf{136} & 8 & 8 & 8 & 9 & 9 & 10\\
\textbf{73} & 8 & 8 & 8 & 8 & 9 & 9 & \textbf{105} & 9 & 9 & 9 & 9 & 9 & 10 & \textbf{137} & 9 & 9 & 9 & 9 & 10 & 10\\
\textbf{74} & 8 & 8 & 8 & 8 & 9 & 9 & \textbf{106} & 9 & 9 & 9 & 9 & 9 & 10 & \textbf{138} & 9 & 9 & 9 & 9 & 10 & 10\\
\textbf{75} & 8 & 8 & 8 & 8 & 9 & 10 & \textbf{107} & 9 & 9 & 9 & 9 & 10 & 10 & \textbf{139} & 10 & 10 & 10 & 10 & 10 & 11\\
\textbf{76} & 8 & 8 & 8 & 8 & 9 & 9 & \textbf{108} & 8 & 8 & 8 & 9 & 9 & 10 & \textbf{140} & 9 & 9 & 9 & 9 & 10 & 10\\
\textbf{77} & 8 & 8 & 8 & 9 & 9 & 10 & \textbf{109} & 9 & 9 & 9 & 9 & 10 & 10 & \textbf{141} & 10 & 10 & 10 & 10 & 10 & 11\\
\textbf{78} & 8 & 8 & 8 & 8 & 9 & 10 & \textbf{110} & 9 & 9 & 9 & 9 & 10 & 10 & \textbf{142} & 10 & 10 & 10 & 10 & 10 & 11\\
\textbf{79} & 9 & 9 & 9 & 9 & 9 & 10 & \textbf{111} & 9 & 9 & 9 & 9 & 10 & 10 & \textbf{143} & 10 & 10 & 10 & 10 & 10 & 11\\
\textbf{80} & 7 & 7 & 7 & 8 & 8 & 9 & \textbf{112} & 8 & 8 & 8 & 8 & 9 & 10 & \textbf{144} & 8 & 8 & 8 & 9 & 9 & 10\\
\textbf{81} & 8 & 8 & 8 & 8 & 9 & 9 & \textbf{113} & 9 & 9 & 9 & 9 & 9 & 10 & \textbf{145} & 9 & 9 & 9 & 9 & 10 & 10\\
\textbf{82} & 8 & 8 & 8 & 8 & 9 & 9 & \textbf{114} & 9 & 9 & 9 & 9 & 9 & 10 & \textbf{146} & 9 & 9 & 9 & 9 & 10 & 10\\
\textbf{83} & 8 & 8 & 8 & 9 & 9 & 10 & \textbf{115} & 9 & 9 & 9 & 9 & 10 & 10 & \textbf{147} & 9 & 9 & 9 & 9 & 10 & 11\\
\textbf{84} & 8 & 8 & 8 & 8 & 9 & 9 & \textbf{116} & 9 & 9 & 9 & 9 & 9 & 10 & \textbf{148} & 9 & 9 & 9 & 9 & 10 & 10\\
\textbf{85} & 8 & 8 & 8 & 9 & 9 & 10 & \textbf{117} & 9 & 9 & 9 & 9 & 10 & 10 & \textbf{149} & 9 & 9 & 9 & 10 & 10 & 11\\
\textbf{86} & 8 & 8 & 8 & 9 & 9 & 10 & \textbf{118} & 9 & 9 & 9 & 9 & 10 & 10 & \textbf{150} & 9 & 9 & 9 & 9 & 10 & 11\\
\textbf{87} & 9 & 9 & 9 & 9 & 9 & 10 & \textbf{119} & 9 & 9 & 9 & 9 & 10 & 11 & \textbf{151} & 10 & 10 & 10 & 10 & 10 & 11\\
\textbf{88} & 8 & 8 & 8 & 8 & 9 & 9 & \textbf{120} & 8 & 8 & 8 & 9 & 9 & 10 & \textbf{152} & 9 & 9 & 9 & 9 & 10 & 10\\
\textbf{89} & 9 & 9 & 9 & 9 & 9 & 10 & \textbf{121} & 9 & 9 & 9 & 9 & 10 & 10 & \textbf{153} & 9 & 9 & 9 & 10 & 10 & 11\\
\textbf{90} & 8 & 8 & 8 & 9 & 9 & 10 & \textbf{122} & 9 & 9 & 9 & 9 & 10 & 10 & \textbf{154} & 9 & 9 & 9 & 10 & 10 & 11\\
\textbf{91} & 9 & 9 & 9 & 9 & 10 & 10 & \textbf{123} & 9 & 9 & 9 & 9 & 10 & 10 & \textbf{155} & 10 & 10 & 10 & 10 & 11 & 11\\
\textbf{92} & 8 & 8 & 8 & 9 & 9 & 10 & \textbf{124} & 9 & 9 & 9 & 9 & 10 & 10 & \textbf{156} & 9 & 9 & 9 & 9 & 10 & 11\\
\textbf{93} & 9 & 9 & 9 & 9 & 10 & 10 & \textbf{125} & 9 & 9 & 9 & 9 & 10 & 11 & \textbf{157} & 10 & 10 & 10 & 10 & 10 & 11\\
\textbf{94} & 9 & 9 & 9 & 9 & 10 & 10 & \textbf{126} & 9 & 9 & 9 & 9 & 10 & 10 & \textbf{158} & 10 & 10 & 10 & 10 & 10 & 11\\
\textbf{95} & 9 & 9 & 9 & 9 & 10 & 10 & \textbf{127} & 10 & 10 & 10 & 10 & 10 & 11 & \textbf{159} & 10 & 10 & 10 & 10 & 10 & 11\\
\textbf{96} & 7 & 7 & 7 & 8 & 9 & 9 & \textbf{128} & 7 & 7 & 8 & 8 & 9 & 10 & \textbf{160} & 8 & 8 & 8 & 9 & 9 & 10\\
\bottomrule\end{tabular}
\end{table*}

\begin{table*}[!htbp]
\centering\small
\caption{Minima at lengths 161--256. Each group starts with $N$, followed by $F_1(N),\ldots,F_6(N)$.}
\label{si:ext-high}
\setlength{\tabcolsep}{3.0pt}\renewcommand{\arraystretch}{1.02}
\begin{tabular}{@{}r*{6}{r}@{\hspace{1.7em}}r*{6}{r}@{\hspace{1.7em}}r*{6}{r}@{}}\toprule
$N$ & 1 & 2 & 3 & 4 & 5 & 6 & $N$ & 1 & 2 & 3 & 4 & 5 & 6 & $N$ & 1 & 2 & 3 & 4 & 5 & 6\\\midrule
\textbf{161} & 9 & 9 & 9 & 9 & 10 & 10 & \textbf{193} & 9 & 9 & 9 & 9 & 10 & 11 & \textbf{225} & 10 & 10 & 10 & 10 & 10 & 11\\
\textbf{162} & 9 & 9 & 9 & 9 & 10 & 10 & \textbf{194} & 9 & 9 & 9 & 9 & 10 & 11 & \textbf{226} & 10 & 10 & 10 & 10 & 10 & 11\\
\textbf{163} & 9 & 9 & 9 & 10 & 10 & 11 & \textbf{195} & 9 & 9 & 9 & 10 & 10 & 11 & \textbf{227} & 10 & 10 & 10 & 10 & 11 & 11\\
\textbf{164} & 9 & 9 & 9 & 9 & 10 & 10 & \textbf{196} & 9 & 9 & 9 & 9 & 10 & 11 & \textbf{228} & 10 & 10 & 10 & 10 & 10 & 11\\
\textbf{165} & 9 & 9 & 9 & 10 & 10 & 11 & \textbf{197} & 10 & 10 & 10 & 10 & 10 & 11 & \textbf{229} & 10 & 10 & 10 & 11 & 11 & 11\\
\textbf{166} & 9 & 9 & 9 & 10 & 10 & 11 & \textbf{198} & 9 & 9 & 9 & 10 & 10 & 11 & \textbf{230} & 10 & 10 & 10 & 10 & 11 & 11\\
\textbf{167} & 10 & 10 & 10 & 10 & 11 & 11 & \textbf{199} & 10 & 10 & 10 & 10 & 11 & 11 & \textbf{231} & 10 & 10 & 10 & 10 & 11 & 12\\
\textbf{168} & 9 & 9 & 9 & 9 & 10 & 10 & \textbf{200} & 9 & 9 & 9 & 9 & 10 & 11 & \textbf{232} & 10 & 10 & 10 & 10 & 10 & 11\\
\textbf{169} & 10 & 10 & 10 & 10 & 10 & 11 & \textbf{201} & 10 & 10 & 10 & 10 & 10 & 11 & \textbf{233} & 10 & 10 & 10 & 11 & 11 & 11\\
\textbf{170} & 9 & 9 & 9 & 10 & 10 & 11 & \textbf{202} & 10 & 10 & 10 & 10 & 10 & 11 & \textbf{234} & 10 & 10 & 10 & 10 & 11 & 11\\
\textbf{171} & 10 & 10 & 10 & 10 & 10 & 11 & \textbf{203} & 10 & 10 & 10 & 10 & 11 & 11 & \textbf{235} & 11 & 11 & 11 & 11 & 11 & 12\\
\textbf{172} & 9 & 9 & 9 & 10 & 10 & 11 & \textbf{204} & 9 & 9 & 9 & 10 & 10 & 11 & \textbf{236} & 10 & 10 & 10 & 10 & 11 & 11\\
\textbf{173} & 10 & 10 & 10 & 10 & 11 & 11 & \textbf{205} & 10 & 10 & 10 & 10 & 11 & 11 & \textbf{237} & 11 & 11 & 11 & 11 & 11 & 12\\
\textbf{174} & 10 & 10 & 10 & 10 & 10 & 11 & \textbf{206} & 10 & 10 & 10 & 10 & 11 & 11 & \textbf{238} & 10 & 10 & 10 & 10 & 11 & 12\\
\textbf{175} & 10 & 10 & 10 & 10 & 11 & 11 & \textbf{207} & 10 & 10 & 10 & 10 & 11 & 11 & \textbf{239} & 11 & 11 & 11 & 11 & 11 & 12\\
\textbf{176} & 9 & 9 & 9 & 9 & 10 & 10 & \textbf{208} & 9 & 9 & 9 & 9 & 10 & 11 & \textbf{240} & 9 & 9 & 9 & 10 & 10 & 11\\
\textbf{177} & 10 & 10 & 10 & 10 & 10 & 11 & \textbf{209} & 10 & 10 & 10 & 10 & 10 & 11 & \textbf{241} & 10 & 10 & 10 & 10 & 11 & 11\\
\textbf{178} & 10 & 10 & 10 & 10 & 10 & 11 & \textbf{210} & 10 & 10 & 10 & 10 & 10 & 11 & \textbf{242} & 10 & 10 & 10 & 10 & 11 & 11\\
\textbf{179} & 10 & 10 & 10 & 10 & 11 & 11 & \textbf{211} & 10 & 10 & 10 & 10 & 11 & 11 & \textbf{243} & 10 & 10 & 10 & 10 & 11 & 11\\
\textbf{180} & 9 & 9 & 9 & 10 & 10 & 11 & \textbf{212} & 10 & 10 & 10 & 10 & 10 & 11 & \textbf{244} & 10 & 10 & 10 & 10 & 11 & 11\\
\textbf{181} & 10 & 10 & 10 & 10 & 11 & 11 & \textbf{213} & 10 & 10 & 10 & 10 & 11 & 11 & \textbf{245} & 10 & 10 & 10 & 10 & 11 & 12\\
\textbf{182} & 10 & 10 & 10 & 10 & 11 & 11 & \textbf{214} & 10 & 10 & 10 & 10 & 11 & 11 & \textbf{246} & 10 & 10 & 10 & 10 & 11 & 11\\
\textbf{183} & 10 & 10 & 10 & 10 & 11 & 11 & \textbf{215} & 10 & 10 & 10 & 10 & 11 & 12 & \textbf{247} & 11 & 11 & 11 & 11 & 11 & 12\\
\textbf{184} & 9 & 9 & 9 & 10 & 10 & 11 & \textbf{216} & 9 & 9 & 9 & 10 & 10 & 11 & \textbf{248} & 10 & 10 & 10 & 10 & 11 & 11\\
\textbf{185} & 10 & 10 & 10 & 10 & 11 & 11 & \textbf{217} & 10 & 10 & 10 & 10 & 11 & 11 & \textbf{249} & 10 & 10 & 10 & 11 & 11 & 12\\
\textbf{186} & 10 & 10 & 10 & 10 & 11 & 11 & \textbf{218} & 10 & 10 & 10 & 10 & 11 & 11 & \textbf{250} & 10 & 10 & 10 & 10 & 11 & 12\\
\textbf{187} & 10 & 10 & 10 & 10 & 11 & 11 & \textbf{219} & 10 & 10 & 10 & 10 & 11 & 11 & \textbf{251} & 11 & 11 & 11 & 11 & 11 & 12\\
\textbf{188} & 10 & 10 & 10 & 10 & 11 & 11 & \textbf{220} & 10 & 10 & 10 & 10 & 11 & 11 & \textbf{252} & 10 & 10 & 10 & 10 & 11 & 11\\
\textbf{189} & 10 & 10 & 10 & 10 & 11 & 11 & \textbf{221} & 10 & 10 & 10 & 10 & 11 & 12 & \textbf{253} & 11 & 11 & 11 & 11 & 11 & 12\\
\textbf{190} & 10 & 10 & 10 & 10 & 11 & 11 & \textbf{222} & 10 & 10 & 10 & 10 & 11 & 11 & \textbf{254} & 11 & 11 & 11 & 11 & 11 & 12\\
\textbf{191} & 11 & 11 & 11 & 11 & 11 & 12 & \textbf{223} & 11 & 11 & 11 & 11 & 11 & 12 & \textbf{255} & 10 & 10 & 10 & 11 & 11 & 12\\
\textbf{192} & 8 & 8 & 8 & 9 & 10 & 10 & \textbf{224} & 9 & 9 & 9 & 9 & 10 & 11 & \textbf{256} & 8 & 8 & 9 & 9 & 10 & 11\\
\bottomrule\end{tabular}
\end{table*}

\clearpage
\clearpage
\section{The first constant interval after a dyadic multiple}\label{si:offsets}
Put $Q=2^k$. Choosing $q$ copies of $Q$ gives $F_q(qQ)=q+k-1$. On $qQ<N\le2qQ$ the growth bound is $q+k$. We count the consecutive integer lengths starting at $qQ+1$ that attain this bound. All limits below keep $q$ fixed. Write $w(x)$ for binary weight.
\subsection{Positive offsets attaining the growth bound}
For $u\ge1$ put $\mathcal T_u=\{2^i:0\le i\le u\}\cup\{3\cdot2^j:j\ge u-1\}$. Let $\tau(b)$ be the fewest terms summing to $b$ from one such set, minimized over $u$ with repetitions allowed. For $3\cdot2^{u-1}>b$ only powers contribute. The test thus requires finitely many values of $u$ and the pure binary alternative.
\begin{theorem}\label{si:offsetmask}
For fixed $q\ge2$, $b\ge1$ and every sufficiently large $k$,
\[
 F_q(q2^k+b)=q+k\quad\Longleftrightarrow\quad w(b)\le p
 \quad\text{or}\quad (3\mid q\ \text{and}\ \tau(b)\le q/3),
 \qquad p=\lfloor q/2\rfloor .
\]
\end{theorem}
\begin{proof}
The pure ladder to $2Q$ supplies $qQ$ using $p$ copies of $2Q$ and, for odd $q$, one $Q$. This leaves $p$ places for the bits of $b$. For the second construction, follow the powers to $B=2^u$, switch to $3B/2$, then double to $3Q/2$. Use $2q/3$ copies of the last term and the chosen terms for $b$. For fixed $b,u$ all occur for large $k$. Split nonunit terms into their operands until there are $q$ terms.

Suppose $w(b)>p$ and $Q>b$. A pure ladder needs $p+(q\bmod2)+w(b)>q$ terms. In any other candidate of length $k+1$, the maximum $X$ exceeds $Q$ and $a_i>2^{i-1}$ at each step. Section~\ref{si:fastchains} shows that each term has at most two bits, $X\le3Q/2$, and $X>5Q/4$ forces a single switch from powers to $3B/2,3B,\ldots,3Q/2$. Indeed, a first switch to $B+v$ with $v\le B/4$ caps $X$ at $5Q/4$. After a switch to $3B/2$ an immediate second departure gives at most $5B/2$ at the next step, and a delayed one multiplies the normalized growth by at most $3/4$.

Summing the at most $2q$ bits involves at most $C=2q-w(q)-w(b)$ binary carries. Negative $C$ excludes a representation. Put $h=\lfloor\log_2 b\rfloor$. Each input bit above $h$ must reach at least position $k$, hence starts at or above $k-C$. Choose $k$ so that
\[
 Q>b,\qquad 2q2^h<2^{k-C},\qquad(q-1)2^{C+h}<Q/4.
\]
Low input bits sum to $b$ modulo $2^{k-C}$ and their sum is less than that modulus. Thus low bits sum to $b$ and high bits to $qQ$.

A mixed term $2^a+2^t$, $a\ge k-C$, $t\le h$, occurs at step $a+1$. Therefore $X\le2^{k-a}(2^a+2^t)\le Q+2^{C+h}$. A term below $Q$ is at most $3Q/4$ by the weight bound. Even one such term would give total below $qQ$. Thus the only selected values can be $Q$ and the last term $X=Q+2^v$, giving $b=r2^v$ with $1\le r\le q$. For $q=2$ and $q\ge4$ the smallest number of weight $p+1$ exceeds $q$, contradicting $w(b)>p$. For $q=3$ only $r=3$ can have weight exceeding one, and then $b\in\mathcal T_1$.

Otherwise, high and low terms are separate. For $X\le5Q/4$ at least $\lceil4q/5\rceil+\lceil w(b)/2\rceil>q$ terms are required since $w(b)>q/2$. For $X>5Q/4$ the chain has the single switch above and needs at least $\lceil2q/3\rceil$ high terms. At least one low term is a nonpower since $\lceil2q/3\rceil+w(b)>q$. Thus $3B/2\le b$ and all high terms occur after the switch for sufficiently large $k$. Their sum $qQ$ is divisible by three. Hence $3\mid q$ and the at most $q/3$ low terms belong to one $\mathcal T_u$.
\end{proof}
\subsection{Width and its dependence on alphabet size}
\begin{theorem}\label{si:plateauwidth}
For sufficiently large $k$ the interval has width
\[
 W(1)=2,\qquad W(q)=(2+\mathbf1_{\{3\mid q\}})2^{\lfloor q/2\rfloor}-2\quad(q\ge2).
\]
Its value is $q+k$, and $F_q(qQ+W(q)+1)=q+k+1$.
\end{theorem}
\begin{proof}
Up to $2^{p+1}-2$ every positive offset has weight at most $p$. The next, $2^{p+1}-1$, has $p+1$ consecutive ones and ends the interval when $3\nmid q$. When $3\mid q$, pair these ones from the top, leaving the unit bit if necessary. The $\lceil(p+1)/2\rceil\le q/3$ terms belong to $\mathcal T_1$. All further offsets up to $3\cdot2^p-2$ again have weight at most $p$.

For $b=3\cdot2^p-1$ we show $\tau(b)\ge p+1$. Fix $B=2^u$ and $T=B/2=2^m$. If $3T>b$, only powers occur. Otherwise $m\le p$. Merge equal powers below $T$ until the low part is $T-1$, with $m$ set bits. The remaining sum in units of $T$ is $3\cdot2^{p-m}-1$, using $1,2,3,6,12,\ldots$. In a minimal representation at most one 1 and at most two 2's occur. A 1 cannot coexist with a 2 since their sum is 3. Modulo three the small terms must thus consist of a single 2. The remaining amount divided by three is $2^{p-m}-1$ and needs at least $p-m$ powers. This gives $p+1>q/3$ terms. Theorem~\ref{si:offsetmask} settles the first missing offset. Appending one symbol to the preceding string gives the one-step upper bound there. For $q=1$, $Q+1,Q+2$ have chains of length $k+1$, whereas $Q+3$ has three bits for $k\ge2$ and cannot end such a chain by Section~\ref{si:fastchains}.
\end{proof}

For $q=1,\ldots,10$ the widths are $2,2,4,6,6,22,14,30,46,62$. In general
\[
 W(q+6)+2=8(W(q)+2)\ (q\ge2),\qquad W(6j)-W(6j+1)=8^j\ (j\ge1).
\]
If neither $2p$ nor $2p+1$ is divisible by three, their sets of offsets attaining the growth bound agree on every fixed finite window once $k$ is large enough, as for $(4,5)$ and $(10,11)$. For $q=7,8,9,10$ the first exponents from which the respective widths persist are $5,7,6,7$. The constructions work for $k\ge p$, since the largest power needed for these offsets is at most $2^{p+1}$ and the largest ternary term used at the exceptional offset is at most $3\cdot2^{p-1}$. At $b=W(q)+1$ the separation bounds suffice jointly for $k\ge30$ ($h\le5$, $C\le12$). On $2\le k\le43$, \texttt{check\_edges.cpp} enumerates all chains by extending the last term with every earlier partner for which $a_i>2^{i-1}$ continues to hold. It tests $q$ summands at offset $b$, allowing repetition. The sets of $k$ attaining the bound are respectively $\{2,3,4\}$, $\{4,6\}$, $\{5\}$ and $\{6\}$. The last such exponent excludes earlier stabilization in each case.

For $q=10$, $k=6$, the constant interval $641\le N\le750$ has width 110. At offset 63, $703=7\cdot96+24+6+1$ uses ten terms of $1,2,4,6,12,24,48,96$. The next scale has width 62, with cost 17 at $1281,\ldots,1342$ and 18 at 1343.

\subsection{Local changes between adjacent alphabets}
Let $u_q(N)=F_{q+1}(N)-F_q(N)\in\{0,1\}$ for $N\ge q+1$ (Section~S5) and $v_q(N)=F_q(N+1)-F_q(N)$. Then $v_{q+1}(N)-v_q(N)=u_q(N+1)-u_q(N)$. The increments differ where $u_q$ switches. A rise at fixed $N$ cannot become a fall upon adding one symbol. Of 1014 edges on $10\le N\le1024$, going from nine symbols to ten preserves 695 increments, removes 169 jumps and introduces 150. For a scalar budget $s\ge1$ let $J_q(s)=\{N\ge q:F_q(N)\le q-1+s\}$. Then
\[
 (J_q(s)+\{0,1,2\})\cap[q+1,\infty)\subseteq J_{q+1}(s).
\]
One may add a count 1 or 2, using the first addition if needed. To keep $N$ fixed, split a nonunit count into its two operands. When all counts equal 1, the unshifted length lies outside the intersection.
\section{The sharp alphabet threshold and the shape of the oscillations}
\label{si:band-threshold}
\subsection{A two-level formula on an entire band}
Write $P=2^d$ and $I_{q,d}=\{N\in\mathbb N:qP/2<N\le qP\}$ for $d\ge1$. The lower bound in Section~\ref{si:curves} equals $D=q-1+d$ on this band. The power-of-two chain $1,2,\ldots,P$ requires a minimum of
\[
 f_P(N)=\lfloor N/P\rfloor+w(N\bmod P)
\]
summands for $N$, by carrying pairs of equal powers up to $P$. Splitting a power greater than one into two halves gives every number of summands from $f_P(N)$ to $N$. We call $N$ an exception to the power-of-two test if $f_P(N)>q$ but some other chain of $d$ additions supplies $q$ summands for $N$.

For $d\ge2$, define the following set of distances from the right endpoint, together with its indicator and largest element:
\begin{equation}
 \mathcal A_d=\{jP-r:1\le r<P,\ 1\le j<w(r)\},\qquad
 e_d(h)=\mathbf 1_{\mathcal A_d}(h),\qquad M_d=(d-2)P+1.
 \label{si:band-H}
\end{equation}
In fact $\max \mathcal A_d=M_d$. The largest possible $j$, namely $d-1$, requires $r=P-1$. For smaller $j$ the distance is at most $(d-2)P-1$. For $h=qP-N$, $e_d(h)=\mathbf 1_{\{f_P(N)>q\}}$, including $N$ divisible by $P$. Let $T_d$ be the least positive integer such that $F_q(N)=D+e_d(qP-N)$ throughout $I_{q,d}$ for all $q\ge T_d$.

A failure of the power-of-two test leaves two possibilities. A different chain of the same length may supply the missing representation, or one more addition may be necessary. We have to distinguish them uniformly in $N$. A competing chain that grows too slowly already fails because even $q$ copies of its largest term fall short. For the chains that grow fast enough, the proof uses a weighted count of binary digits. Adding the $q$ terms can only decrease their total digit cost through carries. This gives a restriction on every possible competitor, which a concrete chain then attains just below the threshold.

\begin{theorem}\label{si:sharp-T}
For every $d\ge4$,
\[
 T_d=\lfloor 5d/2\rfloor-3 .
\]
At $q_*=T_d-1$ the unique exception to the power-of-two test is $N_*=(q_*-d+2)P-1$, at distance $M_d$ from the right endpoint.
\end{theorem}
\begin{proof}
Suppose a chain of $d$ additions supplies $q$ summands for a length in the band. Its largest term exceeds $P/2$, so at every step $i\ge1$ one has $2^{i-1}<a_i\le2^i$. Every entry has at most two binary ones. To see this, in $a_{i+1}>2^i$ one operand must be $a_i$. If $a_i=2^i$, the entire prefix consists of powers of two. Otherwise, by induction, $a_i=2^{i-1}+2^t$ with $t\le i-2$. Doubling preserves weight. Any smaller partner must exceed $2^{i-1}-2^t\ge 2^{i-2}$ and must therefore be $a_{i-1}$. If $a_{i-1}=2^{i-1}$ the sum has two ones. If $a_{i-1}=2^{i-2}+2^v$ with $v\le i-3$, the requirement that the sum exceed $2^i$ forces $t=i-2$, again giving weight two.

Apart from the power-of-two chain, a chain ending above $5P/8$ must consist of powers up to $B=2^u$, followed by $3B/2,3B,\ldots,3P/4$. Indeed $a_i/2^i$ is nonincreasing. A first departure from doubling at $B$ must add $B/2$, since any smaller partner would give at most $5B/4$ at that step. A second departure immediately after $3B/2$ gives at most $5B/2$ at a step with ideal maximum $4B$. After an intervening doubling, the largest different partner is at most half the current maximum, so the normalized maximum drops to at most $(3/4)^2$. Both possibilities preclude $a_d>5P/8$.

For $U$ a power of two and $\alpha\ge1$ set
\[
 g_{U,\alpha}(x)=\lfloor x/U\rfloor+\alpha w(x\bmod U).
\]
This function is subadditive. Assign cost one to each copy of $U$ and cost $\alpha$ to each lower binary digit. Carrying a pair of digits never increases their total cost, including when the carry produces $U$.

On a chain ending at $3P/4$ of the indicated form take $U=P/4$, $g=g_{U,3/2}$. Every available term $a$ satisfies $g(a)\le3$. Below $U$ its weight is at most two. Between $U$ and $2U$ the remainder has weight at most one. The only available values in $[2U,3U]$ are $2U,3U$. Write $N=bU+s$, $0\le s<U$, $j=b\bmod4$. Then
\begin{align}
 4f_P(N)&=g(N)+\tfrac52w(s)+4w(j)-j
 \le 3q+\tfrac52(d-2)+5=3q+\tfrac52d .
 \label{si:band-upper3}
\end{align}
The maximum of $4w(j)-j$ is attained only at $j=3$. An exception requires $f_P(N)\ge q+1$, hence $q\le\lfloor5d/2\rfloor-4$.

On a chain with maximum at most $5P/8$ put $V=P/8$ and $g=g_{V,1}$. Every term satisfies $g(a)\le5$. This holds immediately for a multiple of $V$ or a term below $V$. Otherwise at most one bit is below $V$ and the other contributes $1,2$ or $4$ to $\lfloor a/V\rfloor$. Now $N=bV+s$, $0\le s<V$, $j=b\bmod8$ give
\begin{align}
 8f_P(N)&=g(N)+7w(s)+8w(j)-j
 \le5q+7(d-3)+17=5q+7d-4.
 \label{si:band-upper5}
\end{align}
An exception requires $q\le\lfloor7d/3\rfloor-4<\lfloor5d/2\rfloor-4$ for $d\ge4$.

For $q\ge\lfloor5d/2\rfloor-3$ both inequalities exclude an exception. The next power-of-two chain, ending at $2P$, reaches all the remaining lengths with $q$ summands. Its possible failures at $N\le2qP$ have deficits at most $M_{d+1}=2(d-1)P+1$, whereas $2qP-N\ge qP>M_{d+1}$ since $q\ge2d-1$.

At $q=q_*=\lfloor5d/2\rfloor-4$, inequality~\eqref{si:band-upper3} leaves at most $1/2$ of slack above $4(q+1)$. An exception therefore requires $f_P(N)=q+1$, $j=3$ and $w(s)=d-2$. Thus $N\bmod P=P-1$ and $N=N_*$. The length lies in the band since $q_*/2-d+2=\lfloor d/2\rfloor/2\ge1$. If $d=2u$, choose $4(u-1)$ copies of $3P/4$ and the $u$ entries $3\cdot4^i$ for $0\le i<u$ on the chain $1,2,3,6,\ldots,3P/4$. These latter terms sum to $P-1$. For $d=2u+1$ take $4(u-1)+2$ copies of $3P/4$ and the same $u$ entries, now of sum $P/2-1$. The $q_*$ terms sum to $N_*$ in both cases. This exception proves sharpness.
\end{proof}

\subsection{The two alphabet sizes immediately below the threshold}
\begin{proposition}\label{si:prethreshold}
At $q=T_d-2$ and even $d\ge4$ the complete two-level formula already holds. At odd $d\ge5$ one predicted increase disappears, at $N=(q-d+2)P-1$. At $q=T_d-1$ the unique discrepancy of Theorem~\ref{si:sharp-T} also lowers the cost by one relative to that formula.
\end{proposition}
\begin{proof}
For $d\ge10$, $T_d-2>\lfloor7d/3\rfloor-4$, so it suffices to consider the chain ending at $3P/4$. In \eqref{si:band-upper3} the slack above $4(q+1)$ is at most $3/2$. Again one must have $j=3$, $w(s)=d-2$ and $f_P(N)=q+1$. The sole candidate is $N=(q-d+2)P-1$. At both alphabet sizes $q\ge2d-1$, so the next budget suffices throughout the band.

If $d=2u$, the candidate at $q=T_d-2$ equals $(3u-3)P-1\equiv2\pmod3$ and $3q-g_{U,3/2}(N)=1$. Subadditivity bounds the total loss $\sum_i(3-g_{U,3/2}(c_i))$ of the chosen $q$ terms by one. At least one term must be a power of two for the sum to be nonzero modulo three. Powers below $U$ have loss $3/2$, $U$ has loss two and $2U$ has loss one. Consequently just one power, $2U$, can occur. This forces the power prefix to extend to $2U$, leaving only $3U$ in the subsequent part of the chain. All chosen terms would be divisible by $U$, whereas $N\equiv U-1\pmod U$.

For $d=2u+1$ the candidate is $(3u-2)P-1$. Take $4u-3$ copies of $3P/4$ and the $u$ terms $1$ and $3\cdot2^{2i+1}$ for $0\le i\le u-2$. Their low-order sum is $P/4-1$. This realizes the candidate with $5u-3=q$ terms.

Table~\ref{si:band-small} covers $4\le d\le9$, including the case $d=9$ where \eqref{si:band-upper5} allows equality at $q=T_d-2$. The finite check starts at $a_0=1$ and, at step $i+1$, tries each distinct pair sum greater than $2^i$. This enumerates all chains of $d$ additions that could supply a band length. For each chain $C$ it forms $S_0=\{0\}$, $S_{i+1}=S_i+C$ through $i+1=q$. The union gives precisely the lengths at cost $D$. For each other length it verifies reachability on the power-of-two chain ending at $2P$ or, if necessary, tests all growing chains of length $d+1$. A prefix with current maximum $m$ and $s$ steps left may be discarded when $q2^s m<N$. These operations are implemented in \texttt{check\_threshold.py}.
\end{proof}

\begin{table}[htbp]\centering\small
\caption{All discrepancies from the two-level formula in the two bands preceding the threshold, for the finite part of Proposition~\ref{si:prethreshold}. Each listed length has cost $D$. The entries also verify the upper bound $D+1$ on the rest of both bands.}
\label{si:band-small}
\begin{tabular}{rrrr}\toprule
$d$ & $T_d$ & Lengths at $q=T_d-2$ & Lengths at $q=T_d-1$\\\midrule
4&7&$\varnothing$&63\\5&9&127&159\\6&12&$\varnothing$&447\\
7&14&895&1\,023\\8&17&$\varnothing$&2\,559\\9&19&5\,119&5\,631\\\bottomrule
\end{tabular}\end{table}

\subsection{Reflection, run lengths and subdivision at the next dyadic scale}
For $d\ge2$, in the entire integer interval $0\le h\le M_d$,
\begin{equation}
 e_d(h)+e_d(M_d-h)=1.\label{si:band-reflection}
\end{equation}
Indeed write $h=jP-r$ with $j=\lceil h/P\rceil$, $0\le r<P$. The indicator equals one when $w(r)>j$, also at $h=0$ and at multiples of $P$. Reflection replaces $(j,r)$ by $(d-1-j,P-1-r)$, and $w(P-1-r)=d-w(r)$. Thus the two inequalities are complementary.

On each level every maximal run in $[0,M_d]$ has length $2^t-1$, $1\le t\le d-1$, and the multiplicity at that level is $2^{d-t-1}$. To count high runs, scan $r$ upwards within a fixed block $j\ge1$. A high run begins when $r$ is odd with $w(r)=j+1$, since only the increment of an even integer raises its weight. If the second-lowest set bit has position $t$, write
\[
 r=K2^{t+1}+2^t+1,\qquad w(K)=j-1 .
\]
Through $(K+1)2^{t+1}-1$ every residue has at least $j+1$ ones. The next residue has weight $w(K+1)\le j$ or leaves the block. The run length is $2^t-1$ and the number of choices of $K$ in this block is $\binom{d-t-1}{j-1}$. Summing over $j$ gives the multiplicity. Reflection gives the low runs in reverse order. Consequently there are $2^{d-1}-1$ high runs, and the limiting fraction of high runs of width $2^t-1$ is $2^{-t}$ for fixed $t$ as $d$ grows. The block multiplicities obey Pascal's recurrence. These multiplicities count whole runs on $[0,M_d]$. For $d\ge4$ and $q\ge T_d$, we have $T_d\ge 2d-2$, so $M_d<qP/2$. The band therefore contains this entire window. The remaining deficits $M_d<h<qP/2$ form a separate run at level zero. A table limited to a smaller range of lengths may show just part of a run.

For $h=jP-r\ge1$, the distances $2h$ and $2h-1$ at dyadic scale $d+1$ have residues $2r$ and $2r+1$ and the same $j$. Hence
\[
 e_{d+1}(2h)=e_d(h),\qquad
 e_{d+1}(2h-1)=e_d(h)+\mathbf1_{\{w(r)=j\}}.
\]
The first equality also holds at zero. In set notation the following union is disjoint:
\begin{equation}
 \mathcal A_{d+1}=2\mathcal A_d\ \dot\cup\ (2\mathcal A_d-1)\ \dot\cup\
 \{2(w(r)P-r)-1:1\le r<P\}.\label{si:band-refine}
\end{equation}
The final set has $P-1$ elements, one per nonzero residue, with unique parent $j=w(r)$. Thus $|\mathcal A_{d+1}|=2|\mathcal A_d|+2^d-1$. If both bands at a fixed $q$ satisfy the two-level formula, $F_q(2N)=F_q(N)+1$ throughout $I_{q,d}$. For $N<qP$ additionally $F_q(2N+1)=F_q(N)+1+\mathbf1_{\{w(r)=j\}}$ with $r=N\bmod P$, $j=q-\lfloor N/P\rfloor$.

\subsection{Counting elevations in a full or partial band}
Counting residues of each binary weight gives
\[
 |\mathcal A_d|=\sum_{r=1}^{P-1}(w(r)-1)=(d-2)2^{d-1}+1.
\]
For $d\ge4$ and $q\ge T_d$, the entire set lies in $0\le h<qP/2$. Thus the fraction of lengths of cost $D$ is
\[
 1-\frac{d-2}{q}-\frac1{q2^{d-1}} .
\]
It tends to $3/5$ along $q=T_d$. In a complete block $(j-1)P<h\le jP$, $j\ge1$, the elevated count is $A_{d,j}=\sum_{s=j+1}^d\binom ds$, so $A_{d,j}-A_{d,j+1}=\binom d{j+1}$. For $j=\lfloor d/2+z\sqrt d/2\rfloor$ and fixed real $z$, the binomial central limit theorem gives $A_{d,j}/P\to1-\Phi(z)$, where $\Phi$ is the standard normal distribution function. This describes densities across blocks on the distance scale $P\sqrt d$.

For an integer $R$ with $0\le R<P$, count the residues of weight $s$ below $R$ by
\[
 C_s(R)=\sum_{i:\,R_i=1}\binom i{s-u_i},\qquad
 u_i=\sum_{k>i} R_k ,
\]
where $R_i$ denotes bit $i$. The index $i$ marks the first difference from $R$ when read from the most significant end. Set out-of-range binomial coefficients to zero and $C_s(P)=\binom ds$. With $U_j(R)=\sum_{s>j}C_s(R)$ and $A_d(x)=\#\{h\in \mathcal A_d:h\le x\}$, for $x\ge0$,
\[
 A_d(x)=\sum_{j=1}^{d-1}
 \bigl[U_j(P)-U_j(\min(P,\max(0,jP-x)))\bigr].
\]
Indeed the lower limit on each residue is $jP-x$. Set $A_d(x)=0$ for $x<0$. If $[L,U]$ lies in a band satisfying the two-level formula, it contains $A_d(qP-L)-A_d(qP-U-1)$ elevated lengths. This counts intact blocks and clipped endpoints using integer operations on binomial coefficients.

\section{Distribution of the excess under joint growth of length and alphabet}
\label{si:band-density}
\subsection{Limiting distribution}
Let $d\to\infty$, let $q=q(d)$ have $q/d\to c>0$, and draw $N$ uniformly among the integer lengths in $I_{q,d}$. Write $E=F_q(N)-(q-1+d)$ and $[x]_0^1=\min(1,\max(0,x))$.
On the chain of powers of two, the low-order digits of a typical length use about $d/2$ of the $q$ summands. The other summands can use the largest power available and determine how far into the band the chain can reach. To prove a limiting law for the optimum we must allow a different chain for every length. At fixed extra budget $t$, all chains that reach the band have only a bounded number of runs of doublings. Counting the digit patterns in these runs shows that even this freedom saves a positive fraction of the $d/2$ summands only on a vanishing fraction of lengths.

\begin{theorem}\label{si:cost-cdf}
For every fixed integer $t\ge0$,
\[
 \lim_{d\to\infty}\Pr(E\le t)=
 \left[2^{t+1}\left(1-\frac1{2c}\right)-1\right]_0^1 .
\]
\end{theorem}
\begin{proof}
Put $r=d+t$ and $P_t=2^tP$. A chain of length at most $r$ realizing a band length must end above $P/2$. Pad a shorter chain with terminal doublings, retaining the chosen summands. Whenever step $i$ does not double $a_{i-1}$, $a_i\le a_{i-1}+a_{i-2}\le3a_{i-2}$. The normalized growth over these two steps is at most $3/4$. Among $s$ such steps, at least $\lceil s/2\rceil$ end disjoint pairs of steps, by taking alternate indices in ascending order. Since $a_r/2^r>2^{-t-1}$ and the normalized value is nonincreasing, $s=O_t(1)$. There are at most polynomially many relevant chains in $d$ for fixed $t$, by choosing the indices of the departures and their two operands. Every chain is a concatenation of $O_t(1)$ runs of doublings.

Fix $0<\epsilon<1/2$ and call a summand small if it is less than $P/d^2$. The other values can occur only at the last $O_t(\log d)$ indices because $a_i\le2^i$. Their multiplicities can be specified in $2^{O_{c,t}((\log d)^2)}$ ways. Within a run of small values $M,2M,\ldots,2^{L-1}M$ record the sum of chosen values as $MX$. The coefficient $X$ uses at most $L+\lceil\log_2q\rceil$ bits, and its weight is bounded by the number of chosen summands in that run. For a fixed chain these coefficients, with leading zeroes, occupy at most $m=d+O_{c,t}(\log d)$ bits in prescribed fields. Choose a common upper length $m\ge d$ by padding. Selecting fewer than $(1/2-\epsilon)d$ small summands allows at most
\[
 \sum_{j\le(1/2-\epsilon)d}\binom mj\ \le\ 2^d\exp(-\kappa d)
\]
coefficient strings for all large $d$ and some $\kappa>0$, by a binomial tail bound. Multiplying by the numbers of chains and large-term multiplicities changes only the exponential constant. After division by the band size $qP/2$, the proportion of lengths admitting any such representation decays exponentially.

Outside this exceptional set, $E\le t$ requires
\[
 N\le P_t[\,q-(1/2-\epsilon)d\,]+qP/d^2 .
\]
For the other direction, the power-of-two chain ending at $P_t$ suffices when $\lfloor N/P_t\rfloor+w(N\bmod P_t)\le q$. Outside an exponentially small subset, the remainder has weight at most $(1/2+\epsilon)d$. Indeed complete residues modulo $P_t$ have the binomial weight distribution on $d+t$ bits and any residue occurs at most $\lceil q/2^{t+1}\rceil$ times in the band. Hence on this set $N\le P_t[\,q-(1/2+\epsilon)d\,]$ suffices. Divide both thresholds by $qP$, let $d\to\infty$ and then $\epsilon\downarrow0$. Both bounds approach $2^t(1-1/(2c))$. The rescaled lengths converge in distribution to the uniform law on $[1/2,1]$, whose continuous distribution function is $[2x-1]_0^1$. This gives the stated limit, including its endpoints.
\end{proof}

\subsection{Pointwise thresholds and proportions}
When $c\le1/2$, $E$ tends to infinity in probability. When $c>1/2$, the limiting excess occupies one or two adjacent levels, since the untruncated arguments $y_t$ of the distribution function satisfy $y_{t+1}=2y_t+1$. At $c=2/3$ the limiting mass is entirely at $E=2$. At $c=3/4$ the masses at $1,2$ are $1/3,2/3$. At $c=3/5$ the same masses occur at $2,3$. In particular the proportion of floor hits tends to $\max(0,1-1/c)$. The threshold for a positive limiting fraction is $c=1$, whereas the threshold for agreement at every position is $T_d$ from Theorem~\ref{si:sharp-T}.

For $c>1/2$ and fixed $t$, the proportion of lengths attained at budget $r=d+t$ but missed by the power-of-two chain to $P_t$ decays exponentially. A chain that departs from doubling has maximum at most $3P_t/4$ by its first departure. Replace $P_t$ by $3P_t/4$ in the main term of the necessary bound above and choose $7\epsilon<c-1/2$. For large $d$ the resulting upper cutoff lies strictly below the sufficient cutoff for the power-of-two chain except on the two exponentially small sets already bounded. This exponential rate measures the error in using the finite binary-remainder distribution. The rate of convergence of $q/d$ to $c$ can still affect convergence to the limiting distribution.

For $c>1$, this gives $\Pr(E=0)=1-(d-2)/q-1/(q2^{d-1})+O(e^{-\kappa d})$ for some $\kappa>0$. Indeed a formal elevation $jP-r\ge qP/2$ outside the band requires $w(r)>j>q/2$. Binomial tails and the at most $d$ indices per residue bound the fraction of these elevations exponentially. Also $E\ge2$ requires $w(N\bmod2P)>q/2$, which is exponentially rare for $c>1$. The remaining mass lies at $E=1$.

At $d=16$ the floor-hit counts for $q=12,16,24,32$ are respectively $26\,356$, $92\,717$, $328\,611$, $589\,833$ out of $q2^{15}$ lengths. The observed proportions are $6.70\%$, $17.68\%$, $41.79\%$, $56.25\%$; the corresponding limiting proportions along fixed ratios are $0,0,1/3,1/2$. The counts use all chains of $d$ additions whose maximum exceeds $P/2$, with the sumset recurrence in the proof of Proposition~\ref{si:prethreshold}. The files \texttt{density\_check.py} and \texttt{density\_check.csv} reproduce the finite comparison.
\section{Counting lengths on the lower envelope at fixed alphabet size}\label{si:polycounts}
For $d\ge1$ let $P=2^d$ and $I_{q,d}=(qP/2,qP]\cap\mathbb Z$. Write $G_q(d)=\{N\in I_{q,d}:F_q(N)=q-1+d\}$, $C_q(d)=|G_q(d)|$. The pure doubling ladder supplies the subset
\[
 A_q(d)=\{N\in I_{q,d}:\lfloor N/P\rfloor+w(N\bmod P)\le q\}.
\]
Here $w$ denotes binary weight, and a nonunit count may be split repeatedly into its operands to make $q$ counts.

\subsection{Classification of chains attaining more than half the maximal value}\label{si:fastchains}
In the classical terminology this is the case of at most one small step, since the number of small steps is $d-\lfloor\log_2 a_d\rfloor$ \cite{knuth}. We record the complete sequences of values because the $q$ summands may use interior terms.

Any length-$d$ candidate for $G_q(d)$ must have $a_d>P/2$, with $a_d$ used in the sum since $a_{d-1}\le P/2$. Every prefix satisfies $a_i>2^{i-1}$, or even doubling at every subsequent step would fall short. In particular, an extension uses the current maximum, since two older operands sum to at most $2^i$ at the next extension from $a_i$.

Until the first departure from doubling, the terms are powers up to $B=2^u$. The next term is $B+v$, where $v=2^{u-k}$, $1\le k\le u$. If a second departure occurs immediately, the only smaller operand exceeding the necessary threshold is $B$, giving $2B+v$. An immediate third departure would give at most $3B+2v\le4B$. A third departure after further doublings would give at most the correspondingly scaled $\tfrac32(2B+v)<4B$. Both violate the half-maximum bound.

If the second departure occurs after $l\ge1$ doublings of $B+v$, the maximum is $Y=2^l(B+v)$ and the largest smaller term is $Y/2$. The inequality $3Y/2>2^{l+1}B$ forces $v=B/2$. The required smaller operand exceeds $2^{l-1}B$, and only $Y/2$ does so. Other terms are at most $B$ when $l=1$, or $Y/4$ when $l\ge2$. Following $3Y/2$, an immediate third departure gives at most $5Y/2<2^{l+2}B$. After further doublings, the scaled upper bound is $\tfrac32(3Y/2)<2^{l+2}B$.

Thus the possible types are the pure ladder, one departure, two immediate departures, and two separated departures. Their respective counts at $d\ge2$ are $1,\binom d2,\binom{d-1}2,\binom{d-2}2$. For immediate departures choose $u$ and the bit of $v$, with room for the second step as needed. For separated departures choose $u,l\ge1$ with $u+l+2\le d$. Completing by doublings gives a qualifying chain for every choice. Distinct choices give distinct sequences of values. Hence the total is $1+\binom d2+(d-2)^2$. For $d=1$ only the pure ladder occurs.

For later use, index the first departure by $t=u+1$ and the second, if present, by $s$. Before $t$ the terms are $2^i$. From $t$ they are $2^{i-1}+2^{i-1-k}$. From $s=t+1$ the formula becomes $2^{i-1}+2^{i-2-k}$. In the separated case $k=1$, $s\ge t+2$, and the formula from $s$ is $2^{i-1}+2^{i-4}$. Each term thus has at most two bits. The maximal term in a nonpure chain is at most $3P/4$. The classification also gives a direct test for $F_q=D_q$ at fixed $q$. After inserting the mandatory $a_d$, one checks at most $\binom{d+q-1}{q-1}$ multisets per chain, altogether $O_q(d^{q+1})$ operations on $O(\log N)$-bit integers.

\subsection{Eventual polynomial and its leading coefficients}
\begin{theorem}\label{si:polynomial}
For each fixed $q$, $C_q(d)$ is a polynomial in $d$ with rational coefficients for all sufficiently large $d$. For $q\ge4$ its degree is $m=\lfloor q/2\rfloor$ and its leading coefficient is $1/m!$ at even $q$, $2/m!$ at odd $q$. The coefficients of degrees greater than $\max(1,\lfloor q/3\rfloor)$ coincide with those of $|A_q(d)|$.
\end{theorem}
\begin{proof}
First encode a length by the ordered positions of its set bits. For fixed $q$ and $2^k<4q$, there are finitely many $k$. Choose one, the chain type, and the part of the chain containing each of the $q$ selected indices (allowing repetition). By Section~\ref{si:fastchains}, all restrictions on these indices, switches and bit positions have the form $x-y\le c$ for integer constants $c$, with 0 as an allowed coordinate. At most $2q$ initial bits contribute.

For $2^k\ge4q$, all lengths obtained have the form
\[
 qP/2+v2^j,\qquad 1\le v\le q,\qquad
 0\le j\le d-1-\lceil\log_2(4q)\rceil .
\]
Indeed, if $t<d$, then $a_d\le P(1+2^{-k})/2$ and $a_{d-1}\le P(1+2^{-k})/4$ by monotonicity of $a_i/2^i$ after $t$. A sum using a smaller value is at most $(q-1/2)P(1+2^{-k})/2\le qP/2$. Thus all selected terms are $a_d$, and the formulas above give $v=q$ and $j=d-1-k$ or $d-2-k$. If $t=d$, use only $P/2+2^j$ and $P/2$, since a smaller term is at most $P/4$ and gains on all other terms total at most $(q-1)P2^{-k}/2<P/4$. Conversely, the final addition $P/2+2^j$ realizes every stated choice of $v,j$. The bit positions before carries have the form $d+c$ or $j+c$ with constants depending only on $q,v$.

For every family enumerate all possible ways of combining pairs of equal-position bits at position $x$ into a bit at $x+1$. Only finitely many carry schemes are needed, each merge reducing the number of bits. Insist on strictly increasing final positions. Their uniqueness expresses the true binary sum. The band constraints are comparisons with the ordered lists of bits in $qP/2,qP$, whose positions are $d+c$ for fixed $q$. Lexicographic comparisons from the top bit are finite disjunctions of difference inequalities. All constraints are therefore finite unions of systems of this same type.

Eliminate hidden integer coordinates one at a time. Existence of $y$ with lower bounds $x_i+a_i$ and upper bounds $x_j+b_j$ is equivalent to $x_i-x_j\le b_j-a_i$ for every pair. One-sided bounds are automatically feasible. Projection leaves difference inequalities on $d,0$ and the output bit positions. The positions above $d$ are among $d+1,\ldots,d+\lfloor\log_2q\rfloor$, so fix their subset and whether $0,d$ occur. The remaining positions $0<t_1<\cdots<t_r<d$ partition $[0,d]$ into integer gaps. Take $H$ greater than every absolute constant in the projected systems. Specify each gap up to $H$, or mark it $\ge H+1$. Every inequality has constant truth on each such type since any sum of gaps containing a large one exceeds $H$. These types are disjoint. If $e>0$ gaps are large and the sum of small gaps plus $e(H+1)$ is $S$, the type contributes $\binom{d-S+e-1}{e-1}$ lengths for $d\ge S$. A type with $e=0$ occurs at only one $d$. Summation over the finitely many admissible types proves eventual polynomiality without overcounting lengths.

Put $a_q=|A_q(d)|$. Grouping residues by their binary weight at each quotient gives
\[
 a_{2m}=\sum_{i=0}^{m}(m-i+1)\binom di-1,\qquad
 a_{2m+1}=a_{2m}+\sum_{i=0}^{m}\binom{d-1}{i}\quad(m\ge1).
\]
For the even band the weights admitted in successive blocks run from $m$ down to 0. The first block loses its left endpoint and the last contributes the right endpoint. For odd $q$, the portion of the first block above its midpoint has its top residue bit fixed to one. Its strict left endpoint and the added block endpoint together give the displayed correction. These sums give leading terms $\binom dm$ and $2\binom dm$.

Large $k$ contribute $O_q(d)$ different lengths by the explicit family above. With the remaining bounded $k$, all available values are $c2^j$ for finitely many coefficients $c$, from the classification. Among $O_q(d)$ available values only $O_q(1)$ exceed $P/(8q)$. A nonpure representation exceeding $qP/2$ must contain at least $\lceil2q/3\rceil$ terms of these larger values, since otherwise its sum is at most $(\lceil2q/3\rceil-1)3P/4+P/8<qP/2$. There are at most $\lfloor q/3\rfloor$ remaining choices among the smaller values. Thus $0\le C_q(d)-a_q=O_q(d+d^{\lfloor q/3\rfloor})$. For $q\ge4$ this is $O_q(d^{m-1})$. The leading coefficients and the agreement of higher-degree coefficients follow.
\end{proof}

In particular $C_{2m+1}(d)/C_{2m}(d)\to2$ for $m\ge2$. For every fixed $q$ the fraction of the band attaining the lower envelope tends to zero, since the band contains $q2^{d-1}$ lengths. For fixed $d$ and increasing $q$, the number of misses eventually stays constant by Section~S7.

\subsection{Positions and polynomials for one to eight symbols}\label{si:certcounts}
For $d\ge1$, $C_1(d)=d$ and $C_2(d)=d+1$. Indeed, the admissible one-target endpoints are $P$ and $P/2+2^j$ for $0\le j<d-1$ by Section~\ref{si:fastchains}, all realized by a final addition. Apply $F_2(N)=\ell(N)$ in the next scalar band for $q=2$.

Write $\mathcal P_e$ for the positive numbers $x<2^e$ whose four set bits form two disjoint adjacent pairs, allowing a block of four consecutive ones. Let $L_e$ consist of positive $x<2^e$ whose leading two bits are 11 and whose remaining bits contain one 1 or one adjacent pair. Both definitions use ordinary binary expansions without leading zeroes. Let $J_b=\{3\cdot2^j:0\le j\le b\}$, empty for $b<0$. If a pattern cannot fit in $e$ bits its set is empty. The additional positions $G_q(d)\setminus A_q(d)$ are exactly
\[
\begin{array}{c|l}
q& G_q(d)\setminus A_q(d)\\ \hline
3&3P/2+J_{d-3}\\
4&9P/4+J_{d-4}\\
5&21P/8+J_{d-5}\\
6&3P+\mathcal P_d\\
7&15P/4+L_{d-2}\\
8&(33P/8+\mathcal P_{d-3})\ \cup\ (9P/2+\mathcal P_{d-1}).
\end{array}
\]
Addition of a constant denotes translation of a set. In the last line the two supports lie respectively in $(33P/8,17P/4)$ and $(9P/2,5P)$, hence are disjoint. Counting the translated sets and adding $|A_q(d)|$ gives
\[
\begin{array}{c|c|r}
q&C_q(d)&d\text{ from}\\ \hline
3&3d-1&2\\
4&(d^2+5d-2)/2&3\\
5&d^2+2d-1&4\\
6&(d^3+6d^2-d+36)/6&2\\
7&(d^3+3d^2-13d+57)/3&4\\
8&(d^4+2d^3+47d^2-146d+600)/24&5
\end{array}
\]
At earlier depths the set formulas still apply. In particular $C_3(1)=3$.

\paragraph{Constructions and counting.}
For $q=3$, take three copies of $P/2+2^j$, built by changing only the last addition. For $q=4,5,6,8$, use the ladder $1,2,3,6,\ldots,3P/4$ whenever the corresponding translated set is nonempty. For $q=4$ its three largest copies give $9P/4$. For $q=5$ add one $3P/8$ to these three. For $q=6$ four copies supply $3P$ and two terms $3\cdot2^j$ supply a pair each. For $q=8$ five copies and one $3P/8$, or six copies, supply the respective bases, and again two terms supply the pairs. For $q=7$ take five copies of $3P/4$. A residue made of two pairs can again be obtained from the same ladder. For $x=3\cdot2^j+2^i$, $i<j$, use powers through $2^{i+1}$, then $3\cdot2^i$ followed by doublings to $3P/4$. For each displayed position $\lfloor N/P\rfloor+w(N\bmod P)>q$ by inspection of its prefix and suffix.

There are $\binom{e-2}{2}$ placements of two disjoint pairs in $e$ bits for $e\ge2$, with the binomial interpreted as zero when its upper index is less than two. At $h\ge3$ bits $L_e$ has $2h-5$ allowed patterns, from the one set bit or adjacent pair below the leading pair. Thus $|L_e|=\max(e-2,0)^2$. These give the triangular numbers for six symbols and squares for seven. At $d=10$, the additional positions for six symbols number 28, whereas for eight symbols two copies of the same pattern contribute $10+21=31$ positions.

\paragraph{Finite reduction certifying completeness.}
We supply the reduction and the finite check because explicit constructions alone do not exclude other optimal representations. For $q=3,\ldots,8$, the large-gap family of the preceding proof has $N=qP/2+v2^j$, $v\le q$, with added part at most $P/8$. If $w(v)\le\lfloor q/2\rfloor$, this position belongs to $A_q(d)$, using $\lceil q/2\rceil$ powers for the base and at most $\lfloor q/2\rfloor$ for the offset. This covers every allowed $v$ when $4\le q\le8$. For $q=3$ only $v=3$ is left, which belongs to its displayed exceptional set because $j\le d-1-\lceil\log_2(12)\rceil\le d-3$.

For smaller gaps put $K=\lceil\log_2(4q)\rceil-1$, $R=\max(4,K+2)$, $m=q+3$ and $g=\lceil\log_2(2q+1)\rceil$. Choose any witness outside the pure ladder with $k\le K$. Mark each selected chain index, the indices $0,t$, and $s$ if present. Index $d$ was necessarily selected. For each marked index $i$, protect the whole interval $[\max(0,i-R),i]$ of bit positions. These at most $m$ intervals contain all nonzero input bits by the classification. If
\[
 d>M_q:=m(R+1)+(m-1)g ,
\]
some interior gap between the protected intervals contains at least $g+1$ positions. Delete its highest position, reducing all higher indices and $d$ by one. A protected interval is never cut. The switch positions still satisfy $t\ge k+1$ and maintain the required immediate or separated relation. Thus the very same chain type and selected indices after reindexing give a valid witness at dyadic scale $d-1$.

If $L$ is the lowest bit position in the gap, all lower input bits together contribute at most $2q2^{L-1}<2^{L+g-1}$. The removed position and its immediate lower neighbour are therefore both zero in the normalized sum. Deletion commutes with addition here. The integer quotient at the $P$ boundary, its highest $R$ residue bits and the residue weight are preserved relative to the new boundary. This preserves band membership (also at a half-block endpoint) and the pure-ladder test. The deleted zero has a zero neighbour, so deletion neither makes two ones adjacent nor breaks an adjacent pair. The listed exception patterns, including their ordering and their bases in the highest three residue positions, are preserved in both directions. A counterexample at a larger dyadic scale would therefore yield a smaller one.

For $q=3,4,5,6,7,8$ the respective sufficient cutoffs $M_q$ are $51,66,84,95,106,127$. The public program \texttt{check\_layers.py} enumerates all the classified chains and all nonincreasing selections of $q$ terms in the band, inserting the compulsory last term first. It truncates a branch only when using the largest permitted value in every remaining slot still gives a sum at most $qP/2$. It checks the binary pattern of every additional position and the cardinality of the resulting set of distinct integers. The checks cover $d=1,\ldots,51$ for three symbols, $1,\ldots,106$ for four through seven, and $1,\ldots,127$ for eight. Together with the reduction and constructions these finite computations prove the formulas for every dyadic scale.

\subsection{Diagonals of fixed mean symbol count}
Let $d\ge3$, $P=2^d$, and $N=q(P-1)$. Here $N>3qP/4$, so a nonpure chain of length $d$ cannot attain $D=q-1+d$. Write $q=aP+b$, $0\le b<P$. For $b=0$ the length is a multiple of $P$ and the pure ladder works. For $b>0$, $N=(q-a-1)P+(P-b)$ with $w(P-b)=d-w(b-1)$. Consequently
\[
 F_q(q(P-1))=D\quad\Longleftrightarrow\quad b=0
 \quad\text{or}\quad w(b-1)\ge d-a-1\ \ (b>0).
\]
The last failure has $q=(d-2)P+1$. The total number of failures over the entire diagonal is $\sum_{j=0}^{d-2}(d-j-1)\binom dj=(d-2)2^{d-1}+1$, counting $b-1$ by weight.

For $q\ge U=P/2$, all failures cost $D+1$. Append $P+1$ to the pure ladder, write $q=tU-y$, $t=\lceil q/U\rceil$, and replace $t$ out of $q$ copies of $P$ by $U$ and $y$ others by $P+1$. This gives $qP-tU+y=q(P-1)$. For $t=1$ we have $q=U,y=0$; for $t\ge2$, $q\ge(t-1)U+1\ge t+U-1\ge t+y$. At $P=8$ the three remaining cases $q=1,2,3$ follow from the small table, so that
\[
 F_q(7q)=q+2+\mathbf1_{\{1,2,3,5,9\}}(q)\qquad(q\ge1).
\]
For every fixed rational mean $x\ge1$, the growth bound is attained for all sufficiently large $q$ with $qx$ integral. For $P=2^{\lceil\log_2x\rceil}>x$ the pure ladder uses at most $\lfloor qx/P\rfloor+\log_2 P\le q$ terms eventually. At $x=P$ use $q$ copies of $P$.
\section{Grids, constructive witnesses and finite verification}\label{si:grid9}
The full rectangle contains every admissible pair $1\le q\le32$, $q\le N\le16\,384$. In the separate table for $17\le q\le22$ the upper length is $32\,768$. Of the 196\,497 entries in that table, 98\,193 also occur in the rectangle, giving 622\,096 distinct pairs overall. The dyadic scale is $d=\lceil\log_2(N/q)\rceil$, with $d=0$ for $N=q$. For each pair we subtract $D_q(N)=q-1+d$. The first three columns are determined by $F_1(N)=F_2(N)=\ell(N)$ and $F_3(N)=\ell(N)+\mathbf1_{\{N\text{ is a power of two}\}}$, on their respective domains (Section~\ref{si:curves}). The scalar data are from OEIS A003313 \cite{oeis3313}.

\paragraph{Comparisons on identical length windows.}
For selected alphabets the table gives the number of lower-bound hits, the number of excesses of at least two, and the first length with such an excess in $[q,16\,384]$. The last two columns compare curves on $[32,16\,384]$: $R$ counts lengths in the longest constant interval, and $Z$ counts adjacent pairs with equal cost. A dash denotes an empty event set on the specified window.

\begin{center}\begin{tabular}{rrrrrr}\toprule
$q$ & Hits & $E\ge2$ & First $N$ & $R$ & $Z$\\\midrule
1 & 106 & 15576 & 29 & 31 & 9610\\
3 & 248 & 14209 & 47 & 31 & 9619\\
4 & 512 & 11793 & 127 & 46 & 10179\\
5 & 788 & 8468 & 155 & 63 & 11147\\
6 & 1631 & 5801 & 191 & 46 & 11346\\
7 & 2164 & 3916 & 431 & 90 & 11840\\
8 & 2870 & 2966 & 951 & 63 & 12012\\
10 & 5320 & 474 & 1247 & 127 & 12963\\
12 & 7868 & 167 & 3067 & 190 & 13347\\
16 & 9213 & 4 & 15359 & 958 & 14336\\
17 & 10208 & 0 & --- & 1022 & 14347\\
18 & 11174 & 0 & --- & 1534 & 14417\\
24 & 13276 & 0 & --- & 4094 & 15337\\
25 & 13276 & 0 & --- & 3584 & 15339\\
32 & 13269 & 0 & --- & 4606 & 15339\\
\bottomrule\end{tabular}\end{center}

The maximum excess anywhere in the rectangle is four. At $q=16$ all excesses of two occur at $15\,359$, $16\,127$, $16\,319$ and $16\,367$. In the six extended columns the complete list of excesses of two is $(q,N)=(17,30\,719),(17,32\,639),(18,18\,431)$. Their common cost is 29. Every other entry in these columns is at the growth bound or one above. For $q=25,\ldots,32$ the common count of 3084 excesses is $\sum_{d=2}^9((d-2)2^{d-1}+1)$. The extra point at $q=24$ is $N=16\,383$ in the next band.

\paragraph{Zooming in on the first 1024 lengths.}
On the common interval $10\le N\le1024$ there are 1014 adjacent pairs. For $q=1$ and $q=10$ respectively, 537 and 815 pairs have equal costs. Locally the direction may reverse: on $257\le N\le512$ the number falls from 174 for five symbols to 165 for six. On $513\le N\le1024$ both curves have 346 flat transitions, but their longest constant intervals contain 30 and 22 lengths, respectively. The pointwise data for nine and ten symbols appear two-level throughout $N\le1024$. The first counterexamples are $F_9(1147)=17$ and $F_{10}(1247)=18$, both two above the growth bound. For eight symbols the first window already contains five such cases, at $951,955,959,1007,1019$. For $1\le q\le10$ and $q\le N\le512$, doubling the length adds one to the cost except at $N=191$ for $q=1,2,3$, where the cost stays the same.

\begin{figure}[htbp]\centering
\includegraphics[width=.93\linewidth]{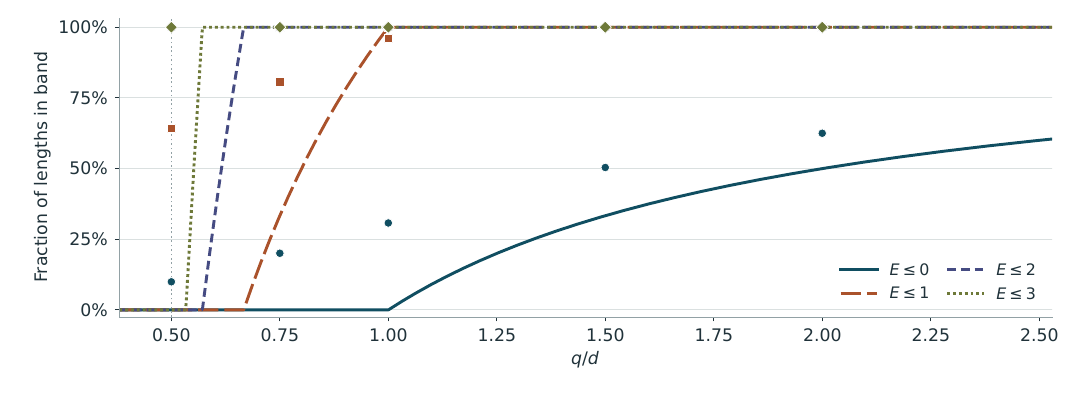}
\caption{Limiting fractions of lengths with excess at most $t$ for $t=0,1,2,3$ (lines) and the fractions at $d=8$ and $q=4,6,8,12,16$ (markers). The limiting curves follow Theorem~\ref{si:cost-cdf}.}\label{si:phasefig}
\end{figure}

\paragraph{Cost distribution at a finite dyadic scale.}
Figure~\ref{si:phasefig} compares the limit with proportions sampled over complete bands at $d=8$. The symbols use all $q2^{d-1}$ lengths of each displayed band. Thus the differences from the curves measure finite-scale effects. At $d=16$, for example, $92\,717$ of $524\,288$ lengths attain the lower bound for $q=16$, a proportion of about $17.68\%$; the limit for $q/d\to1$ is zero.

\paragraph{Reproducing the numerical results.}
One row in \path{grid/witness1024/witnesses.csv} can be checked directly. At $N=63$ and $q=6$ it gives the chain $1,2,3,6,12$ and counts $3,12,12,12,12,12$. They sum to $63$. The four additions therefore give a string in $4+(6-1)=9$ assembly steps by transposition (S1.1). Three additions reach at most $8$, and six counts at most $8$ sum to at most $48$. This proves the minimum in that row. For larger rows a witness still proves the upper bound; a matching lower bound or exclusion of every smaller budget establishes optimality.

The tables in \path{ASI_Verification_Lite.zip} are \path{grid/minima_16384.csv} and \path{grid/extra32768/minima_q17_22_N32768.csv}. Columns are alphabet sizes and rows are lengths; an empty field denotes $N<q$. The file \path{grid/profile.csv} gives every alphabet's statistics. The witness table in \path{grid/witness1024/} contains all 10\,195 admissible pairs for $q\le10$, $N\le1024$. Each certificate supplies the chain and the counts from which the reverse construction recovers an optimal string.

From the unpacked directory run \texttt{python reproduce.py} for hashes, scalar identities, locations of all floor hits and constructive certificates. The option \texttt{--certificates} regenerates the finite checks for the threshold, runs, limiting-law examples and fixed-alphabet formulas. The 45 threshold bands cover 498\,280 lengths counted with their band labels; the tests include both sides of each threshold for $4\le d\le12$. The tables through $d=128$ for $q=1,\ldots,8$ give counts of lengths evaluated by formula. The finite exhaustive tests supporting the formulas have the separate cutoffs in Section~S9.

With \texttt{--full-grid} the same script builds the two C++17 enumerators. One enumerates possible sums across chains; the other tests one target pair at a time and returns its counts and chain. They agree for all 474\,643 entries of the main rectangle at $q\ge4$. The extended six columns also have both checks. The earlier small data sets and their checks are preserved under \path{lite_v2/}. The accompanying readme files give plotting instructions.

Run \texttt{python orbit\_checks.py} to regenerate the two string atlases and merge the scalar certificates. The option \texttt{--compiled} also repeats the full prefix enumeration for $191$ using a C++17 compiler. The directories \path{extensions/flow/} and \path{extensions/descent/} contain the inputs and the individual checks used in S11 and Appendix~\ref{word:scalars}.

\section{Dyadic descent and stabilization at fixed alphabet size}\label{new:word}

For $1\le q\le N$, let $F_q(N)$ be the minimum assembly index over strings of length $N$ using $q$ distinct symbols. The multiplicities may vary. By transposition, $F_q(N)-(q-1)$ is the minimum number of additions in an increasing chain from $1$ containing $q$ terms, selected with repetition, of sum $N$. Write
\[
 d=\lceil\log_2(N/q)\rceil,\qquad D_q(N)=q-1+d,\qquad E_q(N)=F_q(N)-D_q(N).
\]
A chain of $j$ additions has maximum at most $2^j$, so $E_q(N)\ge0$. Concatenating an optimal string with itself gives $F_q(2N)\le F_q(N)+1$, while $D_q(2N)=D_q(N)+1$. Thus $E_q(2^tN)$ is a nonincreasing sequence of nonnegative integers. Write $K_q^{\mathrm{str}}(N)$ for the first shift attaining its eventual value, equivalently the first minimum of $F_q(2^tN)-t$. The superscript distinguishes the alphabet parameter from a scalar small-step cutoff.

\subsection{Descending from an even length}
Consider four counts of sum $18$ selected from the chain $1,2,3,6$, namely $6,6,3,3$. The even counts give two threes on halving; the two odd counts together give a third three. The sum is now $9$, but it uses only three counts. Splitting one three as $2+1$ restores the fourth count. All four values $3,3,2,1$ belong to the single shorter chain $1,2,3$. For a general optimal chain at the growth bound we need these two properties: pairs of odd counts can be halved together, and the resulting counts can all be taken from the same shorter chain.

\begin{theorem}\label{new:descent}
For every $1\le q\le N$ and every integer $t\ge0$,
\[
 E_q(2^tN)=0\quad\Longleftrightarrow\quad E_q(N)=0.
\]
If $E_q(N)\le1$, then $K_q^{\mathrm{str}}(N)=0$. If $E_q(N)>1$ and the orbit first reaches excess one at $t_0$, then $K_q^{\mathrm{str}}(N)=t_0$.
\end{theorem}
\begin{proof}
Monotonicity gives the forward construction from $N$ to $2N$. For the converse, $N=q$ already attains the bound by choosing $q$ ones. Assume $N>q$ and $E_q(2N)=0$. There is a chain $C$ of $d+1$ additions providing $q$ terms of sum $2N$. Since $2N>q2^d$, its maximum exceeds $2^d$. We construct a single chain $P$ of $d$ additions with two properties: it contains the half of every even term of $C$, and the mean of any two odd terms of $C$ (possibly equal) is a sum of one or two terms of $P$.

Section~\ref{si:fastchains} gives four possible shapes for $C$. It is a pure doubling ladder or its first departure from doubling takes the form $X=B+v$, with $B=2^u$ and $v$ a smaller power of two. There can be at most one further departure: either $X+B$ immediately, or $3Y/2$ following $l\ge1$ doublings to $Y=2^lX$, in which case $v=B/2$. All remaining steps are doublings of the current maximum.

\emph{Pure ladder or even $v$.} Every term after the initial $1$ is even. In the separated case the second departure is $3\cdot2^{l-1}X$, still even for $l=1$ because $X$ is even. Remove the initial $1$ and halve every remaining term. After $2=1+1$ no larger even term can use $1$ as an operand, since its other operand would have to be an odd term and only $1$ is odd. The shortened sequence is a chain and the sole odd-pair mean is $1$.

\emph{One departure or two adjacent departures, $v=1$.} Delete the last term. Every even term was obtained by doubling, so its half remains. The odd terms are among $1,X=B+1,Y=2B+1$. For distinct terms the possible means are
\[
 (1+X)/2=1+B/2,\qquad (1+Y)/2=X,\qquad (X+Y)/2=X+B/2.
\]
When $Y$ occurs, $X$ remains in $P$. For two identical odd terms the mean is that term; if deleted, it is the sum of its two original operands in $P$.

\emph{Two separated departures, $v=1$.} Now $B=2$, $X=3$ and $Y=3\cdot2^l$. If $l\ge2$, omit the doubling to $Y$, replace $3Y/2$ by $3Y/4=Y/2+Y/4$, and halve the subsequent suffix. The required halves are present, and the odd terms $1,3$ give means $1,2,3$. If $l=1$, the chain starts $1,2,3,6,9$ and then doubles. Delete its last term. Among $1,3,9$ the mean $5$ is $2+3$, the mean $9$ is $6+3$ if $9$ was deleted, and the other means $1,2,3,6$ are present. Every even term again has its half in $P$.

The selected terms of sum $2N$ contain an even number of odd terms. Pair them arbitrarily and use the preceding representations of the means; halve each even term separately. This expresses $N$ using at most $q$ terms of the \emph{same} chain $P$. If fewer than $q$ terms remain, at least one exceeds $1$, since $N\ge q$. Split it into its two operands in $P$ and continue to $q$ terms. Transposition gives $F_q(N)\le q-1+d$. Iteration proves the equivalence. A positive excess can never reach zero, so once it reaches one its value is permanent.
\end{proof}

\subsection{A finite horizon from capped powers of two}
Let $n\ge q$, $m=\lfloor\log_2n\rfloor$, $v=\nu_2(n)$, and let $w(x)$ be binary weight, with $w(0)=0$. For a nonnegative integer budget $a$ and an integer $f\ge0$, put
\[
 c_f=m+a-(q-1)-f,\qquad
 P_c(n)=\begin{cases}
 \lfloor n/2^c\rfloor+w(n\bmod 2^c),&c\ge0,\\
 n2^{-c},&c<0 .
 \end{cases}
\]
Let $J_0=0$, $J_1=1$, $J_{j+2}=J_{j+1}+J_j$, and retain the indices
\[
 \mathcal I=\{f\ge0:n2^{f+q}\le q2^{m+a}J_{f+3},\;P_{c_f}(n)\le q2^f\}.
\]
\begin{theorem}\label{new:joint-horizon}
If $a'\le a$ is an integer and $t>0$ is the first shift with $F_q(2^tn)-t\le m+a'$, then
\[
 t\le T_q(n,a):=\max\Big(\{0\}\cup
 \{c_f-2\min(v,c_f)+2(q2^f-P_{c_f}(n)): f\in\mathcal I\}\Big).
\]
For fixed $q,a$, $T_q(n,a)\le m+O_{q,a}(1)$. If $F_q(n)>m$, then $K_q^{\mathrm{str}}(n)\le T_q(n,F_q(n)-m-1)$. If $F_q(n)=m$, then $K_q^{\mathrm{str}}(n)=0$.
\end{theorem}
\begin{proof}
Choose a witnessing optimal chain with $R=F_q(2^tn)-(q-1)$ additions. Mark the $f$ steps other than immediate doubling of the current maximum. Model immediate doublings as unary gates and marked steps as binary sums, retaining repeated operand edges. Write $c=c_f$. There are $R-f\le t+c$ unary gates. Unfold the $q$ selected outputs into trees, counting repeated outputs separately. Each root-to-leaf path supplies a summand $2^e$, where $e$ counts its unary gates. The number $L$ of such summands is at most $q2^f$, since a path visits each marked gate at most once. Their sum is $2^tn$ and $0\le e\le t+c$.

Combine pairs of equal powers below the cap $2^{t+c}$. At termination there is at most one term at each level below the cap, with multiplicity unrestricted at the cap. Quotient and remainder on division by $2^{t+c}$ give $P_c(n)$ terms and least exponent $t+\min(v,c)$. This also covers $c<0$, when all surviving terms are at the cap. Each original term is involved along its line of descent in at most $L-P_c(n)$ carries, the total number of merges. Thus every path in the original dependence graph to a selected output traverses at least $t+\min(v,c)-(L-P_c(n))$ unary gates.

Join the selected outputs to a common sink. If a unary gate lay on every path to the sink, replacing it by its input would halve every selected output: every contributing path loses precisely one doubling. The resulting additive program has at most $R-1$ gates. Merging equal values and sorting the positive values gives an addition sequence for the $q$ halved counts. Transposition would meet the same normalized budget at $t-1$, contrary to first attainment. Split each unary gate by an edge of capacity one and give all other edges capacity two. Every source--sink cut has capacity at least two, as a cut of capacity one would be a common unary gate. Integral max-flow therefore gives two paths sharing no unary gate, possibly identical if they contain none. Their total number of unary gates is at most $R-f\le t+c$. The lower bound on each path yields
\[
 t\le c-2\min(v,c)+2(L-P_c(n)).
\]

By the Fibonacci bound of Lemma~\ref{scnew:fib}, a chain with $R$ steps and $f$ departures from immediate doubling has maximum at most $2^{R-f-1}J_{f+3}$. At least one output is at least $2^tn/q$. Inserting $R\le m+t+a-(q-1)$ gives the first inequality in $\mathcal I$; the second follows from $P_c(n)\le L$. Since $n\ge2^m$ and $J_{f+3}/2^f\to0$, admissible $f$ are bounded solely in terms of $q,a$. In particular $c=m+O_{q,a}(1)$ and $\min(v,c)$ is bounded below uniformly, giving the asserted order of growth.

Finally $F_q(2^tn)\ge\ell(2^tn)\ge m+t$ by projecting a string assembly program to lengths. A strictly smaller eventual normalized cost therefore first attains an integer level $m+a'$ with $0\le a'\le F_q(n)-m-1$. If there is no strict drop, the initial shift already attains the minimum.
\end{proof}

\begin{center}\small
\begin{tabular}{@{}rrrrr@{}}
\toprule
$n$&$q$&$a$&$H_q(n,a)$ from S5&$T_q(n,a)$\\\midrule
127&8&5&$7\,516\,193\,042$&0\\
1111&4&3&$1\,048\,854$&185\\
11133&6&5&$1\,744\,831\,075$&591\\\bottomrule
\end{tabular}
\end{center}
The two bounds use the same budget in each row. For $n=127$, $F_8(127)=12$ and $D_8(127)=11$, hence $K_8^{\mathrm{str}}(127)=0$. For $n=1111$, $F_4(1111)=F_4(2222)=14$, while the lower envelopes are $12$ and $13$. The excess falls from two to one, giving $K_4^{\mathrm{str}}(1111)=1$ and $F_4(2^t1111)=13+t$ for $t\ge1$. The entry $591$ is an upper bound.

\subsection{Finite checks and thresholds}\label{new:joint-atlas}
An exhaustive check on all $4\,663$ increasing chains of lengths $1$ through $22$ ending above half the maximum possible at that length verified the two properties of $P$ in the descent proof. For the atlas we used the grid of Section~\ref{si:grid9} up to length $16\,384$. It gives $253\,696$ pairs $(n,q)$ with odd $n<16\,384$ and $2\le q\le\min(n,32)$. Initial excesses $0,1,2,3,4$ occur respectively $124\,852$, $91\,133$, $26\,293$, $10\,398$ and $1\,020$ times. At the shifts represented in this grid, precisely five pairs beginning above excess one reach one: all have $q=4$, $t=1$ and $n\in\{1111,2077,2215,4141,4423\}$. Higher shifts may certify further pairs.

A scalar lower bound $B_{\times}(n)\le\ell(2^t n)-t$ valid for all $t$ (Appendix~\ref{word:scalars}) applies to strings by projection to lengths. Theorem~\ref{new:descent} supplies another bound. If $F_q(2^tn)-t$ reaches
\[
 \max\{B_{\times}(n),\;D_q(n)+\mathbf{1}_{\{E_q(n)>0\}}\},
\]
its first such occurrence is the threshold. Moreover $F_2(x)=\ell(x)$ for $x\ge2$ and $F_3(x)=\ell(x)$ for nonpowers of two $x\ge3$ (S5), so the scalar thresholds certified in Appendix~\ref{word:scalars} carry over on odd-base orbits in those columns. The entries below are disjoint within each row, and the second row includes the first.
\begin{center}\small
\begin{tabular}{@{}lrrrrr@{}}
\toprule
Certificate & $K=0$ & $K=1$ & $K=2$ & $K=3$ & Undecided\\\midrule
Descent alone & $215\,985$ & 5 & 0 & 0 & $37\,706$\\
Combined & $227\,573$ & 142 & 4 & 4 & $25\,973$\\\bottomrule
\end{tabular}
\end{center}
Here $K=K_q^{\mathrm{str}}(n)$. The two rows certify $215\,990$ and $227\,723$ thresholds, respectively, using only the stated bounds and the finite data. The underlying costs are finite grid data; the bounds above justify the conclusions for all subsequent shifts.

\begin{figure}[!ht]\centering
\includegraphics[width=.94\linewidth]{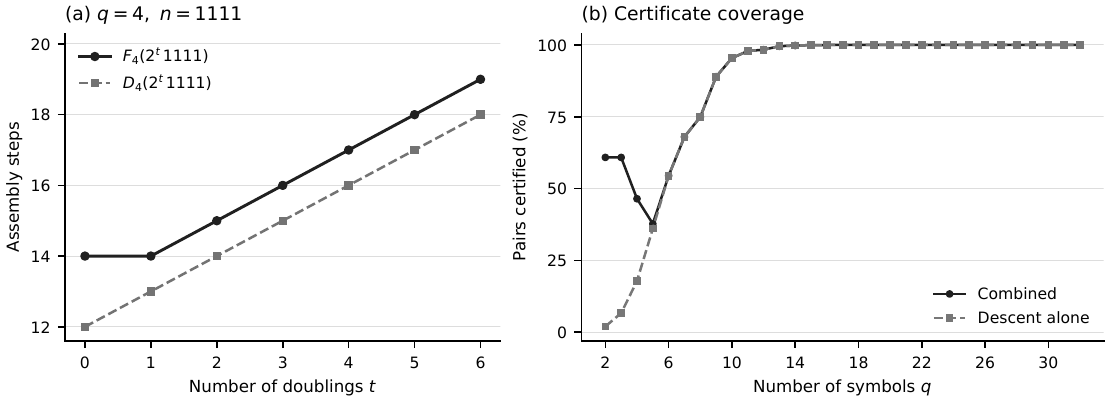}
\caption{At $q=4$ and $n=1111$ the first doubling reduces the excess from two to one. Every subsequent doubling costs one step (a). For each $q$ in (b), the denominator counts odd $n$ with $q\le n<16\,384$. The lines give the fractions of pairs with an threshold certificate, including those with a positive threshold.}\label{new:orbitfig}
\end{figure}

\section{Fixed target sets and prescribed symbol counts}\label{v13:fixed-targets}
The orbit problem in Section~\ref{new:word} permits a new composition at each shift. We now keep the count vector fixed up to a common power of two. This distinction lets separate prescribed outputs carry separate binary-carry budgets.
\subsection{Distinct prescribed outputs and a shared carry budget}\label{v13:joint-section}

Retain the joint cost $L(T)$ of Section~\ref{sa:word}. Let $T\subset\mathbb Z_{>0}$ be finite and nonempty, with $h=|T|$. Here $h$ counts distinct numerical targets, which can be fewer than the $q$ symbols of a composition. Write
\[
 n_{\max}=\max T,\qquad m=\lfloor\log_2n_{\max}\rfloor,\qquad
 b_T(t)=L(2^tT)-t .
\]
The function $b_T$ is integer-valued, nonincreasing, and bounded below by $m$. Indeed, one initial doubling followed by a scaled copy of a sequence for $T$ constructs $2T$, and any sequence reaching $2^tn_{\max}$ has length at least $m+t$. Define
\[
 L_{\rm st}(T)=\min_{t\ge0}b_T(t),\qquad
 K_T=\min\{t\ge0:b_T(t)=L_{\rm st}(T)\}.
\]
For a singleton these definitions reduce to $\ell_{\rm st}(n)$ and $K(n)$, whose effective bounds are proved in Sections A.1--A.3 of Appendix~\ref{word:scalars}. In the distinct-terminal bound and its horizon below, assume $h\ge2$.

For an integer $c$ define
\[
 P_c(n)=
 \begin{cases}
 \lfloor n/2^c\rfloor+w(n\bmod2^c),&c\ge0,\\
 n2^{-c},&c<0,
 \end{cases}
 \qquad Q_c(T)=\sum_{n\in T}P_c(n).
\]
Let $\alpha_p(c,T)$ be the sum of the $p$ smallest members of the multiset
$\{\min(\nu_2(n),c):n\in T\}$, for $1\le p\le h$.

\begin{theorem}[Distinct-terminal carry bound]\label{v13:distinct-carry}
Suppose $t>0$ is the first shift with $b_T(t)\le m+a'$ for integers $0\le a'\le a$. Choose a shortest sequence at that shift, specify its operands, and represent immediate doublings as unary gates and all other additions as binary gates. Let $r$ be its length and $f$ its number of binary gates, and put $c=m+a-f$.

Expand each prescribed output $2^tn$ separately into powers of two, with $L_n$ leaves, and set $L=\sum_{n\in T}L_n$. There are two source--output paths that end at distinct prescribed outputs and share no unary gate. More generally, if there are $p\ge2$ such paths with pairwise distinct prescribed endpoints, then
\begin{equation}\label{v13:dt}
 (p-1)t
 \le c-\alpha_p(c,T)+L-Q_c(T).
\end{equation}
In particular
\begin{equation}\label{v13:dh}
 t\le c-\alpha_2(c,T)+h2^f-Q_c(T).
\end{equation}
\end{theorem}
\begin{proof}
Every gate of a shortest sequence is an ancestor of at least one prescribed output. A unary gate on every source--output path could be bypassed, dividing every target by two and saving at least one operation. Removing unused values, merging equal ones and sorting by value would produce the previous shift within the same excess budget, contradicting first attainment.

Split each gate into an entrance and exit vertex. Give the internal arc capacity one at unary gates and capacity two at other gates; give the original dependency wires capacity two. Join each prescribed output to a new sink by an arc of capacity one. A cut of capacity one cannot be a single terminal arc: the other distinct prescribed outputs remain reachable. It cannot be a unary arc either, by the preceding paragraph. Hence integral max-flow/min-cut \cite{fordflow} gives two unit paths, disjoint on unary gates, using distinct terminal arcs. A path is allowed to pass through another prescribed output before ending at its own terminal.

There are $r-f\le t+c$ unary gates in the whole program. Every expanded leaf is therefore a power of two of exponent at most $t+c$, and $t+c\ge0$. For a fixed output $2^tn$, carry equal powers only below that cap. The resulting capped binary representation has $P_c(n)$ terms, with smallest exponent $t+\min(\nu_2(n),c)$. $C_n=L_n-P_c(n)$ carries were made. A leaf participates in at most $C_n$ of them, so any path ending at this output contains at least
\[
 t+\min(\nu_2(n),c)-C_n
\]
unary gates.

For $p$ selected paths ending at distinct outputs, each $C_n$ is charged at most once. Their total number of unary gates is thus at least
$pt+\alpha_p(c,T)-\sum_{n\in T}C_n$ and at most $t+c$, proving~\eqref{v13:dt}. Each output expansion has at most $2^f$ leaves, which gives~\eqref{v13:dh}.
\end{proof}

The distinction between endpoints is essential to the improved charging. For one prescribed output, two paths may belong to the same carry tree, and the scalar estimate in Appendix A.3 charges its carry budget twice. The theorem does not replace that scalar estimate when $h=1$. When the selected output values may vary with the shift, as in $F_q(2^tn)$, Section~\ref{new:word} supplies the separate argument.

\begin{corollary}[An effective horizon for every prescribed target set]\label{v13:joint-horizon}
For an integer $a\ge0$, let $\mathcal F(n_{\max},a)$ be the finite set of integers $f\ge0$ satisfying
\[
 n_{\max}2^{f+1}\le2^{m+a}J_{f+3},
\]
where $J_0=0$, $J_1=1$ and $J_{j+2}=J_{j+1}+J_j$. For each $f$ put $c_f=m+a-f$. Retain only $f$ with $Q_{c_f}(T)\le h2^f$, and define
\[
 H_T(a)=
 \max\left(
 \{0\}\cup
 \left\{
 c_f-\alpha_2(c_f,T)+h2^f-Q_{c_f}(T):
 f\text{ retained}
 \right\}\right).
\]
Then some shift satisfies $b_T(t)\le m+a$ if and only if the shift $H_T(a)$ does. In particular, if an integer $A\ge L(T)$ is certified by an explicit sequence, then $K_T=0$ when $A=m$, and otherwise
\[
 K_T\le H_T(A-m-1),
\]
where $K_T$ is the first shift attaining the eventual minimum of $b_T$.
\end{corollary}
\begin{proof}
Lemma~\ref{scnew:fib}, applied to the largest prescribed output $2^tn_{\max}$, gives the displayed necessary condition on $f$. Its finite nature follows from $J_{f+3}/2^f\to0$. The same $H_T(a)$ bounds every positive first attainment of every level $m+a'$ with $0\le a'\le a$, because all estimates use only the upper budget $a$. Prepending further doublings and scaling the entire sequence reaches the test shift while preserving all prescribed outputs. For the last assertion, any positive stabilization time attains a value strictly below $b_T(0)=L(T)\le A$, hence a level at most $A-1$.
\end{proof}

\paragraph{Numerical effect of distinct endpoints.}
At the same $c$ and leaf budget, using the uniform loss $L-Q_c(T)$ on each of two paths would give
\[
 t\le c-2\min_{n\in T}\min(\nu_2(n),c)+2\bigl(h2^f-Q_c(T)\bigr).
\]
Taking the maximum over the same admissible $f$ gives the following comparison. The witnesses in Example~\ref{v13:joint-example-si} certify $A=11$ for the first two rows; appending a doubling to a chain for $191$ gives $A=12$ for the last row. In every row $a=A-m-1=3$.
\begin{center}
\begin{tabular}{@{}l r r r@{}}\toprule
$T$ & $A$ & uniform loss on both paths & distinct endpoints\\\midrule
$\{7,191\}$ & 11 & 457 & 230\\
$\{7,23,191\}$ & 11 & 703 & 353\\
$\{191,382\}$ & 12 & 434 & 218\\\bottomrule
\end{tabular}
\end{center}
These are sufficient bounds from the specified estimates, not exact stabilization indices or a comparison with all scalar refinements. Example~\ref{v13:joint-example-si} settles the first two thresholds at one by a separate lower bound and witness. The arithmetic, leaf counts and explicit unary-disjoint paths are checked in \path{extensions/v13/verify_distinct_terminal.py} of the companion.

\subsection{Fixed composition and the cost of block order}\label{v13:composition-section}
Let $\mathbf n=(n_1,\ldots,n_q)$ have positive integer entries and put $T=\{n_1,\ldots,n_q\}$. The number $q$ counts distinct symbols, whereas $h=|T|$ counts distinct numerical multiplicities. Repeated counts occur once in $T$ but retain their multiplicities in sums over symbols. We use the transposition identity proved in Section S1.1 and the block cost in Theorem~\ref{sa:runs}. The order of an optimal string may change with the scale; neither a fixed string nor a fixed plan is prescribed.

\begin{proposition}[Effective stabilization of a fixed composition]\label{v13:fixed-counts-si}
For every positive count vector $\mathbf n$, one has
\[
 M(2^t\mathbf n)=q-1+t+L_{\rm st}(T)\qquad(t\ge K_T).
\]
The threshold $K_T$ is computably bounded by Corollary~\ref{v13:joint-horizon} when $h\ge2$, and by the scalar horizons in Appendix A.1--A.3 when $h=1$. It depends on the distinct numerical counts in $T$, not on how many symbols have each count.
\end{proposition}
\begin{proof}
For $t\ge K_T$, the definition and monotonicity of $b_T$ give $L(2^tT)=t+L_{\rm st}(T)$. Substitution into the transposition identity of Section S1.1 proves the formula. For $T=\{n\}$ the threshold is $K(n)$; all other cases have the effective bound of Corollary~\ref{v13:joint-horizon}.
\end{proof}

\begin{corollary}[Linear penalty for block order]\label{v13:block-order-si}
Define
\[
 \Delta_{\mathbf n}(t)=
 \operatorname{ASI}(\sigma_1^{2^tn_1}\cdots\sigma_q^{2^tn_q})-M(2^t\mathbf n).
\]
For every $t\ge\max\{K_T,K(n_1),\ldots,K(n_q)\}$,
\begin{equation}\label{v13:block-tail-si}
 \Delta_{\mathbf n}(t)=(q-1)t+\sum_{i=1}^q\ell_{\rm st}(n_i)-L_{\rm st}(T).
\end{equation}
In particular, $\Delta_{\mathbf n}(t+1)-\Delta_{\mathbf n}(t)=q-1$ on this tail. Its onset has a computable upper bound for every positive count vector.
\end{corollary}
\begin{proof}
Subtract the transposition identity of Section S1.1 from the block identity of Theorem~\ref{sa:runs}, both at scale $2^t$. At every shift this gives
\[
 \Delta_{\mathbf n}(t)=\sum_i\ell(2^tn_i)-L(2^tT).
\]
Past all stated thresholds, the summands are $t+\ell_{\rm st}(n_i)$ and the joint term is $t+L_{\rm st}(T)$. Substitution gives~\eqref{v13:block-tail-si}. The effective joint and scalar horizons bound all thresholds in the maximum. Their cost values can be determined by finite enumeration; no efficiency claim is required for this computability conclusion.
\end{proof}

For $q\ge2$ the penalty diverges at the stated slope for every fixed positive frequency vector. Both the block string and an order attaining $M(2^t\mathbf n)$ have the same empirical single-symbol entropy
$-\sum_i(n_i/N)\log_2(n_i/N)$, where $N=\sum_i n_i$, independent of $t$. This observation concerns single-symbol frequencies, not block entropy or the entropy rate of a stochastic process.

\begin{example}[Fixed and free compositions can stabilize at different shifts]\label{v13:joint-example-si}
The two eleven-step chains
\[
\begin{gathered}
 1,2,3,4,7,14,21,23,46,92,184,191,\\
 1,2,4,5,9,14,23,46,92,184,198,382
\end{gathered}
\]
contain, respectively, $\{7,191\}$ and $\{14,382\}$. The values $\ell(191)=\ell(382)=11$ \cite{knuth,cliftdouble} imply
$L(\{7,191\})=L(\{14,382\})=11$.
The classical low-step implications
$s(n)\le1\Rightarrow w(n)\le2$ and
$s(n)\le2\Rightarrow w(n)\le4$ \cite[Theorem~4.4]{altman}
give $\ell(2^t191)\ge10+t$, because $191$ has seven binary ones and $\lambda(191)=7$. For $t\ge1$, prepend $t-1$ doublings and scale every entry of the second chain by $2^{t-1}$. This produces both required targets in $10+t$ additions. Consequently
\[
 L_{\rm st}(\{7,191\})=10,\qquad K_{\{7,191\}}=1,
 \qquad M(7,191)=12,
\]
and $M(2^t7,2^t191)=11+t$ for $t\ge1$.
The chain $1,2,3,6,7$ and the same low-step facts give $\ell(2^t7)=4+t$. Thus $\ell_{\rm st}(7)=4$, $\ell_{\rm st}(191)=10$, and
\[
 \Delta_{(7,191)}(t)=t+4\qquad(t\ge1).
\]
The displayed chains also supply $T=\{7,23,191\}$ and $2T=\{14,46,382\}$. The same lower bound and scaling prove $K_T=1$ and $L_{\rm st}(T)=10$ for that three-element set.

To compare with free composition, apply the identity $F_2(N)=\ell(N)$ from~\eqref{si:curves-two}. The nine-step chain
\[
 1,2,3,6,12,24,48,96,99,198
\]
and the four binary ones of $198$ give
\[
 F_2(2^t198)=\ell(2^t198)=9+t\qquad(t\ge0).
\]
Thus the free-composition sequence $F_2(2^t198)-t$ is constant from shift zero, whereas the prescribed-composition sequence stabilizes at shift one. In the notation of Section~\ref{new:word}, $K_2^{\rm str}(198)=0$.
\begin{center}
\begin{tabular}{@{}c l r r r r@{}}\toprule
$t$ & counts & $M$ & block ASI & $\Delta$ & $F_2$\\\midrule
0 & $(7,191)$ & 12 & 16 & 4 & 9\\
1 & $(14,382)$ & 12 & 17 & 5 & 10\\
2 & $(28,764)$ & 13 & 19 & 6 & 11\\\bottomrule
\end{tabular}
\end{center}
The companion checks the displayed constructions and explicit transposed words. It also independently excludes all increasing chains of at most ten steps for $191$ and $382$, trying every operand pair and pruning only branches that cannot reach the target by successive doublings. This finite check verifies the initial scalar values; the low-step inequalities and scaled constructions establish the infinite tails.
\end{example}

\subsection{Sharpness of the leafwise carry estimate}\label{v13:barrier-section}

\begin{lemma}[A barrier for bounds using only value, cap and leaf count]\label{v13:carry-barrier}
Let $N>0$ and $B\ge0$ be integers. Put
\[
 P=\lfloor N/2^B\rfloor+w(N\bmod2^B),\qquad
 e_0=\min(\nu_2(N),B).
\]
Every representation of $N$ as $L$ powers of two with nonnegative exponents at most $B$ has all exponents at least
\[
 e_0-(L-P).
\]
If $0\le C=L-P\le e_0$, this lower bound is attained. If $1\le C\le e_0$, it can be attained simultaneously by two leaves.
\end{lemma}
\begin{proof}
Carrying equal powers only below $2^B$ yields the canonical capped representation with $P$ terms and smallest exponent $e_0$. There are $L-P$ carries, so a leaf rises by at most that many positions.

For $C=0$ the canonical representation attains the bound. For $1\le C\le e_0$, choose a term $2^{e_0}$ in that representation and split it into two halves; at each subsequent step split one of the two current smallest terms. After $C$ splits there are $P+C=L$ terms, the smallest exponent is $e_0-C$, and for $C\ge1$ two terms have that exponent. The condition $C\le e_0$ keeps all exponents nonnegative.
\end{proof}

For $0\le L-P\le e_0$, the bound cannot be improved using only $N$, the cap and $L$. When $L-P>e_0$, nonnegativity gives the sharper trivial bound zero. Distinct prescribed outputs supply additional information through separate carry trees; topology, ancestry and constraints on reuse are other possible sources. The lemma concerns representations by powers of two; it does not assert sharpness within the narrower class of optimal first-hit dependency graphs.

\renewcommand*{\thesection}{A}
\renewcommand*{\theHsection}{A}
\section{Scalar proofs used in the orbit analysis}\label{word:scalars}
\subsection{Growth and shortening a gap}\label{dsi:horizon}
Let the target be $N=2^t n$, and set $m=\lambda(n)$. To bound the cost of departures from immediate doubling, put $\varphi=(1+\sqrt5)/2$. If a chain of length $r$ has $f$ departures, its maximum is at most $2^{r-f}\varphi^f$. Indeed, bound the last pair of terms coordinatewise by $A(1,1/\varphi)$, starting with $(1,0)$. A doubling permits $2A$ for the next bound. In every other step the new term is at most the sum of the two largest distinct terms, so $\varphi A$ suffices. For the following argument let $f$ count all marked sums, including any additional doubling marked to preserve a specified output. Retain only gates ancestral to the target.

\paragraph{Coordinates for the runs.}
The \(f\) marked gates delimit \(f+1\) runs of lengths \(h_i\ge0\), \(0\le i\le f\). Write \(v_i\) for the value at the start of run \(i\). For some \(p_j,q_j<j\),
\[
 v_0=1,\quad v_j=2^{u_j}v_{p_j}+2^{z_j}v_{q_j},\qquad
 0\le u_j\le h_{p_j},\quad 0\le z_j\le h_{q_j},\qquad
 N=2^{h_f}v_f .
\]
All gates have a path to the target: otherwise removing unused computations would shorten a shortest chain. Distinguish the first parent at each sum and define
\[
 \rho_0=0,\quad \rho_j=\rho_{p_j}+u_j,\quad E_i=\rho_i+h_i,\quad
 d_j=\rho_{q_j}+z_j-\rho_j,\quad c_i=2^{-\rho_i}v_i .
\]
Then \(c_0=1,\ c_j=c_{p_j}+2^{d_j}c_{q_j}\) and \(N=2^{E_f}c_f\). For the fixed ordered parents and offsets \(d_j\), an integer endpoint assignment is feasible if
\begin{equation}
 \rho_0=0,\quad 0\le\rho_i\le E_i,\qquad
 \rho_{p_j}\le\rho_j\le E_{p_j},\quad
 \rho_{q_j}\le\rho_j+d_j\le E_{q_j}.             \label{dsi:endpoints}
\end{equation}
Indeed, reconstruct the two shift counts as \(\rho_j-\rho_{p_j}\) and \(\rho_j+d_j-\rho_{q_j}\). Both are integers in their parent runs. Induction on \(j\) gives a program on positive integers with output \(2^{E_f}c_f\) and cost \(f+\sum_i(E_i-\rho_i)\). To make a conventional increasing chain, keep only ancestors of the output, merge equal values, then sort distinct values in increasing order. Each noninitial value has a decomposition into two strictly smaller retained values. This never increases length.

\paragraph{A bound on offsets from binary carries.}
Unfold the \(f\) sums of the run diagram into a tree. There are at most \(M=2^f\) leaves, each contributing a nonnegative integer power of two to \(N\). Merge two equal powers to obtain one power with exponent one greater; continue until the ordinary binary expansion remains. At most \(M-1\) merges occur. Every final bit has an exponent in \([t,t+m]\), so every original exponent lies in \([t-(M-1),t+m]\). Following only distinguished edges gives leaf exponent \(E_f\). For any fixed gate \(j\) choose a path from it to the output; follow that same suffix after using the all-distinguished path to either of its parents. The two full path exponents differ by \(d_j\). In particular
\[
   |d_j|\le C:=m+M-1,\qquad E_f-t\ge-(M-1).                \tag{H1}
\]
The choice of a path upwards is legitimate because each gate is used. The nonnegativity assertion concerns the original leaf exponents, not the normalized offsets, which can be negative.

\paragraph{Gap lemma.}
Let \(t\ge1\) and suppose two consecutive endpoint coordinates in \([0,E_f]\) are \(L<B\), with \(B-L>C\). Decrease every endpoint at least \(B\) by one, including those beyond \(E_f\). The anchor remains zero. Every constraint in~\eqref{dsi:endpoints} has the form \(x-y\le c\) with \(|c|\le C\), using the anchor for the lower bound zero. The only adverse change is \(x\le L\), \(y\ge B\). In that case \(x-(y-1)\le L-B+1\le-C\le c\). Thus all operand constraints persist.

No run length increases. Along the distinguished path to the output, consecutive intervals meet, their union contains \([0,E_f]\), and no endpoint lies strictly between \(L\) and \(B\). Hence at least one interval crosses the gap and loses a doubling. The coefficients \(c_i\) are unchanged, so the new output is \(2^{E_f-1}c_f=2^{t-1}n\). Sorting the resulting program gives a chain with at least one fewer addition. When \(E_f>(2f+1)C\), such a gap exists by counting the at most \(2f+2\) endpoints between 0 and \(E_f\). This also covers \(f=0\) and \(C=0\).

\subsection{Sharp growth at a fixed number of steps other than immediate doublings}
Let $m=\lambda(n)$, $w=w(n)$ be the binary weight, $v=\nu_2(n)$ and $u=n/2^v$. Write $s(x)=\ell(x)-\lambda(x)$ and $b_n(t)=\ell(2^tn)-t$. Appending a doubling gives $b_n(t+1)\le b_n(t)$, and $b_n(t)\ge m$. Its minimum is $\ell_{\rm st}(n)$ and its first minimizer is $K(n)$. A \emph{first hit} of level $a'$ is the least $t\ge0$ with $s(2^tn)\le a'$. Every strict drop first hits a lower level. Thus a bound valid for every positive first hit at levels $a'\le a=s(n)-1$ bounds $K(n)$. A certified upper bound for $s(n)$ can replace $s(n)$ in this choice. If $s(n)=0$, then $K(n)=0$. A chain witnessing a first hit below is always chosen shortest, with operands specified and every vertex ancestral to the output.

\begin{lemma}\label{scnew:fib}
Let $J_0=0$, $J_1=1$ and $J_{i+2}=J_{i+1}+J_i$. The largest possible endpoint of a length-$r$ chain with $f$ steps other than doublings of the immediately preceding term is $2^{r-f-1}J_{f+3}$, whenever the pair $(r,f)$ is feasible.
\end{lemma}
\begin{proof}
Immediately before a maximal block of $b\ge1$ such steps the last two values are $x/2,x$, since the first step of a nontrivial chain is a doubling. Each subsequent step gives at most the sum of the two largest distinct available terms. This also bounds a doubling of an older term. Relative to $b$ doublings the block achieves at most $J_{b+3}/2^{b+1}$. The identity $2J_{b+c+3}-J_{b+3}J_{c+3}=J_bJ_c$ follows from the Fibonacci recurrence (or induction on $c$). It bounds the product of two such ratios by the ratio for a single block of length $b+c$. Apply it successively. Equality is attained by $r-f$ initial doublings and $f$ successive sums of the two largest terms. For $f=0$ this includes the trivial chain.
\end{proof}
For a first hit at any $a'\le a$, write $r=\ell(2^tn)\le m+t+a$. The lemma gives the finite bound
\begin{equation}\label{scnew:F}
 f\le F=\max\{i\ge0:n2^{i+1}\le 2^{m+a}J_{i+3}\}.
\end{equation}
The ratios $J_{i+3}/2^{i+1}$ decrease to zero. An empty set excludes the hit. The count $f$ can include doublings of older terms and differs from $s(2^tn)$.
\subsection{Disjoint paths, carries and the number of leaves}
Represent each immediate doubling as a unary gate, every other step as a binary gate. An input--output path in the unfolded graph contributes $2^e$, where $e$ counts its unary gates. If $L$ is the number of leaves counted with multiplicity, merging equal powers of two requires $L-w$ carries. Each original leaf reaches a final bit at position at least $t+v$, so every path has $e\ge t+v-(L-w)$.
The same doublings are subject to two counts. The binary expansion forces each path to contain many of them when $t$ is large. In the original graph only $r-f$ such gates were paid for in total. To compare these counts, we need two paths that share no doubling gate, even though they may share addition gates. The fact that this is the first affordable shift supplies those paths.

\begin{proposition}\label{scnew:pflow}
A positive first hit admits two paths disjoint on unary gates. If $p\ge2$ paths are disjoint on those gates, counted with multiplicity on paths containing no unary gate, then
\[
 (p-1)t\le m+a-f+p(L-w-v).
\]
\end{proposition}
\begin{proof}
A unary gate common to all paths could be replaced by its input. This halves every term of the expansion, producing $2^{t-1}n$ in at most $r-1$ steps. Deleting unused values, merging equal ones and ordering by value gives an increasing chain at level $a'$ one shift earlier. Now split every gate into an input and output node, assigning its internal arc capacity one at unary gates and two elsewhere. Assign capacity two to all wires and terminal connections. A cut of capacity one would consist of a common unary gate. Integral max-flow/min-cut \cite{fordflow} gives two paths. For $p$ paths the sum of their exponents is at most $r-f$ since each unary gate is counted at most once. Insert the preceding lower bound on each exponent and $r\le m+t+a$.
\end{proof}
For fixed $a$, both $f$ and $L\le2^f$ are bounded uniformly in $n$, by \eqref{scnew:F} and $n\ge2^m$. Three paths would give $t\le m/2+O_a(1)$. Thus in a family with $t=m+O(1)$ every sufficiently large first-hit graph has a minimum cut of two unary gates (use capacity three on the other arcs). 
\begin{lemma}\label{scnew:leaves}
For $u>1$ every positive first hit has $f\ge2$ and
\begin{equation}\label{scnew:M}
 L\le M(f)=\min\!\left\{3\cdot2^{f-2},\;2^{f-1}+2^{\min(f,\Omega(u))-1}\right\},
\end{equation}
where $\Omega$ counts prime factors with multiplicity.
\end{lemma}
\begin{proof}
Group consecutive immediate doublings into runs, including a possibly empty run after each binary gate. The run graph has source $0$ and one vertex $j=1,\ldots,f$ for each new run base. If both parents of every gate belong to a single run, the pruned graph is a path. Each gate reads the end of the preceding run (later unused doublings would contradict minimality) and a strictly earlier term of that run. Hence its multiplier is $2^h(1+2^b)$ with $b\ge1$. Together with any terminal doublings, the factors $2^h$ supply $t+v>0$ powers of two. Shorten the terminal run, or lower both operand positions at a gate with $h>0$ and halve the remaining program, saving one step. This contradicts a first hit. It also excludes $f\le1$, including chains of pure doublings. Otherwise the first gate $j$ reading distinct runs has at most $2^{j-1}+2^{j-2}$ leaves. Subsequent gates at most double this bound. This proves the first term in \eqref{scnew:M}.

A \emph{dominator} is a run vertex on every source--output path. In topological order consecutive dominators bound blocks of sizes $h_1,\ldots,h_b$, with $\sum h_i=f$. Every earlier vertex reaches a given dominator and every later vertex is reachable from it. All vertices are used, and an edge across a dominator would bypass it. Thus each block builds an integer multiple of its input, and after division by the input it is an optimal chain for the quotient $R$. A shorter replacement would shorten the full program. In particular $R$ cannot be a power of two. Its block contains a non-immediate step, whereas attaining $2^e$ in $e$ steps forces immediate doubling throughout. The product of these quotients times the final power of two is $2^tn$. Therefore $b\le\Omega(u)$.

Within a block of $h$ gates write $c_i$ for the local path count, $c_0=1$ and $c_i\le2^i$. We prove $c_h\le2^{h-1}+1$. The maximum through position $j=1$ is at most $2^{j-1}+1$. If the bound holds through $j<h$, a path bypasses $j$ by an arc $p\to k$ with $p<j<k$. At $k$ its contribution is at most $2^{j-1}$. The other parent's contribution is at most $2^{k-j-1}(2^{j-1}+1)$. The sum is at most $2^{k-1}+1$ since $(2^{j-1}-1)(2^{k-j-1}-1)\ge0$. All earlier counts are at most $2^{k-1}$, so induction can resume at $k$. At dominators the counts multiply. In $\prod_i(2^{h_i-1}+1)$ moving a unit from a smaller $h_i\ge2$ to a larger $h_j$ cannot decrease the product, since the successive factor ratios increase. Concentrating all excess in one block gives $2^{f-1}+2^{b-1}$.
\end{proof}
Put $c=m+a-f$. With $F\ge2$ and $w\le M(F)$, Proposition~\ref{scnew:pflow} gives the horizon $\max(0,m+a-F-2v+2(M(F)-w))$, because $2M(f)-f$ increases with $f\ge2$. Otherwise no positive first hit exists. For powers of two $K=0$. The capped denomination argument of S11 yields the sharper necessary conditions
\begin{equation}\label{scnew:cap}
 P_c(n)\le L,\qquad t\le c-2\min(v,c)+2(L-P_c(n)),\qquad
 P_c(n)=
 \begin{cases}\lfloor n/2^c\rfloor+w(n\bmod 2^c),&c\ge0,\\n2^{-c},&c<0.\end{cases}
\end{equation}
Take the largest bound over admissible $f\le F$, replacing $L$ by $M(f)$ if only the factorization is known. An empty maximum or a negative horizon gives zero.
\paragraph{Recursion through proper factors.}
An internal dominator splits an optimal program into optimal factors $2^{k_1}u_1$, $2^{k_2}u_2$ with odd $u_i>1$, $u_1u_2=u$ and $k_1+k_2=t+v$. If $k_i>K(u_i)$, lowering $k_i$ by one saves one operation, since the stable tail of that factor has unit slope. Concatenating the two factor programs after scaling gives the original level one shift earlier. Hence
\[
 t\le K(u_1)+K(u_2)-v.
\]
Take the maximum of these bounds over proper factorizations and of the horizon for graphs without an internal dominator (one block, $L\le2^{f-1}+1$). Known upper bounds on the factor thresholds suffice. If all proper odd factors are stable, every graph with an internal dominator is excluded at positive $t$.

\subsection{Topology and finite enumeration for a specified base}
In a chronological run graph let $B_i$ be the base and $h_i$ the number of doublings of run $i$, with $B_0=1$. Gate $j$ reads runs $p_j,q_j<j$. A positive first hit has $h_f=0$, since a terminal doubling is removable. For $0\le i<f$ put $d_i=1$ if $p_{i+1}=q_{i+1}=i$ and $d_i=0$ otherwise. In the former case the gate must use the current maximum and a term no larger than half that maximum, since the two other possibilities either double the maximum or fail to exceed it. Thus $h_i\ge d_i$. Set $Y_0=1$ and compute an upper bound $Y_j$ for $B_j$ by
\[
 Y_j=\begin{cases}
 3\,2^{h_{j-1}-1}Y_{j-1}, &p_j=q_j=j-1,\\
 2^{h_{p_j}}Y_{p_j}+2^{h_{q_j}}Y_{q_j},&\text{otherwise}.
 \end{cases}
\]
Each path contributes a positive term involving every $2^{h_i}$ at most once. Hence $Y_f(h)2^{-\sum h_i}$ is nonincreasing in each coordinate. Since $2^tn=B_f$ and $f+\sum h_i\le m+t+a$, a necessary topology test is
\begin{equation}\label{scnew:growth}
 n2^{f+\sum d_i}\le 2^{m+a}Y_f(d).
\end{equation}
The leaf counts follow from $L_0=1$, $L_j=L_{p_j}+L_{q_j}$. Enumerate all unordered parent pairs at each gate, discard unused runs and apply \eqref{scnew:growth}, the dominator test and \eqref{scnew:cap}. For an individual surviving topology with horizon $H_T$ enumerate all heights with $\sum h_i\le m+a+H_T-f$ and all operand positions in those runs. Retain increasing chains of the required cost and endpoint, removing realizations with a common unary gate. These are necessary tests for every positive first hit at every level $a'\le a$. The largest retained shift is an upper bound, and costs locate the first minimum within that horizon.

For $191$ we have $m=w=7$, $v=0$, $\ell(191)=11$, $a=3$, $F=7$. Without factorization, $L\le3\cdot 2^5=96$ gives $7+3-7+2(96-7)=181$. The prime odd part gives $M(7)=65$, hence the uncapped horizon is $7+3-7+2(65-7)=119$. For $f=7$ the cap is $2^3=8$ after removing the common factor $2^t$. Carrying up to that cap gives $191=23\cdot8+4+2+1$, so $P_3(191)=26$. At most $65-26=39$ carries remain available in the bound. The $f=7$ contribution to \eqref{scnew:cap} is $3+2\cdot39=81$, the largest of the admissible contributions. The table gives bounds after each filter. The topology counts in the fourth column include the feasibility test $L\ge P_c$.
\begin{center}\begin{tabular}{@{}rrrrrrr@{}}\toprule
$f$&$c$&$P_c$&Topologies&$\max L_f$&Bound with $M(f)$&Bound with $\max L_f$\\\midrule
4&6&8&4&9&8&8\\5&5&10&50&17&19&19\\6&4&15&63&23&40&20\\7&3&26&5&34&81&19\\\bottomrule
\end{tabular}\end{center}
No smaller $f$ qualifies. The resulting horizon is $20$. Of the concrete programs, four pass the final tests, two each at $f=5,6$, all at $t=1$. Since $\ell(382)=\ell(191)=11$, the normalized cost drops from $11$ to $10$ there. Thus $K(191)=1$. An example optimal chain is $1,2,4,5,9,14,23,46,92,184,198,382$. With $5=4+1$, $9=5+4$, $14=5+9$, $23=14+9$, $198=184+14$ and $382=198+184$, two paths are
\[
\begin{aligned}
 1&\to\mathbf{2}\to\mathbf{4}\to5\to14\to198\to382,\\
 1&\to5\to9\to23\to\mathbf{46}\to\mathbf{92}\to\mathbf{184}\to382 .
\end{aligned}
\]
The paths share the sums $5$ and $382$, and their doubling gates (bold) are disjoint.

As a check, a second enumeration groups \emph{all} gates with identical operands into doubling paths. These form disjoint paths because a value has at most one double in an increasing chain. If $h$ is the number of remaining sums, $h\le F$. With $W_0=1$, assign $W_j=W_p+W_q$ for distinct parent paths and $W_j=3W_p/2$ on the same path (the two operands there are distinct). Expanding the recurrence for the actual output and dividing each path by $2^D$, where $D$ is the total number of doublings, gives an upper bound $W_h$. A path encounters each parent path at most once, and at a same-path sum the smaller operand is at most half the larger. Thus $W_h\ge n2^{-(m+a-h)}$. Applying this filter, \eqref{scnew:cap} with $f$ replaced by $h$, and finite enumeration gives horizon $26$ before operand enumeration and again only $t=1$ afterwards. For $127$ and $223$ the chronological enumeration excludes every positive hit at $a=3$, proving $K=0$ although the multiplier certificates below fall one step short.
\subsection{The strongest multiplier certificate for the low-weight bound}
Define $B(x)=\ell(x)$ for $w(x)\le4$ by the low-weight classification in S3. For $5\le w(x)\le8$ put $B(x)=\lambda(x)+3$, and for $w(x)\ge9$ put $B(x)=\lambda(x)+4$. By the low-step inequalities and the shift-invariant four-bit criteria in S3, $B(x)\le\ell(x)$ and $B(2^t x)=B(x)+t$ \cite{knuth,altman}. The optimal certificate using this $B$ is
\[
 B_{\times}(n)=\max_{z\ge1}\bigl(B(zn)-\ell(z)\bigr)\le\ell_{\rm st}(n).
\]
Indeed, concatenate a program for $2^tn$ with a scaled program for $z$ and use $B(2^tzn)=t+B(zn)$. The mechanism of transfer from multiples also appears in Clift's examples \cite{cliftdouble}. When $w\le4$, $z=1$ already attains $\ell(n)$. For $w\ge5$ the optimum is $m+3$ or $m+4$. It is $m+4$ precisely if $w\ge9$ or some $j\ge1$ satisfies
\begin{equation}\label{scnew:mult}
 2^j(2^{m+1}-n)\le n,\qquad w((2^j+1)n)\ge9.
\end{equation}
To prove the criterion, write $h=\lambda(z)$. Then $\lambda(zn)\le m+h+1$ and $B(zn)\le\lambda(zn)+4$. With at least three set bits, $\ell(z)\ge h+2$, giving at most $m+3$. A power of two gives $B(n)$. A two-bit multiplier is a shifted $2^j+1$ with unshifted cost $j+1$, and the shifts cancel. It gives $m+4$ precisely when $\lambda((2^j+1)n)=m+j+1$ and the product has at least nine bits, yielding \eqref{scnew:mult}. Only $2^j\le n/(2^{m+1}-n)$ need be tried.

The first equality $b_n(t)=B_{\times}(n)$ certifies the pair $(\ell_{\rm st}(n),K(n))$. For $n=3885$, $w=8$ and $17n=66045$ has weight nine, so $B_{\times}(n)=16+4-5=15=\ell(n)$ and $K=0$. For $6909$ and $13789$ the respective initial costs are $(17,18,18)$ and $(18,19,19)$, meeting the corresponding bound at $K=2$. For $12251$ and $12623$ the four costs are $(18,19,20,20)$ in both cases, meeting $17$ after normalization at $K=3$. In the last case $3n=37869$ has weight ten and leading bit $15$, giving $15+4-2=17$. The 20-step witness for $8n=100984$ is
\[
 \begin{gathered}
 1,2,4,8,16,32,64,128,256,512,513,1025,1538,2563,5126,\\
 6664,11790,23580,47160,94320,100984.
 \end{gathered}
\]

For the thresholds transferred in S11, multiplier tests with lengths tabulated through $100000$ \cite{oeis3313} settle $4715$ odd bases below $2^{14}$. The chain ending at $100984$ adds one. Among the remaining bases, structural enumeration with certified stability of all proper nontrivial odd divisors and $F\le6$ (or $F\le7$ for $n<512$) proves $231$ further zeros. Including certified thresholds of proper divisors and allowing $F\le8$ below $1024$ gives $37$ further zeros. The disjoint contributions total $4984$. The files in \path{extensions/flow/} and \path{extensions/descent/} record the underlying computations. Only certified entries are used for transfer.

\subsection{Optimization and portable certificates for a fixed run pattern}
\label{v13:network-section}

For a fixed run pattern, finding an optimal schedule can be separated
from checking its optimality. The following certificate uses
standard network duality. It does not replace the proof that the enumeration
covers all relevant topologies and relative shifts.

Fix the $f$ ordered parent pairs $p_j,q_j<j$ and integer relative shifts $d_j$ of Appendix~\ref{dsi:horizon}. Compute
\[
 c_0=1,\qquad c_j=c_{p_j}+2^{d_j}c_{q_j}\quad(1\le j\le f).
\]
For a prescribed positive integer base $n$, retain a pattern only if $c_f=2^\delta n$ for an integer $\delta$. Its endpoint assignments satisfy the full system
\begin{equation}\label{v13:pattern-system}
\begin{gathered}
 \rho_0=0,\qquad 0\le\rho_i\le E_i\quad(0\le i\le f),\\
 \rho_{p_j}\le\rho_j\le E_{p_j},\qquad
 \rho_{q_j}\le\rho_j+d_j\le E_{q_j}\quad(1\le j\le f),\\
 E_f\ge-\delta .
\end{gathered}
\end{equation}
These are the operand constraints~\eqref{dsi:endpoints}, together with the condition $t\ge0$. An integer assignment reconstructs run lengths $h_i=E_i-\rho_i$ and operand positions $\rho_j-\rho_{p_j}$ and $\rho_j+d_j-\rho_{q_j}$. The resulting program has output $2^{E_f}c_f=2^tn$ and raw cost
\[
 t=E_f+\delta,\qquad r=f+\sum_{i=0}^f(E_i-\rho_i).
\]
Pruning unused steps and merging equal values may lower its decoded cost.

When~\eqref{v13:pattern-system} is feasible, minimizing $r-t$ and then $t$ has integer optima. To see this, every row of its constraint matrix is a difference of two coordinates after adding the fixed zero anchor. At a vertex, linearly independent tight constraints contain a spanning forest anchored at zero; summing integer arc lengths along the forest makes every coordinate integral. The nonnegative-coordinate region is pointed, so every nonempty face has a vertex, including the feasible region itself. If the first objective were unbounded below, rationality of the constraints would give an integer-scaled recession direction producing unbounded decrease along integer points. This contradicts $r-t\ge\lfloor\log_2 n\rfloor$, which follows from the decoded program and the elementary growth bound. The second objective is bounded below by $t\ge0$. Both successive minima therefore exist and are attained at integer points.

Let $x$ contain the coordinates $\rho_i,E_i$, using $\rho_0$ as the fixed zero vertex $o$, with $x_o=0$.
Represent each inequality $x_v-x_u\le a_e$ by an arc $e:u\to v$ of
integer length $a_e$. Let $b$ have coefficient $+1$ at
$E_0,\ldots,E_{f-1}$, coefficient $-1$ at $\rho_1,\ldots,\rho_f$,
and zero elsewhere. Then
\[
 r-t=f-\delta+b\cdot x,\qquad t=E_f+\delta.
\]

\begin{proposition}[A certificate for both optimization objectives]
\label{v13:network-cert}
Suppose the integer vector $x$ satisfies every constraint.
Let $z_e\ge0$ be integer arc weights with outgoing minus incoming
balance $b_v$ at every vertex. If
\[
 b\cdot x=-\sum_e a_ez_e,
\]
then $x$ minimizes $r-t$ within this fixed system.
Add the reverse arc $v\to u$ of length $-a_e$ for each
arc $e:u\to v$ with $z_e>0$.
If this enlarged graph has a path from $E_f$ to the anchor of length
$-x_{E_f}$, then $x$ also minimizes $t$ among all minimizers
of the first objective.
\end{proposition}
\begin{proof}
For any feasible $y$, summing the constraints with weights $z_e$
gives $-b\cdot y\le\sum_ea_ez_e$. Equality at $x$ proves optimality
of the first objective. At any other optimum the sum of the
nonnegative slacks, weighted by $z_e$, is zero.
Every positive-weight constraint is therefore tight, so its reverse
inequality holds on the entire optimal face.
Summing the inequalities along the stated path gives
$0-y_{E_f}\le-x_{E_f}$ and hence $y_{E_f}\ge x_{E_f}$.
The witness $x$ attains this bound.
\end{proof}

The certificate consists only of a feasible integer vector, a flow with the
required balance, and a path. Its checker need not solve an LP or replay
the search that found the witness. The network part checks each encoded
constraint, balance and path step. Replaying the actual integer program is
a separate semantic check: the decoded operands, output and cost must agree with the claimed program. A certificate for the scalar system~\eqref{v13:pattern-system} does not by itself certify a joint minimum $L(T)$ for a collection of prescribed outputs.

For the run pattern of the chain
$1,2,4,5,9,14,23,46,92,184,198,382$, viewed as a shift
of base $191$, the certificate gives $(r-t,t)=(10,1)$.
It applies to that particular pattern. The global assertion
$(\ell_{\rm st}(191),K(191))=(10,1)$ still requires the preceding horizon
argument or a global lower bound.

\paragraph{Assignment instead of permutation enumeration.}
The dual flow can be found by shortest paths and an assignment problem
between the $f$ vertices of balance $+1$ and the $f$ vertices of balance
$-1$. The implementation uses a classical integer assignment method with potentials and augmenting paths, in the tradition of the Hungarian method \cite{kuhn}. It requires $O(f^3)$ arithmetic operations instead of enumerating $f!$ permutations; bit cost also depends on the integer sizes. This operation count concerns one fixed pattern; it gives no bound on the number of topologies or relative-shift assignments in an outer search.

The computational companion implements the replacement in
\path{extensions/flow/planowanie/free_shift.py}, with its integer assignment routine beside it.
The portable examples and their independent checker are in \path{extensions/v13};
\texttt{python}\ \path{extensions/v13/verify_all.py} reruns the added checks.
The assignment routine agrees with complete permutation enumeration in 71 test cases, including signed costs of scale $10^{200}$ and forbidden edges. Certificates for bases $3$ and $191$ pass the arithmetic checks; deliberate changes to a potential, flow and path are rejected. These checks concern the encoded fixed systems. Completeness of an outer enumeration remains a separate mathematical and computational obligation.